\documentclass[journal, onecolumn]{IEEEtran}
\usepackage{cite}
\usepackage{tikz}
\usetikzlibrary{arrows.meta,positioning,calc,shapes.geometric}
\usepackage[caption=false,font=footnotesize]{subfig}
\usepackage{graphicx}
\usepackage{amssymb}
\usepackage{array}
\usepackage[cmex10]{amsmath, nccmath}
\usepackage{mathtools}
\usepackage{upgreek}
\usepackage{enumitem}
\usepackage{bm}
\usepackage{bbm}
\usepackage{orcidlink}
\newtheorem{theorem}{Theorem}

\newtheorem{lemma}{Lemma}
\newtheorem{definition}{Definition}
\newtheorem{corollary}{Corollary}
\newtheorem{proposition}{Proposition}
\newcommand{\E}[1]{\mathbb E\left[#1\right]}
\newcommand{\Prob}[1]{\mathbb P\left[#1\right]}
\newcommand{\Var}[1]{\mathrm{Var}\left[#1\right]}
\newcommand{\Cov}[1]{\mathrm{Cov}\left[#1\right]}
\newcommand{\1}[1]{\mathbbm{1}\mathopen{}\left\{#1\right\}\mathclose{}}
\newcommand{\mc}[1]{\mathcal{#1}}
\newcommand{\mb}[1]{\mathbf{#1}}
\newcommand{\mr}[1]{\mathrm{#1}}
\newcommand{\ms}[1]{\mathsf{#1}}
\newcommand{\nn}[1]{\widehat{#1}}
\newcommand{\thmref}[1]{Theorem~\ref{#1}}
\newcommand{\lemref}[1]{Lemma~\ref{#1}}
\newcommand{\corref}[1]{Corollary~\ref{#1}}
\newcommand{\secref}[1]{Section~\ref{#1}}
\newcommand{\appref}[1]{Appendix~\ref{#1}}

\DeclareMathOperator{\rank}{rank}
\usepackage{hyperref}
\usepackage{url}
\hypersetup{colorlinks=true, linkcolor=blue, citecolor=blue, urlcolor = blue}

\renewcommand{\IEEEproofindentspace}{1\parindent}
\allowdisplaybreaks

\begin{document}
%\title{Second-Order Asymptotics for the\\Weighted-Sum Capacity of\\Discrete Memoryless Multiple-Access Channels}
\title{Second-Order Asymptotics of the \\ Maximum Weighted Sum Rate for \\ Discrete Memoryless Multiple-Access Channels}
\author{Recep~Can~Yavas~\orcidlink{0000-0002-5640-515X},~\IEEEmembership{Member,~IEEE}, and~Vincent~Y.~F.~Tan~\orcidlink{0000-0002-5008-4527},~\IEEEmembership{Senior~Member,~IEEE}%
\thanks{R.~C.~Yavas is with the Department of Electrical and Electronics Engineering at Bilkent University, 06800, Ankara, Turkey (e-mail: ryavas@bilkent.edu.tr). R.~C.~Yavas  is supported by T{\"U}B{\.I}TAK under the 2232-B International Fellowship for Early Stage Researchers Programme, Project No. 125C979.}%
\thanks{V.~Y.~F.~Tan is with the Department of Mathematics and the Department of Electrical and Computer Engineering, National University of Singapore, Singapore 119077 (e-mail: vtan@nus.edu.sg). V.~Y.~F.~Tan is  supported by the Singapore National Research Foundation  Investigatorship   (NRF-NRFI11-2026-0005).}}
\maketitle

\begin{abstract}
%We characterize the second-order weighted sum-rate for a class of two-user discrete memoryless multiple-access channels. At every fixed average error probability between zero and one, our converse matches the second-order term achieved by constant composition codes. The proof bounds the dependence between the symbols of an arbitrary codeword through the channel outputs. A separate converse gives the same characterization, for every weight, for the binary adder channel and its versions with erasures and with binary noise. We also exhibit channels for which dependence across successive channel uses yields a strictly larger second-order sum-rate than the single-letter constant composition random coding bound when the error probability is below $1/2$.
We characterize the second-order asymptotics for the weighted sum rate for a  broad class of two-user discrete memoryless multiple-access channels. For every fixed average error probability $\varepsilon\in(0,1)$, our converse matches the second-order inner bound derived by Scarlett {\em et al.} (\emph{IEEE Trans.\ on Inform.\ Th.}, 2015) using constant composition codes. 

The main difficulty in the converse is to exploit the independence of the two users' codewords while controlling the dependence between symbols within each codeword. We first restrict the code to a large rectangular subcode, preserving independence under the uniform message distribution. We then partition each codebook separately into cells analogous to type classes in single-user converses. Within each cell, linear projections of the centered codeword are sub-Gaussian and quadratic forms concentrate. These properties enable a Gaussian approximation of the bilinear interaction between the two codewords. Using a relative entropy bound on the output distribution conditioned on correct decoding, we control correlations across channel uses at the output and transfer these bounds to the inputs, showing that these correlations do not affect the limiting dispersion matrix.

We also extend our characterization to the binary adder channel and its noisy variants for all weights, and exhibit channels for which dependence across channel uses strictly improves upon the single-letter constant composition bound on the second-order sum rate when $\varepsilon<1/2$.
\end{abstract}

\medskip
\noindent\textbf{Formal verification:} All results in this paper have been formally verified in Lean~4. The proofs and instructions for checking them are available at \url{https://github.com/recepcyavas/DM-MAC-SecondOrderConverse}.
\medskip


\section{Introduction} \label{sec:intro}

The multiple-access channel (MAC) is one of the most fundamental and influential models of network information theory. Two users, each of which knows only its own message, send codewords of length~$n$ through a common noisy channel, and a single receiver decodes both messages. The performance criterion is the average joint error probability for independent and uniformly distributed messages. Shannon already alludes to this channel in his paper on two-way channels~\cite{shannon1961two}, and Ahlswede~\cite{ahlswede1971multiway} and Liao~\cite{liao1972multiple} formulate the discrete memoryless MAC (DM-MAC) rigorously and determine its capacity region. For example, cell phones that transmit to the same base station form a MAC, and simultaneous transmission can outperform time division and frequency division. See~\cite[Sec.~15.3]{coverthomas} for a textbook treatment.

Two features of the MAC have no counterpart for a single user. The two codewords are independent, and the sum-rate capacity is the largest mutual information between the output and a pair of independent inputs. Moreover, the capacity region under the maximal error probability criterion can be strictly smaller~\cite{dueck1978maximal}, so a code cannot in general be reduced to a subcode with a small maximal error probability and almost the same rates. Both features complicate the proof of the strong converse, which states that the capacity region does not grow at any fixed average error probability $\varepsilon\in(0,1)$. Dueck~\cite{dueck1981strong} proves it by combining expurgation with \emph{wringing} and the blowing-up lemma. Expurgation keeps the reliably decoded message pairs, which need not form a Cartesian product of two message sets, so the two codewords can become dependent. Wringing then keeps the pairs whose codewords have fixed symbols at a few channel uses. On these pairs, the two inputs are nearly independent at each channel use. Ahlswede~\cite{ahlswede1982elementary} replaces the blowing-up lemma by Augustin's converse~\cite{augustin1966} and refines wringing.

The strong converse leaves open how fast the rates of the best codes approach the capacity region. For a discrete memoryless point-to-point channel with capacity~$C$ and positive $\varepsilon$-dispersion~$V_\varepsilon$, the largest number $M^*(n,\varepsilon)$ of messages of a code with blocklength~$n$ and average error probability at most~$\varepsilon\in(0,1)$ satisfies~\cite{strassen1962,hayashi,polyanskiy2010Channel}
\begin{align}
    \log M^*(n,\varepsilon)=nC-\sqrt{nV_\varepsilon}\,Q^{-1}(\varepsilon)+O(\log n). \label{eq:intro_p2p}
\end{align} The converse part of~\eqref{eq:intro_p2p} follows from the meta-converse of Polyanskiy \emph{et al.}~\cite[Th.~26]{polyanskiy2010Channel}, which relates channel coding to binary hypothesis testing. Applied to a MAC, the meta-converse treats the pair of codewords as the input of a single channel, and the resulting bound~\cite[Th.~27]{polyanskiy2010Channel} is optimized over all input distributions, including those of cooperating encoders. It therefore does not enforce the independence of the two codewords, and Tan and Kosut suggest that a generalization to several users is needed~\cite[Sec.~V]{tan2014dispersions}. Fixing the type of each user's codewords, as in the point-to-point converse, leaves their joint type undetermined. Restricting the pairs to a single joint type can make the codewords dependent~\cite{kosut2022wringing,han2026part2}. Thus, the meta-converse alone does not suffice, and a MAC converse must exploit the independence of the codewords, whose joint type is not fixed.

For the MAC, second-order asymptotics concern how fast the rate pairs achievable with blocklength~$n$ and a fixed error probability $\varepsilon\in(0,1)$ approach a point on the boundary of the capacity region. As the capacity region is convex, weighted sums of the rates describe its boundary. For a weight $\alpha\in(0,1]$, let the weighted-sum capacity $C_\alpha$ be the largest weighted sum rate $R_1+\alpha R_2$ over the capacity region, and let $C_\alpha^*(n,\varepsilon)$ be the largest value of $\log M_1+\alpha\log M_2$ over the codes with blocklength~$n$, codebook sizes $M_1$ and $M_2$, and average error probability at most~$\varepsilon$. By the strong converse, $C_\alpha^*(n,\varepsilon)=nC_\alpha+o(n)$ for all $\varepsilon\in (0,1)$. Tan and Kosut~\cite{tan2014dispersions} derive second-order inner bounds from independent and identically distributed (i.i.d.)\ random coding, and Scarlett \emph{et al.}\ use constant composition codes with coded time sharing, which give strictly larger inner bounds for some DM-MACs~\cite[Sec.~III-A]{scarlett2015cc}.

The open question is how tightly a converse can bound $\log M_1+\alpha\log M_2$ on the $\sqrt{n}$ scale. For the DM-MAC, Ahlswede's proof~\cite{ahlswede1982elementary} places the pair $(\log M_1,\log M_2)$ of a code with blocklength~$n$ within $O(\sqrt{n}\log n)$ of $n$ times the capacity region, and until the work of Kosut~\cite{kosut2022wringing}, no converse under the average error probability criterion improves on this order. For the Gaussian MAC, Fong and Tan~\cite{fong2016gaussianstrong} quantize the inputs before wringing and obtain a remainder of order $\sqrt{n\log n}$. They identify wringing as one obstacle to reaching the order $\sqrt{n}$ for both models. About four decades after the strong converse, Kosut~\cite{kosut2022wringing} measures the dependence that expurgation creates by a new quantity, termed {\em
wringing dependence}, which enables a more efficient wringing argument, and shows that $C_\alpha^*(n,\varepsilon)\leq nC_\alpha+O(\sqrt{n})$ for every DM-MAC and for the Gaussian MAC. Together with the inner bound of Scarlett \emph{et al.}~\cite{scarlett2015cc}, the state of the art is
\begin{align}
    nC_\alpha+\sqrt{n}\,B_\alpha(\varepsilon)+o(\sqrt{n})\leq C_\alpha^*(n,\varepsilon)\leq nC_\alpha+O(\sqrt{n}), \label{eq:intro_gap}
\end{align}
where the lower bound holds provided that, for the maximizing product input distribution, the individual rate constraint of user~2 is inactive at the corner point of the pentagon induced by the maximizing product input distribution, and $B_\alpha(\varepsilon)$, the counterpart of $-\sqrt{V_\varepsilon}\,Q^{-1}(\varepsilon)$ in~\eqref{eq:intro_p2p}, is determined by a bivariate Gaussian distribution whose covariance matrix is the dispersion matrix of constant composition codes.  For the Gaussian MAC, Kosut emphasizes the order $\sqrt{n}$ without explicitly evaluating the corresponding coefficient. For the DM-MAC, he derives an explicit upper bound on the coefficient of $\sqrt{n}$, which need not match $B_\alpha(\varepsilon)$. In fact, the discrepancy can be qualitative: even the {\em signs} of the two bounds can differ. For example, for the binary adder channel without erasures and $\alpha=1$, Kosut's upper bound on the second-order coefficient~\cite[Sec.~VI-A]{kosut2022wringing} is strictly positive for every $\varepsilon\in(0,1/2)$. In contrast, we show that the maximum achievable sum rate approaches the sum capacity from below, with the exact second-order coefficient $B_1(\varepsilon)=-\frac{1}{2}(\log 2)Q^{-1}(\varepsilon)<0$.  

%For the Gaussian MAC, Kosut gives only the order $\sqrt{n}$. His explicit upper bound on the coefficient for the DM-MAC need not match $B_\alpha(\varepsilon)$, as his analysis of the binary adder channel with erasures illustrates~\cite{kosut2022wringing}.

Related problems have seen more progress. Under the maximal error probability criterion, Wei and Kosut~\cite{wei2021wringing} combine wringing with the meta-converse and bound the sum rate to second order. For the Gaussian MAC with degraded message sets, where one encoder knows both messages and the two codewords may therefore be dependent, Scarlett and Tan~\cite{scarlett2015degraded} characterize the second-order asymptotics at every boundary point of the capacity region. For the Gaussian MAC itself, MolavianJazi and Laneman~\cite{molavianjazi2015second} and Yavas \emph{et al.}~\cite{yavas2021gaussian} draw the codewords uniformly from spheres, and Tan proves converses that match these second-order inner bounds at the corner points of the capacity region~\cite{tan2026corner}. He also determines the second-order region in the relative interior of the sum-rate face, where coded time sharing between power splits improves on them for $\varepsilon<\frac{1}{2}$~\cite{tan2026face}. More recently, Han and Yagi~\cite{han2026part1,han2026part2,han2026part3} revisit the strong converse for MACs in the context of determining the $\varepsilon$-capacity regions of mixed MACs. In particular, they adapt the decomposition into diffuse and exceptional subspaces introduced in Tan's Gaussian MAC converses~\cite{tan2026corner,tan2026face} to provide a proof of the strong converse for the $K$-user Gaussian MAC without wringing~\cite{han2026part3}. They also extend Ahlswede's strong converse~\cite{ahlswede1982elementary} to $K$-user DM-MACs with cost constraints~\cite{han2026part2}. For the DM-MAC under the average error probability criterion, however, no second-order converse has improved on Kosut's bound, and whether the lower bound in~\eqref{eq:intro_gap} is tight has remained open. 

\subsection{Main Contributions}

We determine the coefficient of $\sqrt{n}$ in $C_\alpha^*(n,\varepsilon)$ for a broad class of DM-MACs by showing that the lower bound in~\eqref{eq:intro_gap} is tight. For every weight $\alpha\in(0,1]$ and every fixed $\varepsilon\in(0,1)$, we prove that
\begin{align}
    C_\alpha^*(n,\varepsilon)=nC_\alpha+\sqrt{n}\,B_\alpha(\varepsilon)+o(\sqrt{n}) \label{eq:intro_main}
\end{align}
for every DM-MAC with positive transition probabilities for which a unique pair of input distributions attains $C_\alpha$, under three further conditions stated precisely in~\thmref{thm:converse}. First, as required for the lower bound in~\eqref{eq:intro_gap}, the individual rate constraint of user~2 is inactive at the maximizing corner point. The other two conditions concern what the outputs reveal about the inputs. Second, a rank condition ensures that, near the optimal input distributions, the output distribution determines the two users' input distributions to first order. Third, for independent users with the optimal input marginals, the outputs of two channel uses are independent only if each user's inputs at those two uses are independent. For these channels, neither time sharing nor dependence between the symbols of a codeword improves on the second-order coefficient achieved by constant composition codes, at any fixed $\varepsilon\in(0,1)$. For every DM-MAC satisfying the first condition, the coefficient of i.i.d.\ random coding at the same optimizing input distributions equals $B_\alpha(\varepsilon)$ for $\alpha=1$ and can be smaller, but never larger, for $\alpha<1$. We also give an example of a binary-input DM-MAC with dependent binary additive noises that satisfies all the conditions for every~$\alpha\in(0,1]$.

If the second and third conditions both fail, the single-letter constant composition bound need not be tight. We exhibit a family of binary-input DM-MACs that satisfy all but these two conditions for $\alpha=1$. For $\alpha=1$ and every $\varepsilon\in(0,\frac{1}{2})$, codes with dependent symbols within pairs of channel uses achieve a coefficient of $\sqrt{n}$ in $\log(M_1M_2)$ strictly larger than $B_1(\varepsilon)$.

A separate converse establishes~\eqref{eq:intro_main} for some channels with deficient rank or zero transition probabilities. We call a binary-input DM-MAC a \emph{generalized adder channel} if its output depends on the inputs only through their sum and the three possible sums induce linearly independent output distributions. For generalized adder channels, we prove~\eqref{eq:intro_main} for every $\alpha\in(0,1]$ for which a unique pair of input distributions with full support attains $C_\alpha$. The rank condition fails when the two optimal input distributions coincide, as they do for $\alpha=1$. In this case, opposite correlations of the two users' inputs at two channel uses can cancel at the output to first order.  The family in~\eqref{eq:dep_channel} shows why linear independence matters: there, too, the output depends on the inputs only through their sum, but the three possible sums induce linearly dependent output distributions, and dependent input symbols yield a second-order sum rate strictly above the single-letter constant composition bound for $\varepsilon<\frac{1}{2}$.

\subsection{Overview of the Converse Proof}

The final step of our proof explains what the preceding steps must establish. For $0<\alpha<1$, we apply Han's information-spectrum converse~\cite{han1998} with the user-1 and sum-rate constraints. It lower bounds the error probability in terms of the probability that either of two sums of information densities falls below its corresponding codebook-size threshold. Our task is therefore to obtain a joint Gaussian approximation for these sums with the correct dispersion matrix. Two difficulties arise: restricting a MAC code to a single joint type need not preserve the independence of the two users' codewords while retaining both logarithmic codebook sizes to within $o(\sqrt{n})$, and the symbols within each codeword may be dependent~\cite[Sec.~III-C]{tan2014dispersions}.

Figure~\ref{fig:roadmap} shows the steps of the proof. Unlike the strong converse proofs of Ahlswede~\cite{ahlswede1982elementary} and Kosut~\cite{kosut2022wringing}, our proof does not use wringing. Following Tan's converse for the Gaussian MAC~\cite[Prop.~10]{tan2026face}, we retain a rectangle, that is, a Cartesian product of two message subsets, at a loss of $o(\sqrt n)$ in each logarithmic codebook size. Under the uniform distribution on this rectangle, the two messages remain independent. Moreover, conditioning on correct decoding has little effect on the expectation of a product of bounded functions of the separate messages. For a code near capacity, we then show that the divergence from the output distribution conditioned on correct decoding to a product distribution on $\mc{Y}^n$ is $o(n)$. This is analogous to the divergence bound for the unconditional output distribution of good point-to-point codes under maximal error~\cite{polyanskiy2014empirical}. The divergence bound allows us to partition each codebook separately into cells whose labels have entropy $o(\sqrt n)$. Within each cell, linear projections of the centered codeword are sub-Gaussian and quadratic forms concentrate. A pair of cells is again a rectangle.

Just as a type fixes the sum of any given function of the symbols, each user's cell nearly fixes the contribution of that user's codeword alone to each of the two sums of information densities. After subtracting their conditional means given the pair of cell labels and normalizing by $\sqrt n$, we approximate the two sums in mean square, on average over the pairs of cells, by the sum of a noise term and an interaction term. Given the codewords, the noise term is a sum of independent random vectors. Each component of the interaction term is a bilinear form in the two independent centered codewords, analogous to their inner product in Tan's Gaussian MAC converses~\cite{tan2026corner,tan2026face}. Dependence between symbols at different channel uses can change the variance of this interaction. To control its effect, we first use the output divergence bound to control correlations between the outputs at different channel uses. The second and third conditions of~\thmref{thm:converse} transfer this bound to the inputs, showing that the input correlations contribute negligibly to the variance on average over the pairs of cells. A Gaussian comparison theorem~\cite{vanhandel2025} and a coupling~\cite{hua2026} then show that the interaction term is approximately Gaussian. Combining this approximation with a conditional central limit theorem for the channel noise yields a joint Gaussian approximation with the dispersion matrix of constant composition codes~\cite{scarlett2015cc}.

We adapt the auxiliary output distributions in Han's converse to each pair of cells while preserving the Gaussian approximation. This choice ensures that the conditional means of the user-1 and sum-rate information density sums, weighted by $1-\alpha$ and $\alpha$, respectively, sum to at most $nC_\alpha$. We then select a pair of cells on which the joint Gaussian approximation holds, the error probability is at most $\varepsilon+o(1)$, and the loss in each logarithmic codebook size is $o(\sqrt n)$. Applying Han's converse to the code restricted to this pair yields the upper bound $B_\alpha(\varepsilon)$ on the second-order coefficient. For $\alpha=1$, only the sum-rate constraint is needed in this final step.

\secref{sec:problem} states the problem, the known bounds, and the main result, gives the binary-input example, and compares constant composition coding with i.i.d.\ random coding. \secref{sec:converse} proves the converse, \secref{sec:dependent} presents channels for which dependent symbols improve the second-order sum rate, and \secref{sec:adder} treats generalized adder channels. \secref{sec:conclusion} discusses open problems for general DM-MACs and for the full second-order rate region.

\subsection{Notation} \label{sec:notation}

For a positive integer $m$, let $[m]\triangleq\{1,\dots,m\}$. As usual, $y^n\triangleq(y_1,\dots,y_n)$ denotes a length-$n$ sequence, and the input sequence of user $j\in\{1,2\}$ is $x_j^n\triangleq(x_{j,1},\dots,x_{j,n})$. Boldface letters denote real vectors and pairs of labels, and $\mathbf{0}$ is the all-zero vector. Matrices are written in sans-serif font. We write $\ms{A}>0$ when all entries of $\ms{A}$ are positive, $\ms{A}\succ0$ when $\ms{A}$ is positive definite, and $\ms{A}\preceq\ms{B}$ when $\ms{B}-\ms{A}$ is positive semidefinite. The identity matrix is $\ms{I}$, the Frobenius norm of $\ms{A}$ is $\|\ms{A}\|_{\mr{F}}$, and $\|\cdot\|$ denotes the Euclidean norm of a vector and the spectral norm of a matrix. The indicator function is $\1{\cdot}$.

The set of probability distributions on a finite alphabet $\mc{X}$ is $\mc{P}(\mc{X})$, and the distribution of a random variable $X$ is denoted by $P_X$. We identify a distribution on a finite alphabet with the vector of its probabilities. For $P_1\in\mc{P}(\mc{X}_1)$ and $P_2\in\mc{P}(\mc{X}_2)$, $P_1P_2$ denotes the product distribution on $\mc{X}_1\times\mc{X}_2$, and a joint distribution is written as the product of its factors, as in $P_XP_{Y|X}$. The binary entropy function is $h(x)\triangleq-x\log x-(1-x)\log(1-x)$ for $x\in[0,1]$. For a random vector $\mathbf{Z}$, $\Cov{\mathbf{Z}}$ denotes its covariance matrix, and $\Cov{\mathbf{Z},\mathbf{Z}'}\triangleq\E{(\mathbf{Z}-\E{\mathbf{Z}})(\mathbf{Z}'-\E{\mathbf{Z}'})^\top}$ denotes the cross-covariance matrix of two random vectors $\mathbf{Z}$ and $\mathbf{Z}'$. The Gaussian distribution with mean zero and covariance matrix $\ms{A}$ is $\mc{N}(\mathbf{0},\ms{A})$, and $\mc{N}(0,\sigma^2)$ in the scalar case. For $x\in\mathbb{R}$, $Q(x)$ is the probability that a standard Gaussian random variable is at least $x$, and $Q^{-1}$ is the inverse function of $Q$. All logarithms have base $e$. We use the standard asymptotic notation $O(\cdot)$ and $o(\cdot)$, with all limits taken as $n\to\infty$. Unless stated otherwise, the constants implied by $O(\cdot)$ depend only on the channel, on $\alpha$, and on $\varepsilon$.

\section{Problem Formulation and Main Result} \label{sec:problem}

\subsection{Channel Model and Code Definitions} \label{sec:model}

A two-user DM-MAC consists of two finite input alphabets $\mc{X}_1$ and $\mc{X}_2$, a finite output alphabet $\mc{Y}$, and a probability transition matrix $\ms{W}\in\mathbb{R}^{|\mc{X}_1||\mc{X}_2|\times|\mc{Y}|}$ with entries $\ms{W}(y|x_1,x_2)$~\cite[Sec.~15.3]{coverthomas}. The channel is memoryless, is used without feedback, and has no input cost constraint. Over $n$ channel uses, the probability of the output sequence $y^n\in\mc{Y}^n$ given the input sequences $x_1^n\in\mc{X}_1^n$ and $x_2^n\in\mc{X}_2^n$ is
\begin{align}
    \ms{W}^n(y^n|x_1^n,x_2^n)\triangleq\prod_{t=1}^{n}\ms{W}(y_t|x_{1,t},x_{2,t}). \label{eq:memoryless}
\end{align}

We use the standard definition of a DM-MAC code~\cite[Sec.~15.3]{coverthomas} under the average error probability criterion.

\begin{definition}[MAC Code] \label{def:code}
Fix $\varepsilon\in(0,1)$ and positive integers $n$, $M_1$, and $M_2$. An \emph{$(n,M_1,M_2,\varepsilon)$-code} for the DM-MAC consists of two encoding functions $f_j\colon[M_j]\to\mc{X}_j^n$, $j\in\{1,2\}$, and a decoding function $g\colon\mc{Y}^n\to[M_1]\times[M_2]$ such that
\begin{align}
    \Prob{(\nn{W}_1,\nn{W}_2)\neq(W_1,W_2)}\leq\varepsilon, \label{eq:avgerror}
\end{align}
where the messages $W_1$ and $W_2$ are independent and uniformly distributed on $[M_1]$ and $[M_2]$, respectively, the channel inputs are $X_j^n=f_j(W_j)$ for $j\in\{1,2\}$, and $(\nn{W}_1,\nn{W}_2)=g(Y^n)$ is the decoded message pair. Conditioned on $(X_1^n,X_2^n)=(x_1^n,x_2^n)$, the distribution of the channel output $Y^n$ is $\ms{W}^n(\cdot|x_1^n,x_2^n)$.
\end{definition}

\begin{definition} \label{def:Cstar}
Fix a weight $\alpha\in(0,1]$. For a blocklength $n$ and $\varepsilon\in(0,1)$, the maximum achievable weighted sum of the logarithms of the codebook sizes is
\begin{align}
    C_\alpha^*(n,\varepsilon)\triangleq\max\left\{\log M_1+\alpha\log M_2\colon\text{an }(n,M_1,M_2,\varepsilon)\text{-code exists}\right\}. \label{eq:Cstar}
\end{align}
\end{definition}

The weight $\alpha$ is fixed throughout the paper. The quantity $\frac{1}{n}C_\alpha^*(n,\varepsilon)$ corresponds to the largest achievable weighted sum rate in~\cite[eq.~(21)]{kosut2022wringing} with weights $(1,\alpha)$. The case $\alpha>1$ is covered by exchanging the two users and replacing $\alpha$ by~$\frac{1}{\alpha}$.

\subsection{Capacity Region and Weighted-Sum Capacity} \label{sec:first_order}

By~\cite[Th.~15.3.4]{coverthomas}, the capacity region $\mc{C}$ of the DM-MAC is the set of rate pairs $(R_1,R_2)$ with nonnegative entries that satisfy
\begin{align}
    R_1&\leq I(X_1;Y|X_2,U), \label{eq:region1}\\
    R_2&\leq I(X_2;Y|X_1,U), \label{eq:region2}\\
    R_1+R_2&\leq I(X_1,X_2;Y|U) \label{eq:region3}
\end{align}
for some distribution $P_UP_{X_1|U}P_{X_2|U}\ms{W}$ of $(U,X_1,X_2,Y)$. It suffices to let the time-sharing random variable $U$ take at most two values. Following~\cite[eq.~(23)]{kosut2022wringing}, we define the \emph{weighted-sum capacity} as
\begin{align}
    C_\alpha\triangleq\max_{(R_1,R_2)\in\mc{C}}\left(R_1+\alpha R_2\right). \label{eq:Calpha_def}
\end{align}

With a constant $U$, the inequalities~\eqref{eq:region1}--\eqref{eq:region3} describe the pentagon of rate pairs that a product input distribution $P_1P_2$ attains. The weighted-sum capacity is attained without time sharing, for the following reason. Since $\alpha\leq1$, every rate pair that satisfies~\eqref{eq:region1}--\eqref{eq:region3} also satisfies
\begin{align}
    R_1+\alpha R_2=(1-\alpha)R_1+\alpha(R_1+R_2)\leq(1-\alpha)I(X_1;Y|X_2,U)+\alpha I(X_1,X_2;Y|U), \label{eq:weighted_bound}
\end{align}
with equality at the corner point $(R_1,R_2)=(I(X_1;Y|X_2,U),I(X_2;Y|U))$ of the pentagon described by~\eqref{eq:region1}--\eqref{eq:region3}. The right-hand side of~\eqref{eq:weighted_bound} is the average, over the values $u$ of $U$, of the same combination of mutual informations evaluated for the product input distribution $P_{X_1|U=u}P_{X_2|U=u}$, and an average does not exceed its largest term. Therefore, a constant $U$ attains the maximum in~\eqref{eq:Calpha_def}, and
\begin{align}
    C_\alpha=\max_{P_1,P_2}\left\{(1-\alpha)I(X_1;Y|X_2)+\alpha I(X_1,X_2;Y)\right\}, \label{eq:Calpha}
\end{align}
where the maximum is over $P_1\in\mc{P}(\mc{X}_1)$ and $P_2\in\mc{P}(\mc{X}_2)$, and $(X_1,X_2,Y)\sim P_1P_2\ms{W}$.

\begin{figure}[t]
\centering
\begin{tikzpicture}[>={Stealth[length=2mm]}, x=1.45cm, y=1.45cm]
    % pentagon of P*
    \fill[black!10] (0,0) -- (3,0) -- (3,1.2) -- (1.8,2.4) -- (0,2.4) -- cycle;
    \draw[thick] (3,0) -- (3,1.2) -- (1.8,2.4) -- (0,2.4);
    % boundary of the capacity region
    \draw[dashed, thick] (0,3.05) .. controls (1.6,3.05) and (2.76,1.6) .. (3,1.2) .. controls (3.15,0.95) and (3.4,0.45) .. (3.4,0);
    % supporting line
    \draw[densely dotted, thick] (2.34,2.3) -- (3.72,0);
    % levels on the R2 axis
    \draw[thin, black!55] (0,1.2) -- (3,1.2);
    \draw[<->, thin] (0.55,1.2) -- (0.55,2.4);
    \node[right] at (0.55,1.8) {\footnotesize $I(X_1;X_2|Y)$};
    % axes
    \draw[->] (0,0) -- (4.6,0) node[below] {$R_1$};
    \draw[->] (0,0) -- (0,3.6) node[left] {$R_2$};
    % corner point
    \fill (3,1.2) circle (1.7pt);
    \node[right] at (3.08,1.28) {\footnotesize $\left(I(X_1;Y|X_2),I(X_2;Y)\right)$};
    % labels
    \node[below] at (2.75,0) {\footnotesize $I(X_1;Y|X_2)$};
    \node[left] at (0,2.4) {\footnotesize $I(X_2;Y|X_1)$};
    \node[left] at (0,1.2) {\footnotesize $I(X_2;Y)$};
    \node[above] at (1.0,2.5) {\footnotesize $\mc{C}$};
    \node[right] at (2.42,2.3) {\footnotesize $R_1+\alpha R_2=C_\alpha$};
\end{tikzpicture}
\caption{The pentagon of rate pairs that satisfy~\eqref{eq:region1}--\eqref{eq:region3} for the input distribution $P^\star$ and a constant $U$ (shaded), inside the capacity region $\mc{C}$, whose upper boundary is indicated by the dashed curve. For $\alpha<1$, the line $R_1+\alpha R_2=C_\alpha$ (dotted) touches $\mc{C}$ only at the corner point of the pentagon. The arrow marks the difference between $I(X_2;Y|X_1)$ and $I(X_2;Y)$, which equals $I(X_1;X_2|Y)$. All mutual informations are evaluated under $P_1^\star P_2^\star\ms{W}$.}
\label{fig:pentagon}
\end{figure}
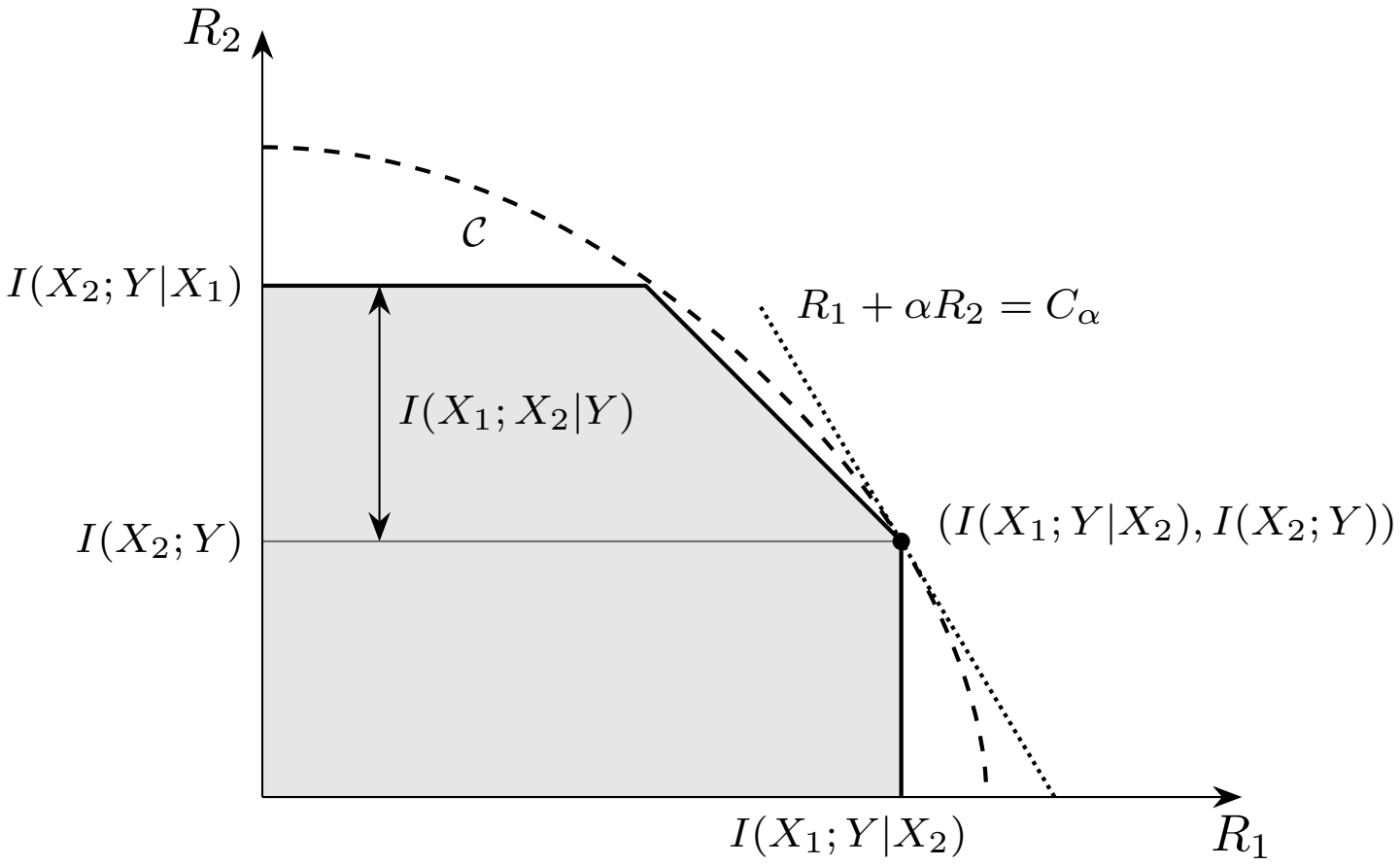

We assume throughout the paper that the maximum in~\eqref{eq:Calpha} is attained by a unique pair $(P_1^\star,P_2^\star)$, and we write $P^\star\triangleq P_1^\star P_2^\star$. Under this assumption, the right-hand side of~\eqref{eq:weighted_bound} equals $C_\alpha$ only if $P_{X_1|U=u}P_{X_2|U=u}=P^\star$ for every $u$ with $P_U(u)>0$. Figure~\ref{fig:pentagon} shows the pentagon of $P^\star$ and its corner point, which is the only rate pair in $\mc{C}$ that attains $C_\alpha$ when $\alpha<1$. When $\alpha=1$, every rate pair on the sum-rate face $R_1+R_2=C_1$ of this pentagon attains $C_1$.

By the strong converse of Dueck~\cite{dueck1981strong} and Ahlswede~\cite{ahlswede1982elementary}, the capacity region does not grow when the average error probability is allowed to be any fixed $\varepsilon\in(0,1)$. Hence, for every $\varepsilon\in(0,1)$,
\begin{align}
    C_\alpha^*(n,\varepsilon)=nC_\alpha+o(n). \label{eq:first_order}
\end{align}

\subsection{Existing Second-Order Bounds} \label{sec:prior}

We next review the known bounds on the $o(n)$ term in~\eqref{eq:first_order}. In the rest of this section, $(X_1,X_2,Y)\sim P_1^\star P_2^\star\ms{W}$. We denote the output distribution and the conditional output distributions given the input of one user as
\begin{align}
    P_Y^\star(y)&\triangleq\sum_{x_1\in\mc{X}_1}\sum_{x_2\in\mc{X}_2}P_1^\star(x_1)P_2^\star(x_2)\ms{W}(y|x_1,x_2), \label{eq:PY}\\
    P_{Y|X_1}^\star(y|x_1)&\triangleq\sum_{x_2\in\mc{X}_2}P_2^\star(x_2)\ms{W}(y|x_1,x_2), \label{eq:PY1}\\
    P_{Y|X_2}^\star(y|x_2)&\triangleq\sum_{x_1\in\mc{X}_1}P_1^\star(x_1)\ms{W}(y|x_1,x_2). \label{eq:PY2}
\end{align}
The user-1 and sum-rate information densities are
\begin{align}
    \imath_1(x_1,x_2,y)&\triangleq\log\frac{\ms{W}(y|x_1,x_2)}{P_{Y|X_2}^\star(y|x_2)}, \label{eq:i1}\\
    \imath_\Sigma(x_1,x_2,y)&\triangleq\log\frac{\ms{W}(y|x_1,x_2)}{P_Y^\star(y)}, \label{eq:iSigma}
\end{align}
and we write $\bm{\imath}\triangleq\left(\imath_1(X_1,X_2,Y),\imath_\Sigma(X_1,X_2,Y)\right)^\top$. Following~\cite[eq.~(13)]{scarlett2015cc}, we define the \emph{dispersion matrix} of $\bm{\imath}$ as
\begin{align}
    \ms{V}_\alpha\triangleq\Cov{\bm{\imath}}-\Cov{\E{\bm{\imath}\mid X_1}}-\Cov{\E{\bm{\imath}\mid X_2}}. \label{eq:V}
\end{align}
The first term is the covariance matrix that arises under i.i.d.\ random coding. In a constant composition code, the sum of $\E{\bm{\imath}\mid X_j}$ over the symbols of a codeword of user~$j$ depends only on the common type of the codewords. This part of the information densities does not fluctuate, and~\eqref{eq:V} removes its covariance matrix~\cite[Sec.~II-A]{scarlett2015cc}.

Scarlett \emph{et al.}~\cite{scarlett2015cc} analyze constant composition random coding, in which each user draws its codewords independently and uniformly from a type class. We state the consequence of their main result~\cite[Th.~1]{scarlett2015cc} for $C_\alpha^*(n,\varepsilon)$ under the condition
\begin{align}
    I(X_1;X_2|Y)>0. \label{eq:gap}
\end{align}
Since $X_1$ and $X_2$ are independent, $I(X_1;X_2|Y)=I(X_2;Y|X_1)-I(X_2;Y)$. Condition~\eqref{eq:gap} therefore states that the individual rate constraint of user~2 is inactive at the corner point in Figure~\ref{fig:pentagon}. Only the user-1 and sum-rate constraints then enter the second-order term.

Let $(G_1,G_\Sigma)^\top\sim\mc{N}(\mathbf{0},\ms{V}_\alpha)$, fix $\varepsilon\in(0,1)$, and let $(b_1,b_\Sigma)\in\mathbb{R}^2$ satisfy
\begin{align}
    \Prob{\{G_1\geq b_1\}\cap\{G_\Sigma\geq b_\Sigma\}}\geq1-\varepsilon. \label{eq:feasible}
\end{align}
Under~\eqref{eq:gap}, the achievability bound in~\cite[Th.~1]{scarlett2015cc}, evaluated at the corner point in Figure~\ref{fig:pentagon} for the input distributions $P_1^\star$ and $P_2^\star$ and a constant time-sharing random variable, shows that, for all sufficiently large $n$, there exists an $(n,M_1,M_2,\varepsilon)$-code whose codebook sizes satisfy
\begin{align}
    \log M_1&\geq nI(X_1;Y|X_2)+\sqrt{n}\,b_1+o(\sqrt{n}), \label{eq:scarlett1}\\
    \log(M_1M_2)&\geq nI(X_1,X_2;Y)+\sqrt{n}\,b_\Sigma+o(\sqrt{n}). \label{eq:scarlett2}
\end{align}
Since $\log M_1+\alpha\log M_2=(1-\alpha)\log M_1+\alpha\log(M_1M_2)$, it follows from~\eqref{eq:Calpha} that this code satisfies
\begin{align}
    \log M_1+\alpha\log M_2\geq nC_\alpha+\sqrt{n}\left((1-\alpha)b_1+\alpha b_\Sigma\right)+o(\sqrt{n}). \label{eq:weighted_code}
\end{align}
Optimizing the right-hand side of~\eqref{eq:weighted_code} over the pairs $(b_1,b_\Sigma)$ that satisfy~\eqref{eq:feasible} leads to the coefficient
\begin{align}
    B_\alpha(\varepsilon)\triangleq\sup\left\{(1-\alpha)b_1+\alpha b_\Sigma\colon(b_1,b_\Sigma)\in\mathbb{R}^2\text{ satisfies~\eqref{eq:feasible}}\right\}. \label{eq:B}
\end{align}

\begin{theorem}[Achievability bound~{\cite[Th.~1]{scarlett2015cc}}] \label{thm:ach}
Consider a DM-MAC that satisfies~\eqref{eq:gap}. Then, for every $\varepsilon\in(0,1)$,
\begin{align}
    C_\alpha^*(n,\varepsilon)\geq nC_\alpha+\sqrt{n}\,B_\alpha(\varepsilon)+o(\sqrt{n}). \label{eq:ach}
\end{align}
\end{theorem}

\begin{IEEEproof}
By~\eqref{eq:gap}, only the user-1 and sum-rate constraints hold with equality at the corner point in Figure~\ref{fig:pentagon}, and the dispersion matrix that~\cite[Th.~1]{scarlett2015cc} assigns to these two active constraints is $\ms{V}_\alpha$. The inner bound in~\cite[eq.~(20)]{scarlett2015cc}, taken with $\beta=0$ in the notation used there, then contains every pair $(b_1,b_\Sigma-b_1)$ such that $(b_1,b_\Sigma)$ satisfies~\eqref{eq:feasible}, which gives the codes in~\eqref{eq:scarlett1} and~\eqref{eq:scarlett2}. For each such pair, we subtract $nC_\alpha$ in~\eqref{eq:weighted_code}, divide by $\sqrt n$, and take the limit inferior. Taking the supremum over the pairs then gives~\eqref{eq:ach}.
\end{IEEEproof}

On the converse side, for every DM-MAC and every $\varepsilon\in(0,1)$, Kosut's bound~\cite[Th.~9]{kosut2022wringing} gives
\begin{align}
    C_\alpha^*(n,\varepsilon)\leq nC_\alpha+O(\sqrt{n}). \label{eq:kosut}
\end{align}

In~\cite[Th.~1]{wei2021wringing}, Wei and Kosut state that, for a DM-MAC in which a unique product input distribution maximizes $I(X_1,X_2;Y)$, every code with blocklength $n$, codebook sizes $M_1$ and $M_2$, and maximal error probability $\varepsilon\in(0,1)$ satisfies
\begin{align}
    \log(M_1M_2)\leq nC_1-\sqrt{n\,\E{\Var{\imath_\Sigma(X_1,X_2,Y)\mid X_1,X_2}}}\,Q^{-1}(\varepsilon)+o(\sqrt{n}), \label{eq:weikosut}
\end{align}
where all quantities are evaluated for $\alpha=1$. This bound does not apply to codes that satisfy only the average error probability constraint~\eqref{eq:avgerror}.

\subsection{Main Result} \label{sec:main}

Our main result is a converse bound that matches \thmref{thm:ach} for DM-MACs with $\ms{W}>0$ that satisfy~\eqref{eq:gap} and two further conditions on what the channel outputs reveal about the inputs.

The first of these two conditions involves the matrices $\ms{P}^\star_{Y|X_1}\in\mathbb{R}^{|\mc{X}_1|\times|\mc{Y}|}$ and $\ms{P}^\star_{Y|X_2}\in\mathbb{R}^{|\mc{X}_2|\times|\mc{Y}|}$ whose rows are the conditional output distributions $P^\star_{Y|X_1}(\cdot|x_1)$, $x_1\in\mc{X}_1$, in~\eqref{eq:PY1} and $P^\star_{Y|X_2}(\cdot|x_2)$, $x_2\in\mc{X}_2$, in~\eqref{eq:PY2}. It requires that
\begin{align}
    \rank\begin{bmatrix}\ms{P}^\star_{Y|X_1}\\[2pt]\ms{P}^\star_{Y|X_2}\end{bmatrix}=|\mc{X}_1|+|\mc{X}_2|-1. \label{eq:rank}
\end{align}
The $|\mc{X}_1|+|\mc{X}_2|$ rows of the matrix in~\eqref{eq:rank} always satisfy one linear relation, because the average of the rows of $\ms{P}^\star_{Y|X_1}$ with weights $P_1^\star$ and the average of the rows of $\ms{P}^\star_{Y|X_2}$ with weights $P_2^\star$ are both equal to $P_Y^\star$. Condition~\eqref{eq:rank} states that the rows satisfy no other linear relation, which requires $|\mc{Y}|\geq|\mc{X}_1|+|\mc{X}_2|-1$. In particular, every nonzero perturbation of the pair of input distributions $(P_1^\star,P_2^\star)$ changes the output distribution $P_Y^\star$ to first order.

The other condition concerns two channel uses. For $j\in\{1,2\}$, let $(X_j,X_j')$ be a pair of inputs of user~$j$ with joint distribution $P_{X_jX_j'}$ such that both $X_j$ and $X_j'$ have distribution $P_j^\star$, and let the pairs $(X_1,X_1')$ and $(X_2,X_2')$ be independent. The outputs $Y$ and $Y'$ of two channel uses with inputs $(X_1,X_2)$ and $(X_1',X_2')$ have the joint distribution
\begin{align}
    P_{YY'}(y,y')=\sum_{x_1,x_1'\in\mc{X}_1}\,\sum_{x_2,x_2'\in\mc{X}_2}P_{X_1X_1'}(x_1,x_1')P_{X_2X_2'}(x_2,x_2')\ms{W}(y|x_1,x_2)\ms{W}(y'|x_1',x_2'), \label{eq:twouse_law}
\end{align}
and each of them has distribution $P_Y^\star$. The condition requires that, for all such $P_{X_1X_1'}$ and $P_{X_2X_2'}$,
\begin{align}
    P_{YY'}=P_Y^\star P_Y^\star\quad\text{only if}\quad P_{X_1X_1'}=P_1^\star P_1^\star\ \text{ and }\ P_{X_2X_2'}=P_2^\star P_2^\star. \label{eq:twouse}
\end{align}

Condition~\eqref{eq:twouse} ensures that dependence between the inputs of a user at two channel uses produces dependence between the corresponding outputs, and condition~\eqref{eq:rank} ensures that this holds to first order when the dependence between the inputs is weak. We use these properties to bound correlations between symbols of a codeword at different channel uses in terms of the corresponding output correlations.

\begin{theorem}[Converse bound] \label{thm:converse}
Fix $\alpha\in(0,1]$. Consider a DM-MAC with $\ms{W}>0$ for which the maximum in~\eqref{eq:Calpha} is attained by a unique product distribution $P^\star$, and suppose that~\eqref{eq:gap},~\eqref{eq:rank}, and~\eqref{eq:twouse} hold. Then, for every $\varepsilon\in(0,1)$,
\begin{align}
    C_\alpha^*(n,\varepsilon)\leq nC_\alpha+\sqrt{n}\,B_\alpha(\varepsilon)+o(\sqrt{n}). \label{eq:converse}
\end{align}
\end{theorem}

\begin{IEEEproof}
See \secref{sec:converse}.
\end{IEEEproof}

Fix $\alpha\in(0,1]$ and consider channels for which a maximizing product input gives both users positive rates at the corner in Figure~\ref{fig:pentagon}. If $|\mc{Y}|\geq|\mc{X}_1|+|\mc{X}_2|-1$, the hypotheses of \thmref{thm:converse} hold for Lebesgue-almost every such channel.

Combining Theorems~\ref{thm:ach} and~\ref{thm:converse} gives the second-order term of $C_\alpha^*(n,\varepsilon)$.

\begin{corollary} \label{cor:expansion}
Under the conditions of \thmref{thm:converse}, for every $\varepsilon\in(0,1)$,
\begin{align}
    C_\alpha^*(n,\varepsilon)=nC_\alpha+\sqrt{n}\,B_\alpha(\varepsilon)+o(\sqrt{n}). \label{eq:expansion}
\end{align}
\end{corollary}

\begin{figure}[t]
\centering
\begin{tikzpicture}[>={Stealth[length=2mm]}, x=1.5cm, y=1.5cm]
    % feasible set
    \fill[black!10] (-4.2,-3.3) -- (-4.2,-1.282) -- (-3.900,-1.282) -- (-3.600,-1.282) -- (-3.300,-1.283) -- (-3.000,-1.285) -- (-2.700,-1.292) -- (-2.400,-1.310) -- (-2.300,-1.320) -- (-2.214,-1.331) -- (-2.128,-1.346) -- (-2.042,-1.364) -- (-1.955,-1.388) -- (-1.869,-1.418) -- (-1.783,-1.457) -- (-1.697,-1.508) -- (-1.611,-1.577) -- (-1.542,-1.651) -- (-1.490,-1.724) -- (-1.439,-1.821) -- (-1.404,-1.906) -- (-1.370,-2.019) -- (-1.352,-2.094) -- (-1.335,-2.188) -- (-1.318,-2.317) -- (-1.301,-2.522) -- (-1.290,-2.800) -- (-1.284,-3.170) -- (-1.283,-3.3) -- cycle;
    \draw[thick] plot[smooth] coordinates {(-4.2,-1.282) (-3.900,-1.282) (-3.600,-1.282) (-3.300,-1.283) (-3.000,-1.285) (-2.700,-1.292) (-2.400,-1.310) (-2.300,-1.320) (-2.214,-1.331) (-2.128,-1.346) (-2.042,-1.364) (-1.955,-1.388) (-1.869,-1.418) (-1.783,-1.457) (-1.697,-1.508) (-1.611,-1.577) (-1.542,-1.651) (-1.490,-1.724) (-1.439,-1.821) (-1.404,-1.906) (-1.370,-2.019) (-1.352,-2.094) (-1.335,-2.188) (-1.318,-2.317) (-1.301,-2.522) (-1.290,-2.800) (-1.284,-3.170) (-1.283,-3.3)};
    % horizontal asymptote
    \draw[densely dotted, thick] (-4.2,-1.2816) -- (0,-1.2816);
    % supporting line and the line of the scalar bound
    \draw[dashed, thick] (-3.3,-0.439) -- (0.35,-2.873);
    \draw[dash dot] (-2.7,-0.002) -- (0.35,-2.036);
    % axes
    \draw[->] (-4.4,0) -- (0.9,0) node[below] {$b_1$};
    \draw[->] (0,-3.4) -- (0,0.5) node[left] {$b_\Sigma$};
    % optimal pair
    \fill (-1.704,-1.503) circle (1.7pt);
    % labels
    \node[right] at (0.37,-2.9) {\footnotesize $(1-\alpha)b_1+\alpha b_\Sigma=B_\alpha(\varepsilon)$};
\end{tikzpicture}
\caption{The pairs $(b_1,b_\Sigma)$ that satisfy~\eqref{eq:feasible} (shaded), drawn for a positive definite $\ms{V}_\alpha$ and $\varepsilon<\frac{1}{2}$. For $\alpha<1$, the supremum in~\eqref{eq:B} is attained at the point where the line $(1-\alpha)b_1+\alpha b_\Sigma=B_\alpha(\varepsilon)$ (dashed) touches the boundary of the shaded set. The parallel line on which $(1-\alpha)b_1+\alpha b_\Sigma$ equals the right-hand side of~\eqref{eq:scalar_bound} (dash-dotted) lies above it. For $\alpha=1$, the set has the same form, the objective in~\eqref{eq:B} is $b_\Sigma$, and the supremum is the height of the horizontal asymptote of the boundary (dotted), which is approached as $b_1\to-\infty$.}
\label{fig:thresholds}
\end{figure}
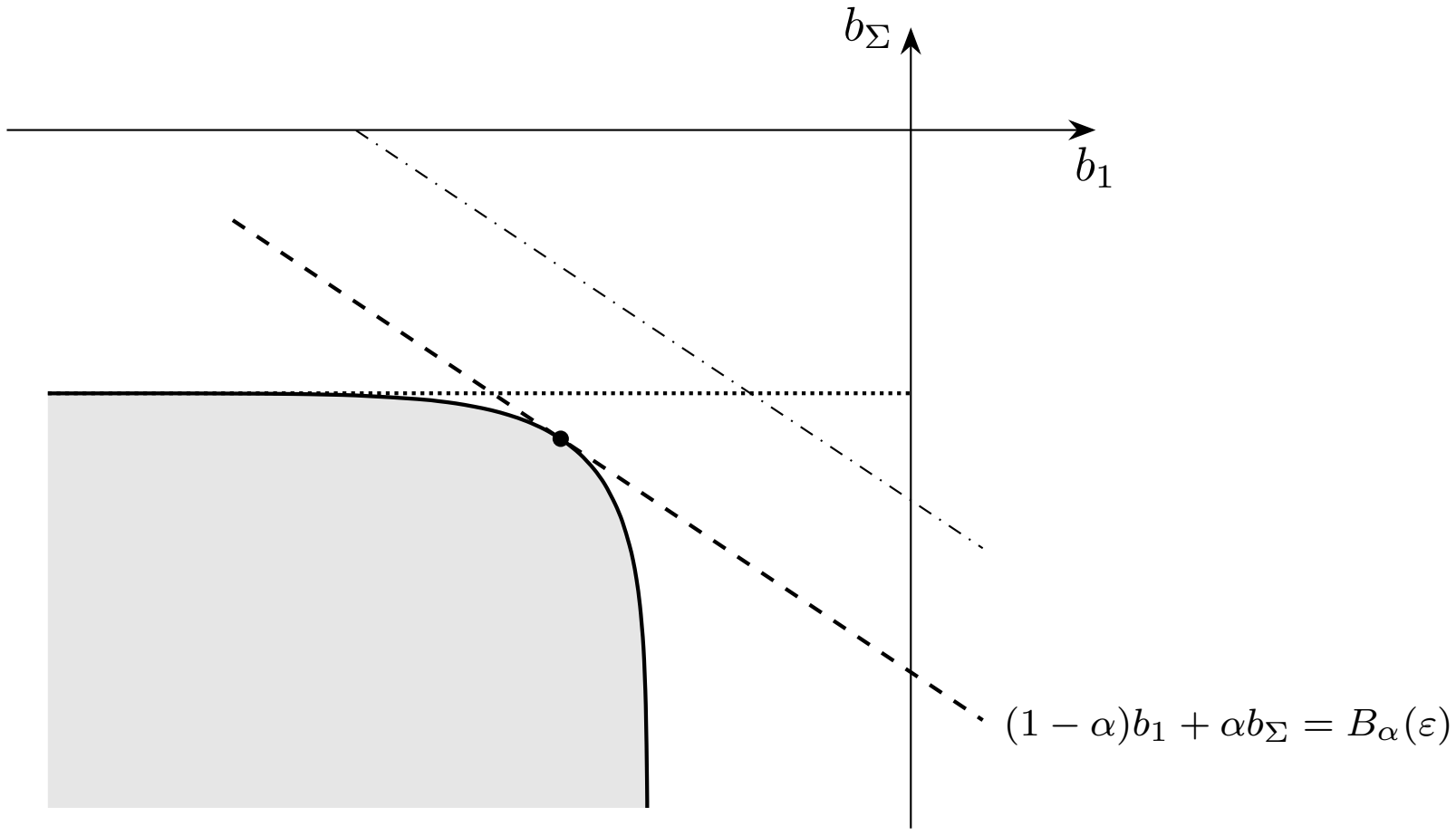

The coefficient $B_\alpha(\varepsilon)$ is related to $Q^{-1}(\varepsilon)$ as follows. Define the weighted combination of the two information densities
\begin{align}
    \imath^{(\alpha)}(x_1,x_2,y)\triangleq(1-\alpha)\imath_1(x_1,x_2,y)+\alpha\imath_\Sigma(x_1,x_2,y), \label{eq:ialpha}
\end{align}
whose expectation is $C_\alpha$ by~\eqref{eq:Calpha}. The optimality conditions of the maximization in~\eqref{eq:Calpha} imply that
\begin{align}
    \E{\imath^{(\alpha)}(X_1,X_2,Y)\mid X_j}=C_\alpha\quad\text{almost surely for }j\in\{1,2\}. \label{eq:optimality}
\end{align}
By~\eqref{eq:V}, the variance of $(1-\alpha)G_1+\alpha G_\Sigma$ is therefore $\Var{\imath^{(\alpha)}(X_1,X_2,Y)}$.

For $\alpha=1$, $\imath^{(1)}=\imath_\Sigma$ by~\eqref{eq:ialpha}, and the weight of $b_1$ in~\eqref{eq:B} is zero. The supremum is approached as $b_1\to-\infty$, where~\eqref{eq:feasible} reduces to $\Prob{G_\Sigma\geq b_\Sigma}\geq1-\varepsilon$, as Figure~\ref{fig:thresholds} illustrates. Hence,
\begin{align}
    B_1(\varepsilon)=-\sqrt{\Var{\imath_\Sigma(X_1,X_2,Y)}}\,Q^{-1}(\varepsilon), \label{eq:B1}
\end{align}
and~\eqref{eq:expansion} becomes
\begin{align}
    C_1^*(n,\varepsilon)=nC_1-\sqrt{n\Var{\imath_\Sigma(X_1,X_2,Y)}}\,Q^{-1}(\varepsilon)+o(\sqrt{n}). \label{eq:alpha_one}
\end{align}

For $\alpha<1$, both weights in~\eqref{eq:B} are positive, and $B_\alpha(\varepsilon)$ depends on the joint distribution of $G_1$ and $G_\Sigma$. The event in~\eqref{eq:feasible} is contained in the event $\{(1-\alpha)G_1+\alpha G_\Sigma\geq(1-\alpha)b_1+\alpha b_\Sigma\}$, which gives
\begin{align}
    B_\alpha(\varepsilon)\leq-\sqrt{\Var{\imath^{(\alpha)}(X_1,X_2,Y)}}\,Q^{-1}(\varepsilon). \label{eq:scalar_bound}
\end{align}
When $\ms{V}_\alpha\succ0$, the inequality is strict, and a normal approximation based on the variance of $\imath^{(\alpha)}(X_1,X_2,Y)$ alone overestimates $C_\alpha^*(n,\varepsilon)$. Figure~\ref{fig:thresholds} shows the pair that attains the supremum and the difference between the two sides of~\eqref{eq:scalar_bound}.

\corref{cor:expansion} determines the coefficient of $\sqrt{n}$ that~\eqref{eq:kosut} leaves open, for the channels that satisfy the conditions of \thmref{thm:converse}. For $\alpha=1$, \thmref{thm:converse} also applies to the codes with maximal error probability $\varepsilon$ in~\eqref{eq:weikosut}, since every such code satisfies~\eqref{eq:avgerror}. By the law of total variance, the variance in~\eqref{eq:alpha_one} exceeds the one in~\eqref{eq:weikosut} by $\Var{\E{\imath_\Sigma(X_1,X_2,Y)\mid X_1,X_2}}$. When this difference is positive and $\varepsilon<\frac{1}{2}$, \eqref{eq:converse} is therefore the tighter of the two upper bounds for these codes.

Kosut's upper bound~\cite[Th.~9]{kosut2022wringing} on the coefficient of $\sqrt n$ can exceed $B_\alpha(\varepsilon)$. Wringing allows a dependence of order $n^{-\frac{1}{2}}$ between the users' inputs. Since this dependence can increase the weighted sum rate to first order, the upper bound on the coefficient contains a term that depends on the derivative at zero of the weighted-sum capacity with respect to the permitted dependence. Moreover, in the asymptotic analysis of his joint hypothesis test, Kosut bounds the individual rates and the sum rate separately. The Gaussian quantile is evaluated at $\lambda>\varepsilon$, the cutoff on the error probability of the retained message pairs. In~\cite[Sec.~VII]{kosut2022wringing}, Kosut suggests exploiting how the error probability varies with the message pair. We use these probabilities to select a rectangle and, for $\alpha<1$, recover the joint Gaussian probability in~\eqref{eq:feasible} at the prescribed $\varepsilon$.

\thmref{thm:converse} shows that, for the channels it covers, neither time sharing nor dependence between the symbols of a codeword improves the coefficient that constant composition codes whose types approach $(P_1^\star,P_2^\star)$ achieve. For $\alpha=1$, i.i.d.\ random coding~\cite[Th.~4]{tan2014dispersions} attains the same coefficient: by~\eqref{eq:optimality}, $\E{\imath_\Sigma(X_1,X_2,Y)\mid X_j}=C_1$ for $j\in\{1,2\}$. The subtractions in~\eqref{eq:V} therefore leave the sum-rate variance unchanged, and this variance alone determines $B_1(\varepsilon)$. For $\alpha<1$,~\eqref{eq:optimality} fixes only the weighted combination of the two conditional means given the input of either user. The matrices subtracted in~\eqref{eq:V} need not vanish, and i.i.d.\ random coding at $P^\star$ can then give a smaller coefficient of $\sqrt{n}$ in $\log M_1+\alpha\log M_2$ than constant composition coding. A different question arises if the first-order rates $(R_1,R_2)$ are prescribed. One then asks how large the two codebooks can be simultaneously at second order~\cite{scarlett2015cc,tan2026corner}.

\subsection{A Binary-Input Example} \label{sec:example}

Let $\mc{X}_1=\mc{X}_2=\{0,1\}$ and $\mc{Y}=\{0,1\}^2$, write an output as $y=(y^{(1)},y^{(2)})$, and let
\begin{align}
    Y=\left(X_1\oplus E_1,\,X_2\oplus E_2\right), \label{eq:example}
\end{align}
where $\oplus$ is addition modulo two and the noise pair $(E_1,E_2)$ is independent of the inputs, with a distribution $P_E$ that satisfies
\begin{align}
    P_E>0,\qquad P_{E_1}(0)\neq\frac{1}{2},\qquad P_{E_2}(0)\neq\frac{1}{2},\qquad P_E\neq P_{E_1}P_{E_2}. \label{eq:example_noise}
\end{align}
Each input passes through its own binary additive noise, and the dependence between the two noises couples the users. If $E_1$ and $E_2$ were independent, the channel would consist of two separate binary channels, and~\eqref{eq:gap} would fail.

\begin{proposition} \label{prop:example}
For every $\alpha\in(0,1]$, the DM-MAC~\eqref{eq:example} satisfies the conditions of \thmref{thm:converse}, with $P_1^\star$ and $P_2^\star$ uniform on $\{0,1\}$.
\end{proposition}

\begin{IEEEproof}
Positivity of $\ms{W}$ is the first condition in~\eqref{eq:example_noise}. For $j\in\{1,2\}$,
\begin{align}
    P_{Y^{(j)}}(0)-\frac{1}{2}=\left(2P_{X_j}(0)-1\right)\left(P_{E_j}(0)-\frac{1}{2}\right), \label{eq:example_bias}
\end{align}
so $Y^{(j)}$ is uniform if and only if $X_j$ is. Given $(X_1,X_2)$, $Y$ is a one-to-one function of $(E_1,E_2)$, and given $X_2$, $Y$ is a one-to-one function of $(X_1\oplus E_1,E_2)$, which is independent of $X_2$. Hence,
\begin{align}
    I(X_1,X_2;Y)&=H(Y)-H(Y|X_1,X_2)=H(Y)-H(E_1,E_2)\leq\log4-H(E_1,E_2), \label{eq:example_sum}\\
    I(X_1;Y|X_2)&=H(Y|X_2)-H(Y|X_1,X_2)=H(X_1\oplus E_1,E_2)-H(E_1,E_2)\leq\log2+H(E_2)-H(E_1,E_2). \label{eq:example_one}
\end{align}
Both bounds hold with equality for uniform inputs, and~\eqref{eq:example_sum} holds with equality only if $Y$, hence each $X_j$, is uniform. As $\alpha>0$, the two uniform distributions are the unique maximizers in~\eqref{eq:Calpha}. Under them, $Y$ is uniform and independent of $(E_1,E_2)$, and $X_j=Y^{(j)}\oplus E_j$, so
\begin{align}
    I(X_1;X_2|Y)=I(E_1;E_2)>0, \label{eq:example_gap}
\end{align}
which is~\eqref{eq:gap}. For~\eqref{eq:rank}, the matrix $\ms{P}^\star_{Y|X_1}$ with entries $\frac{1}{2}P_{E_1}(y^{(1)}\oplus x_1)$ has two linearly independent rows, since $P_{E_1}(0)\neq P_{E_1}(1)$, and they span the functions of $y^{(1)}$. Likewise, the rows of $\ms{P}^\star_{Y|X_2}$ span the functions of $y^{(2)}$, and the two spans, which intersect in the constant functions, together have dimension $3=|\mc{X}_1|+|\mc{X}_2|-1$. For~\eqref{eq:twouse}, let the pairs $(X_j,X_j')$ have uniform marginals. The first coordinates $(Y^{(1)},Y'^{(1)})$ depend only on $(X_1,X_1')$ and on the noises of user~1 at the two channel uses, so
\begin{align}
    \E{(-1)^{Y^{(1)}+Y'^{(1)}}}=\E{(-1)^{X_1+X_1'}}\left(\E{(-1)^{E_1}}\right)^2. \label{eq:example_twouse}
\end{align}
If $P_{YY'}=P_Y^\star P_Y^\star$, the left-hand side of~\eqref{eq:example_twouse} is zero, and $\E{(-1)^{E_1}}\neq0$ by~\eqref{eq:example_noise}, so $(-1)^{X_1}$ and $(-1)^{X_1'}$ are uncorrelated, which for binary variables with uniform marginals means $P_{X_1X_1'}=P_1^\star P_1^\star$. The same argument applies to user~2.
\end{IEEEproof}

\begin{figure}[t]
\centering
\input{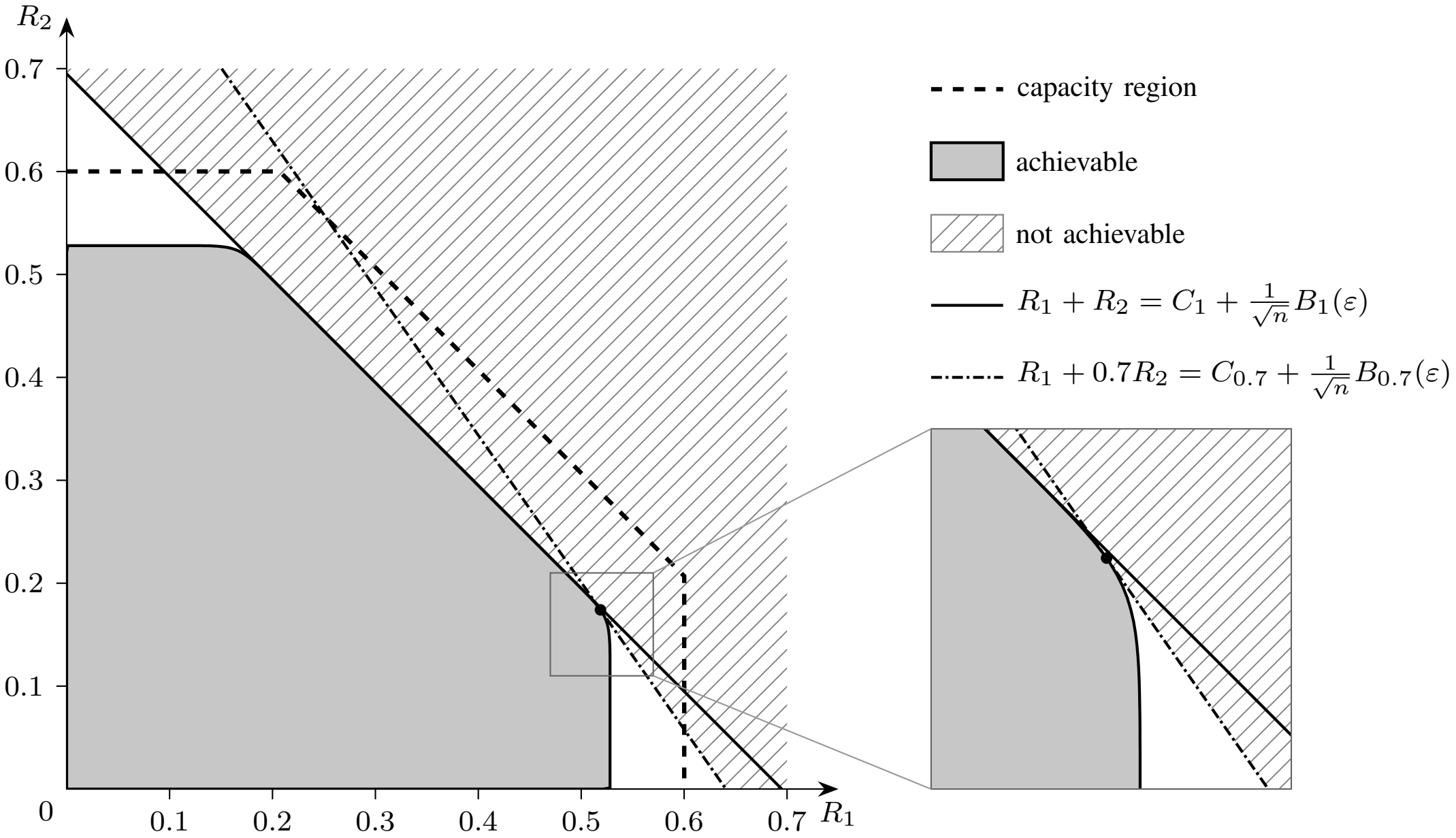}
\caption{Rate pairs $(R_1,R_2)=(\frac{1}{n}\log M_1,\frac{1}{n}\log M_2)$, in nats per channel use, for the DM-MAC~\eqref{eq:example} with $P_E(0,0)=0.8$, $P_E(0,1)=P_E(1,0)=0.01$, and $P_E(1,1)=0.18$, at blocklength $n=500$ and $\varepsilon=10^{-3}$. The shaded region is the inner bound in~\cite[Th.~2]{scarlett2015cc} for constant composition codes with uniform types. The hatched rate pairs lie above at least one of the two lines $R_1+\alpha R_2=C_\alpha+\frac{1}{\sqrt{n}}B_\alpha(\varepsilon)$ given by \thmref{thm:converse} for $\alpha=1$ and $\alpha=0.7$. At the scale of the figure, the line for $\alpha=1$ touches the shaded region along its sum-rate face, and the line for $\alpha=0.7$ touches it at the dot, which the inset magnifies. The labels ``achievable'' and ``not achievable'' refer to the bounds with the $o(\sqrt{n})$ terms in the logarithms of the codebook sizes omitted.}
\label{fig:region}
\end{figure}

By Proposition~\ref{prop:example} and \corref{cor:expansion}, the expansion~\eqref{eq:expansion} holds for the DM-MAC~\eqref{eq:example} for every $\alpha\in(0,1]$ and $\varepsilon\in(0,1)$. Figure~\ref{fig:region} illustrates this for one noise distribution.

Let $B_\alpha^{\mr{iid}}(\varepsilon)$ be~\eqref{eq:B} with $(G_1,G_\Sigma)^\top\sim\mc{N}(\mathbf{0},\Cov{\bm{\imath}})$ in~\eqref{eq:feasible}. Under~\eqref{eq:gap}, this is the coefficient of the i.i.d.\ random coding bound at $P^\star$~\cite[Th.~4]{tan2014dispersions},~\cite[Rem.~6]{scarlett2015cc}. The following comparison holds for every DM-MAC. It does not follow from $\ms{V}_\alpha\preceq\Cov{\bm{\imath}}$ alone, since for $\varepsilon>\frac{1}{2}$, a larger covariance matrix in~\eqref{eq:feasible} can increase the supremum in~\eqref{eq:B}. Instead, when $0<\alpha<1$ and $\Cov{\bm{\imath}}\neq\ms{V}_\alpha$, the proof starts from a pair $(b_1,b_\Sigma)$ that attains the supremum defining $B_\alpha^{\mr{iid}}(\varepsilon)$ and finds a pair with the same weighted sum $(1-\alpha)b_1+\alpha b_\Sigma$ at which the probability in~\eqref{eq:feasible}, with $\ms{V}_\alpha$, exceeds $1-\varepsilon$, so that the weighted sum can still be increased.

\begin{proposition} \label{prop:iid}
For every $\varepsilon\in(0,1)$, $B_\alpha^{\mr{iid}}(\varepsilon)\leq B_\alpha(\varepsilon)$, with equality if and only if $\alpha=1$ or $\Cov{\bm{\imath}}=\ms{V}_\alpha$.
\end{proposition}

\begin{IEEEproof}
By~\eqref{eq:V}, $\Cov{\bm{\imath}}-\ms{V}_\alpha$ is the sum of the covariance matrices of $\E{\bm{\imath}\mid X_1}$ and $\E{\bm{\imath}\mid X_2}$. By~\eqref{eq:optimality}, $(1-\alpha,\,\alpha)\,\E{\bm{\imath}\mid X_j}=\E{\imath^{(\alpha)}(X_1,X_2,Y)\mid X_j}$ is constant for $j\in\{1,2\}$. Hence, both covariance matrices map $(1-\alpha,\,\alpha)^\top$ to zero, and so
\begin{align}
    \Cov{\bm{\imath}}-\ms{V}_\alpha=c_{\mr{D}}\left(\alpha,\,-(1-\alpha)\right)^\top\left(\alpha,\,-(1-\alpha)\right) \label{eq:iid_rank}
\end{align}
for some $c_{\mr{D}}\geq0$. Equality is immediate if $c_{\mr{D}}=0$. If $\alpha=1$,~\eqref{eq:iid_rank} leaves the variance of $G_\Sigma$ unchanged, so equality follows from~\eqref{eq:B1}.

Suppose now that $0<\alpha<1$ and $c_{\mr{D}}>0$. Let $S\sim\mc{N}(0,c_{\mr{D}})$ be independent of $(G_1,G_\Sigma)^\top\sim\mc{N}(\mathbf{0},\ms{V}_\alpha)$. By~\eqref{eq:iid_rank}, $(G_1+\alpha S,\,G_\Sigma-(1-\alpha)S)^\top\sim\mc{N}(\mathbf{0},\Cov{\bm{\imath}})$. Let $(b_1,b_\Sigma)$ attain the supremum defining $B_\alpha^{\mr{iid}}(\varepsilon)$, which exists since the feasible set is closed and bounded above in each coordinate and both weights are positive. Define
\begin{align}
    f(z)\triangleq\Prob{\{G_1>b_1-\alpha z\}\cap\{G_\Sigma>b_\Sigma+(1-\alpha)z\}}. \label{eq:iid_shift}
\end{align}
By~\eqref{eq:iid_rank}, since $c_{\mr{D}}>0$ and $0<\alpha<1$, both components of the Gaussian vector with covariance matrix $\Cov{\bm{\imath}}$ have positive variance, so making the inequalities in~\eqref{eq:feasible} strict does not change the probability there, and $\E{f(S)}\geq1-\varepsilon$. As $f(z)\to0$ when $|z|\to\infty$ and $S$ has full support, there exists $z\in\mathbb{R}$ such that $f(z)>1-\varepsilon$. By continuity of probability from below, for some $\delta>0$, the pair $(b_1-\alpha z+\delta,b_\Sigma+(1-\alpha)z+\delta)$ satisfies~\eqref{eq:feasible}. Its weighted sum is $B_\alpha^{\mr{iid}}(\varepsilon)+\delta$, proving the strict inequality.
\end{IEEEproof}

For the DM-MAC in~\eqref{eq:example}, $B_\alpha^{\mr{iid}}(\varepsilon)=B_\alpha(\varepsilon)$, since, under the uniform input distributions, $\imath_1(X_1,X_2,Y)$ and $\imath_\Sigma(X_1,X_2,Y)$ are functions of the noise pair $(E_1,E_2)$, which is independent of $(X_1,X_2)$, and therefore $\E{\bm{\imath}\mid X_1}=\E{\bm{\imath}\mid X_2}=\E{\bm{\imath}}$ and $\Cov{\bm{\imath}}=\ms{V}_\alpha$ by~\eqref{eq:V}. When the noise of user~1 depends on $X_2$, the inequality in Proposition~\ref{prop:iid} can be strict. Let $\alpha=\frac{1}{2}$, and let $Y$ be as in~\eqref{eq:example}, except that, given $(X_1,X_2)$, $E_1$ and $E_2$ are independent with $\Prob{E_1=1\mid X_1,X_2}=\frac{1+3X_2}{10}$ and $\Prob{E_2=1\mid X_1,X_2}=\frac{1}{10}$. Here, $P_1^\star(1)=\frac{1}{2}$, $P_2^\star(1)\approx0.244$, the conditions of \thmref{thm:converse} hold, and $\E{\imath_1(X_1,X_2,Y)\mid X_2}=\log2-h(\frac{1+3X_2}{10})$ is not constant, so $\Cov{\bm{\imath}}\neq\ms{V}_\alpha$ by~\eqref{eq:V}. Numerically,
\begin{align}
    B_{\frac{1}{2}}^{\mr{iid}}(0.1)\approx-1.102<-1.061\approx B_{\frac{1}{2}}(0.1),\qquad B_{\frac{1}{2}}^{\mr{iid}}(0.9)\approx0.622<0.647\approx B_{\frac{1}{2}}(0.9). \label{eq:iid_example}
\end{align}
\section{Proof of \texorpdfstring{\thmref{thm:converse}}{Theorem 2}} \label{sec:converse}

Parts~A to~C of this section take $\alpha\in(0,1)$, and Part~D extends their argument to $\alpha=1$. We fix $\varepsilon\in(0,1)$ and, for every blocklength $n$, an $(n,M_{1,n},M_{2,n},\varepsilon)$-code that attains the maximum in~\eqref{eq:Cstar}. By \thmref{thm:ach}, which applies by~\eqref{eq:gap}, these codes satisfy
\begin{align}
    \log M_{1,n}+\alpha\log M_{2,n}\geq nC_\alpha-O(\sqrt{n}), \label{eq:lower}
\end{align}
and we have to show that
\begin{align}
    \limsup_{n\to\infty}\frac{\log M_{1,n}+\alpha\log M_{2,n}-nC_\alpha}{\sqrt{n}}\leq B_\alpha(\varepsilon). \label{eq:target}
\end{align}

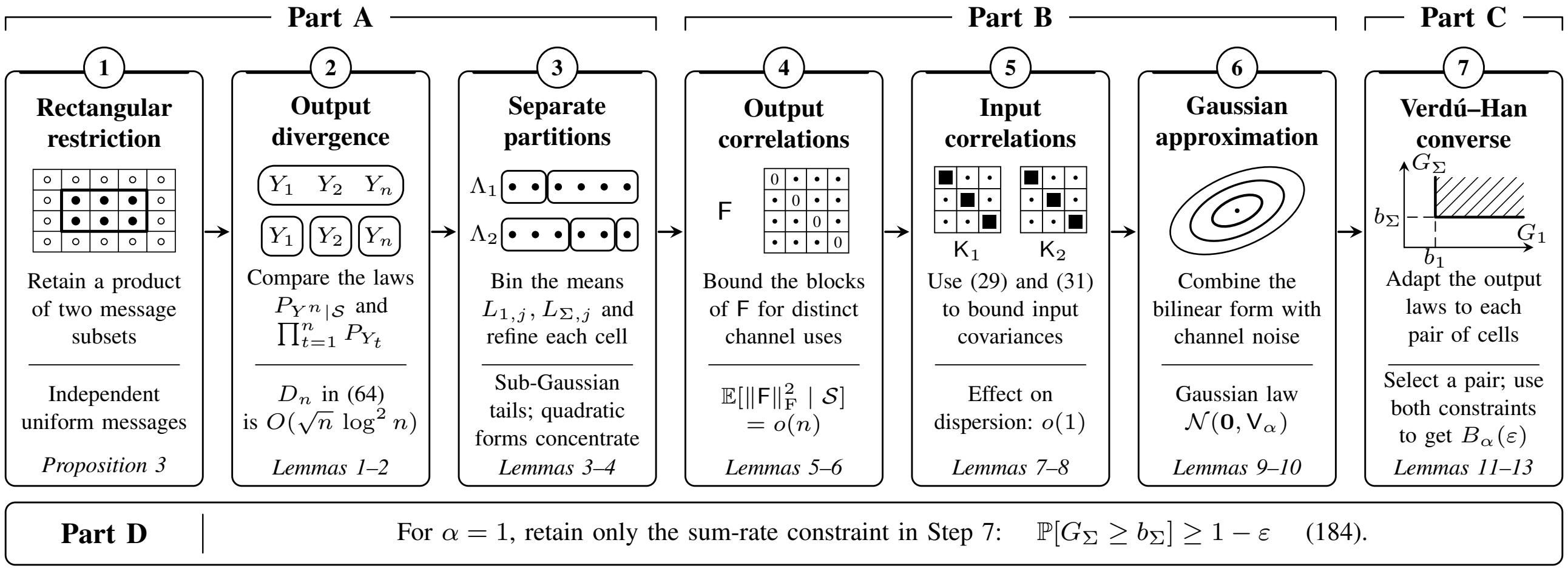
\begin{figure}[t]
    \centering
    % DM-MAC converse, Parts A--D (0 < alpha <= 1). Native width: about 17 cm.
% Preamble: \usepackage{amsmath,amssymb,tikz}
% Usage (use figure* for a two-column manuscript):
% \begin{figure}[t]
% \centering
% \input{dm_mac_converse_roadmap}
% \caption{Roadmap of the proof of Theorem~\ref{thm:converse}.
% Parts~A--C establish the converse for $0<\alpha<1$. The hatched
% region in Step~7 represents the event $\{G_1\ge b_1,\,G_\Sigma\ge b_\Sigma\}$
% in~\eqref{eq:feasible}. Part~D adapts this step to $\alpha=1$.}
% \label{fig:roadmap}
% \end{figure}
% Part letters and step numbers describe the layout. References to
% the theorem, proposition, lemmas and equations use the manuscript labels.
% Compile the main manuscript twice to resolve forward references.
% The drawings of matrices, partitions and Gaussian contours are schematic.
\begingroup%
\ifdefined\hypersetup\hypersetup{linkcolor=black}\fi
\begin{tikzpicture}[
  x=1cm,y=1cm,draw=black,text=black,
  line cap=round,line join=round,
  font=\fontsize{8}{9.5}\selectfont,
  mac title/.style={align=center,inner sep=0pt,
    font=\bfseries\fontsize{8}{9.6}\selectfont},
  mac body/.style={align=center,inner sep=0pt,
    font=\fontsize{7}{8.6}\selectfont},
  mac ref/.style={align=center,inner sep=0pt,
    font=\itshape\fontsize{7}{8.2}\selectfont},
  mac arrow/.style={->,>=stealth,line width=.7pt},
  mac tiny/.style={inner sep=0pt,font=\fontsize{7}{8}\selectfont}
]
% Group the panels according to the three parts of the proof for alpha < 1.
\def\MACpart#1#2#3{%
  \draw[line width=.5pt] (#1,4.97) -- (#1,5.11) -- (#2,5.11) -- (#2,4.97);
  \node[fill=white,inner xsep=5pt,inner ysep=1pt,
    font=\bfseries\fontsize{9}{10}\selectfont]
    at ({(#1+#2)/2},5.11) {Part~#3};
}
\MACpart{-1.075}{6.015}{A}
\MACpart{6.335}{13.425}{B}
\MACpart{13.745}{15.895}{C}

% One panel: centre, number, heading, method, conclusion, source.
\def\MACpanel#1#2#3#4#5#6{%
  \begin{scope}[shift={(#1,0)}]
    \draw[rounded corners=3pt,line width=.55pt] (-1.075,0) rectangle (1.075,4.52);
    \draw[line width=1.05pt] (-.91,4.51)--(.91,4.51);
    \node[circle,draw,fill=white,line width=.55pt,inner sep=0pt,
      minimum size=12.5pt,font=\bfseries\fontsize{7}{8}\selectfont]
      at (0,4.56) {#2};
    \node[mac title] at (0,3.955) {#3};
    \node[mac body] at (0,1.935) {#4};
    \draw[line width=.35pt] (-.82,1.32)--(.82,1.32);
    \node[mac body] at (0,.828) {#5};
    \node[mac ref] at (0,.205) {#6};
  \end{scope}%
}
\MACpanel{0}{1}{Rectangular\\restriction}
  {Retain a product\\of two message\\subsets}
  {Independent\\uniform messages}
  {Proposition~\ref{prop:rect}}
\MACpanel{2.47}{2}{Output\\divergence}
  {Compare the laws\\$P_{Y^n\mid\mathcal S}$ and\\$\prod_{t=1}^{n}P_{Y_t}$}
  {$D_n$ in~\eqref{eq:Dn}\\is $O(\sqrt n\,\log^2 n)$}
  {Lemmas~\ref{lem:transfer}--\ref{lem:divergence}}
\MACpanel{4.94}{3}{Separate\\partitions}
  {Bin the means\\$L_{1,j},L_{\Sigma,j}$ and\\refine each cell}
  {Sub-Gaussian\\tails; quadratic\\forms concentrate}
  {Lemmas~\ref{lem:means}--\ref{lem:partition}}
\MACpanel{7.41}{4}{Output\\correlations}
  {Bound the blocks\\of $\mathsf F$ for distinct\\channel uses}
  {$\mathbb E[\|\mathsf F\|_{\mathrm F}^2\mid\mathcal S]$\\$=o(n)$}
  {Lemmas~\ref{lem:quadform}--\ref{lem:outcorr}}
\MACpanel{9.88}{5}{Input\\correlations}
  {Use \eqref{eq:rank} and \eqref{eq:twouse}\\to bound input\\covariances}
  {Effect on\\dispersion: $o(1)$}
  {Lemmas~\ref{lem:twouse}--\ref{lem:incorr}}
\MACpanel{12.35}{6}{Gaussian\\approximation}
  {Combine the\\bilinear form with\\channel noise}
  {Gaussian law\\$\mathcal N(\mathbf 0,\mathsf V_\alpha)$}
  {Lemmas~\ref{lem:bilinear}--\ref{lem:gauss}}
\MACpanel{14.82}{7}{Verd\'u--Han\\converse}
  {Adapt the output\\laws to each\\pair of cells}
  {Select a pair; use\\both constraints\\to get $B_\alpha(\varepsilon)$}
  {Lemmas~\ref{lem:cell}--\ref{lem:han}}
\foreach \x in {0,2.47,4.94,7.41,9.88,12.35}
  \draw[mac arrow] ({\x+1.104},2.77)--({\x+1.366},2.77);

% 1. A Cartesian subcode; rows and columns may be reordered first.
\begin{scope}[shift={(0,3.00)}]
  \foreach \x in {0,...,5}
    \draw[line width=.32pt] ({-.775+.31*\x},-.45)--({-.775+.31*\x},.45);
  \foreach \y in {0,...,4}
    \draw[line width=.32pt] (-.775,{-.45+.225*\y})--(.775,{-.45+.225*\y});
  \foreach \x in {-.62,-.31,0,.31,.62}
    \foreach \y in {-.3375,-.1125,.1125,.3375}
      \draw[line width=.34pt,fill=white] (\x,\y) circle[radius=.94pt];
  \draw[line width=.92pt] (-.465,-.225) rectangle (.465,.225);
  \foreach \x in {-.31,0,.31}
    \foreach \y in {-.1125,.1125}
      \fill (\x,\y) circle[radius=1.35pt];
\end{scope}

% 2. A joint law (top) and a product of the one-use marginals (bottom).
\begin{scope}[shift={(2.47,3.00)}]
  \draw[rounded corners=5pt,line width=.55pt] (-.79,.065) rectangle (.79,.49);
  \foreach \x/\t in {-.53/1,0/2,.53/n}{
    \node[mac tiny] at (\x,.278) {$Y_{\t}$};
    \draw[rounded corners=3pt,line width=.55pt]
      ({\x-.223},-.49) rectangle ({\x+.223},-.065);
    \node[mac tiny] at (\x,-.28) {$Y_{\t}$};
  }
\end{scope}

% 3. Partition the two sets separately; the cuts need not coincide.
\begin{scope}[shift={(4.94,3.00)}]
  \foreach \y/\j in {.26/1,-.26/2}{
    \node[mac tiny] at (-.795,\y) {$\Lambda_{\j}$};
    \foreach \x in {-.49,-.24,.01,.26,.51,.76}
      \fill (\x,\y) circle[radius=1.13pt];
  }
  \foreach \a/\b in {-.606/-.124,-.106/.876}
    \draw[rounded corners=2pt,line width=.55pt] (\a,.085) rectangle (\b,.435);
  \foreach \a/\b in {-.606/.126,.144/.626,.644/.876}
    \draw[rounded corners=2pt,line width=.55pt] (\a,-.435) rectangle (\b,-.085);
\end{scope}

% 4. F has zero diagonal blocks; dots indicate off-diagonal blocks.
\begin{scope}[shift={(7.41,3.00)}]
  \node[inner sep=0pt] at (-.645,0) {$\mathsf F$};
  \begin{scope}[shift={(.245,0)}]
    \foreach \i in {0,...,4}{
      \draw[line width=.34pt] ({-.46+.23*\i},-.46)--({-.46+.23*\i},.46);
      \draw[line width=.34pt] (-.46,{-.46+.23*\i})--(.46,{-.46+.23*\i});
    }
    \foreach \i in {0,...,3}
      \foreach \j in {0,...,3}{
        \ifnum\i=\j
          \node[inner sep=0pt,font=\rmfamily\fontsize{5}{5.2}\selectfont]
            at ({-.345+.23*\i},{.345-.23*\j}) {0};
        \else
          \fill ({-.345+.23*\i},{.345-.23*\j}) circle[radius=.73pt];
        \fi
      }
  \end{scope}
\end{scope}

% 5. Each user's covariance has diagonal and off-diagonal blocks.
\begin{scope}[shift={(9.88,3.00)}]
  \foreach \p/\j in {-.468/1,.468/2}{
    \begin{scope}[shift={(\p,.12)}]
      \foreach \i in {0,...,3}{
        \draw[line width=.35pt] ({-.36+.24*\i},-.36)--({-.36+.24*\i},.36);
        \draw[line width=.35pt] (-.36,{-.36+.24*\i})--(.36,{-.36+.24*\i});
      }
      \foreach \a in {-.24,0,.24}
        \fill ({\a-.075},{-\a-.075}) rectangle ({\a+.075},{-\a+.075});
      \foreach \a/\b in {-.24/0,-.24/-.24,0/.24,0/-.24,.24/.24,.24/0}
        \fill (\a,\b) circle[radius=.65pt];
      \node[mac tiny] at (0,-.555) {$\mathsf K_{\j}$};
    \end{scope}
  }
\end{scope}

% 6. A bivariate Gaussian limit for the centered information densities.
\begin{scope}[shift={(12.35,3.00)},rotate=24]
  \foreach \a/\b/\w in {.78/.39/.5,.545/.267/.65,.29/.137/.8}
    \draw[line width=\w pt] (0,0) ellipse[x radius=\a,y radius=\b];
  \fill (0,0) circle[radius=.72pt];
\end{scope}

% 7. Han's two simultaneous inequalities for 0 < alpha < 1.
\begin{scope}[shift={(14.82,3.03)}]
  \draw[->,>=stealth,line width=.42pt] (-.65,-.43)--(.76,-.43);
  \draw[->,>=stealth,line width=.42pt] (-.65,-.43)--(-.65,.51);
  \draw[densely dashed,line width=.38pt] (-.31,-.43)--(-.31,-.10)--(-.65,-.10);
  \begin{scope}
    \clip (-.31,-.10) rectangle (.65,.335);
    \foreach \q in {-1,-.86,...,.7}
      \draw[line width=.3pt] (\q,-.12)--++(.7,.7);
  \end{scope}
  \draw[line width=.85pt] (-.31,.335)--(-.31,-.10)--(.65,-.10);
  \node[mac tiny] at (-.31,-.545) {$b_1$};
  \node[mac tiny] at (-.83,-.10) {$b_\Sigma$};
  \node[mac tiny] at (.75,-.28) {$G_1$};
  \node[mac tiny] at (-.37,.485) {$G_\Sigma$};
\end{scope}
% Part D modifies the final constraint; it is not a subsequent proof step.
\draw[rounded corners=3pt,line width=.55pt]
  (-1.075,-.86) rectangle (15.895,-.18);
\draw[line width=.45pt] (1.075,-.73) -- (1.075,-.31);
\node[inner sep=0pt,font=\bfseries\fontsize{9}{10}\selectfont]
  at (0,-.52) {Part~D};
\node[inner sep=0pt] at (8.485,-.52)
  {For $\alpha=1$, retain only the sum-rate constraint in Step~7:
   \quad $\mathbb{P}[G_\Sigma\ge b_\Sigma]\ge 1-\varepsilon$
   \quad\eqref{eq:limit_sum}.};
\end{tikzpicture}%
\endgroup%
    \caption{Roadmap of the converse proof of Theorem~\ref{thm:converse}. Parts~A--C establish the converse for $0<\alpha<1$. The hatched region in Step~7 represents the event $\{G_1\geq
b_1\}\cap\{G_\Sigma\geq b_\Sigma\}$ in~\eqref{eq:feasible}. Part~D adapts this step to the sum-rate case $\alpha=1$.}
    \label{fig:roadmap}
\end{figure}

Figure~\ref{fig:roadmap} illustrates the four main parts of the proof and their constituent steps.

\emph{Part~A:} We use Tan's selection result~\cite[Prop.~10]{tan2026face} to retain a rectangle of message pairs. The messages are independent on this rectangle, and conditioning on correct decoding has little effect on the mean of a product of bounded functions of the separate messages. A divergence bound for the outputs lets us partition each codebook at an entropy cost of $o(\sqrt{n})$. Within a cell, linear forms in the codeword have sub-Gaussian tails and quadratic forms have small variances, as needed for the Gaussian approximation in Part~B.

\emph{Part~B:} We bound the correlations across channel uses, first at the output and then, using~\eqref{eq:rank} and~\eqref{eq:twouse}, at the input. This lets us identify the variance of the interaction between the codewords. We approximate the combined contribution of the interaction and the channel noise to the two sums of information densities by a Gaussian vector with covariance matrix $n\ms{V}_\alpha$. The approximation error vanishes on average over the pairs of cells.

\emph{Part~C:} We select a pair of cells on which the Gaussian approximation holds and the error probability is at most $\varepsilon+o(1)$. As in Tan's converse at a corner point of the Gaussian MAC~\cite[Lem.~7]{tan2026corner}, we apply Han's converse with the user-1 and sum-rate constraints. Together with Part~B, this gives~\eqref{eq:target}.

\emph{Part~D:} For $\alpha=1$, only the sum-rate constraint enters $B_1(\varepsilon)$, and the argument of Parts~A to~C goes through after one change in its last step.

\subsection{Part A: Restriction and Partition of the Codebooks} \label{sec:partA}

% \subsection*{Part A: Restriction and Partition of the Codebooks}
% \refstepcounter{subsection}
% \label{sec:partA}

\subsubsection{Rectangular Subcode} \label{sec:a-rect}

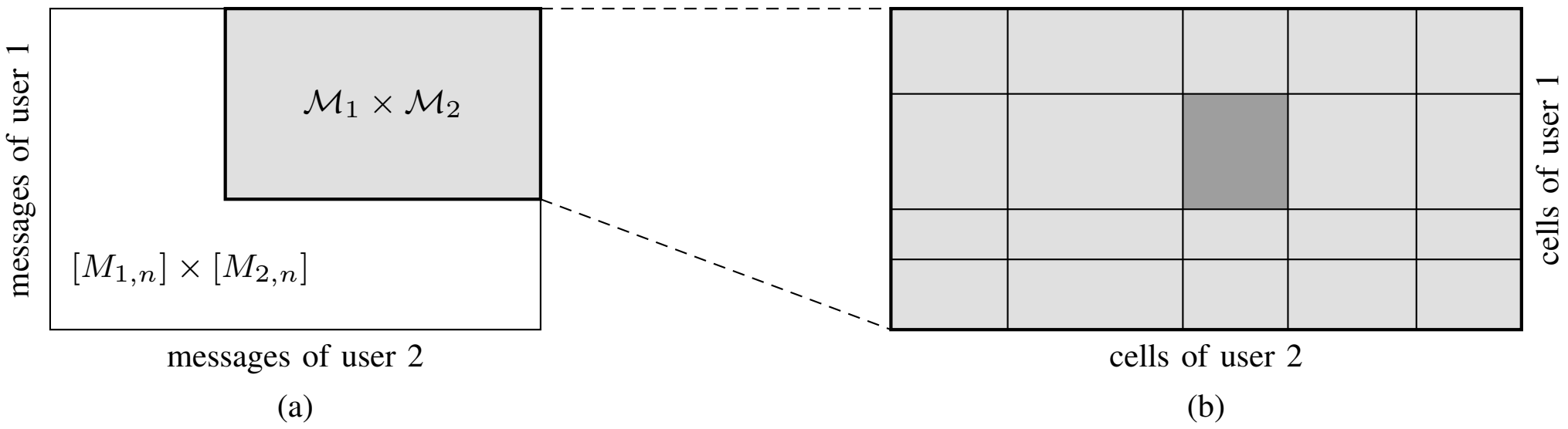
\begin{figure}[t]
\centering
\begin{tikzpicture}[>={Stealth[length=2mm]}, font=\footnotesize, x=1cm, y=0.86cm]
    % (a) all message pairs and the retained rectangle
    \fill[black!12] (1.5,1.3) rectangle (4.2,3.2);
    \draw (0,0) rectangle (4.2,3.2);
    \draw[thick] (1.5,1.3) rectangle (4.2,3.2);
    \node at (2.85,2.25) {$\mc{M}_1\times\mc{M}_2$};
    \node at (1.2,0.6) {$[M_{1,n}]\times[M_{2,n}]$};
    \node[below] at (2.1,0) {messages of user 2};
    \node[rotate=90, anchor=south] at (0,1.6) {messages of user 1};
    \node[below] at (2.1,-0.5) {(a)};
    % zoom lines
    \draw[densely dashed] (4.2,3.2) -- (7.2,3.2);
    \draw[densely dashed] (4.2,1.3) -- (7.2,0);
    % (b) the retained rectangle and its cells
    \begin{scope}[shift={(7.2,0)}]
        \fill[black!12] (0,0) rectangle (5.4,3.2);
        \fill[black!38] (2.5,1.2) rectangle (3.4,2.35);
        \foreach \y in {0.7,1.2,2.35} {\draw (0,\y) -- (5.4,\y);}
        \foreach \x in {1.0,2.5,3.4,4.5} {\draw (\x,0) -- (\x,3.2);}
        \draw[thick] (0,0) rectangle (5.4,3.2);
        \node[below] at (2.7,0) {cells of user 2};
        \node[rotate=90, anchor=north] at (5.4,1.6) {cells of user 1};
        \node[below] at (2.7,-0.5) {(b)};
    \end{scope}
\end{tikzpicture}
\caption{The message pairs that Part~A retains and partitions. (a) After reordering the rows and the columns, the retained pairs $\mc{M}_1\times\mc{M}_2$ form a rectangle (Proposition~\ref{prop:rect}). (b) The sets $\mc{M}_1$ and $\mc{M}_2$ are partitioned separately into cells (\lemref{lem:partition}). A pair of cells (dark) is again a rectangle, on which the two messages are independent and uniformly distributed.}
\label{fig:cells}
\end{figure}

Conditioning on correct decoding can make the two messages dependent. The following selection result of Tan~\cite{tan2026face} keeps a rectangle of message pairs on which this dependence is weak, as in Figure~\ref{fig:cells}(a).

\begin{proposition}[Selection of message subsets~{\cite[Prop.~10]{tan2026face}}] \label{prop:rect}
Consider an $(n,M_1,M_2,\varepsilon)$-code and $\eta\in(0,1)$. There exist nonempty sets $\mc{M}_1\subseteq[M_1]$ and $\mc{M}_2\subseteq[M_2]$ with the following properties. Let $W_1$ and $W_2$ be independent and uniformly distributed on $\mc{M}_1$ and $\mc{M}_2$, keep the encoders and the decoder of the code, and let $\mc{S}\triangleq\{g(Y^n)=(W_1,W_2)\}$ be the event of correct decoding. Then
\begin{align}
    p\triangleq\Prob{\mc{S}}&\geq1-\varepsilon, \label{eq:rect_success}\\
    \log M_j-\log|\mc{M}_j|&\leq\left\lceil\frac{3}{\eta}\right\rceil\log\frac{3}{\eta},\quad j\in\{1,2\}, \label{eq:rect_size}
\end{align}
and all functions $\phi_1\colon\mc{M}_1\to[-1,1]$ and $\phi_2\colon\mc{M}_2\to[-1,1]$ satisfy
\begin{align}
    \left|\E{\phi_1(W_1)\phi_2(W_2)\mid\mc{S}}-\E{\phi_1(W_1)\phi_2(W_2)}\right|\leq\frac{4\eta}{p}. \label{eq:rect_product}
\end{align}
\end{proposition}

Proposition~\ref{prop:rect} follows directly from parts~(i) and~(ii) of Tan's result applied to the matrix of probabilities of correct decoding given the message pairs.

Throughout the proof, we use the sequences
\begin{align}
    \eta_n\triangleq\frac{(\log n)^2}{\sqrt{n}},\qquad\Delta_n\triangleq n\eta_n=\sqrt{n}\,(\log n)^2,\qquad\beta_n\triangleq(\log n)^5, \label{eq:eta}
\end{align}
and we apply Proposition~\ref{prop:rect} with $\eta=\eta_n$, for $n$ large enough that $\eta_n<1$ and $n\geq3$. The sequence $\beta_n$ bounds the exponent in the sub-Gaussian bound~\eqref{eq:part_mgf} for the cells of \lemref{lem:partition}. From here on, we restrict the code to $\mc{M}_1\times\mc{M}_2$ as in Proposition~\ref{prop:rect}, and all probabilities, including $p$, refer to this restricted code. By~\eqref{eq:rect_size} and~\eqref{eq:eta},
\begin{align}
    \log M_{j,n}-\log|\mc{M}_j|=O\left(\frac{\sqrt{n}}{\log n}\right)=o(\sqrt{n}),\quad j\in\{1,2\}, \label{eq:size_loss}
\end{align}
so the restriction does not change the second-order term, and~\eqref{eq:lower} becomes
\begin{align}
    \log|\mc{M}_1|+\alpha\log|\mc{M}_2|\geq nC_\alpha-O(\sqrt{n}). \label{eq:lower_rect}
\end{align}
By~\eqref{eq:rect_product}, conditioning on $\mc{S}$ changes the mean of a sum of $n$ products of bounded functions of the two messages by $O(n\eta_n)=O(\Delta_n)$, which is the order of the remainders of Part~A. 

Conditioning on $\mc{S}$ multiplies the probability of an event by at most $\frac{1}{p}$. Hence, for a nonnegative random variable $Z$ and a square-integrable random variable $Z'$,
\begin{align}
    \E{Z\mid\mc{S}}\leq\frac{1}{p}\E{Z},\qquad\left|\E{Z'\mid\mc{S}}\right|\leq\sqrt{\frac{\E{(Z')^2}}{p}}, \label{eq:condS}
\end{align}
where the second bound follows from the first, applied to $(Z')^2$, and Jensen's inequality. To compare the means of the information densities with and without conditioning on $\mc{S}$, we extend~\eqref{eq:rect_product} to sums that also involve the channel outputs.

\begin{lemma} \label{lem:transfer}
For $t\in[n]$, let $\psi_t\colon\mc{M}_1\times\mc{X}_2\times\mc{Y}\to[-1,1]$. Then
\begin{align}
    \left|\E{\sum_{t=1}^{n}\psi_t(W_1,X_{2,t},Y_t)\,\middle|\,\mc{S}}-\E{\sum_{t=1}^{n}\psi_t(W_1,X_{2,t},Y_t)}\right|\leq\frac{4|\mc{X}_2|+1}{p}\,\Delta_n. \label{eq:transfer}
\end{align}
The same holds with the roles of the users exchanged and with $|\mc{X}_1|$ in place of $|\mc{X}_2|$.
\end{lemma}

\begin{IEEEproof}
Averaging $\psi_t(W_1,X_{2,t},Y_t)$ over $Y_t$ given the messages, we get
\begin{align}
    \bar{\psi}_t\triangleq\E{\psi_t(W_1,X_{2,t},Y_t)\mid W_1,W_2}=\sum_{x_2\in\mc{X}_2}\left(\sum_{y\in\mc{Y}}\ms{W}(y|X_{1,t},x_2)\,\psi_t(W_1,x_2,y)\right)\1{X_{2,t}=x_2}, \label{eq:psi_bar}
\end{align}
where, for each $x_2$, the sum over $y$ is a function of $W_1$ with values in $[-1,1]$. Applying~\eqref{eq:rect_product} to each of the $n|\mc{X}_2|$ products in~\eqref{eq:psi_bar} and using $n\eta_n=\Delta_n$, we get
\begin{align}
    \left|\E{\sum_{t=1}^{n}\bar{\psi}_t\,\middle|\,\mc{S}}-\E{\sum_{t=1}^{n}\bar{\psi}_t}\right|\leq\frac{4|\mc{X}_2|}{p}\,\Delta_n. \label{eq:transfer_mean}
\end{align}
Given the messages, the differences $\psi_t(W_1,X_{2,t},Y_t)-\bar{\psi}_t$, $t\in[n]$, are independent, with mean zero and variance at most one, because the channel is memoryless. Their sum therefore has second moment at most~$n$, and the second bound in~\eqref{eq:condS} gives
\begin{align}
    \left|\E{\sum_{t=1}^{n}\left(\psi_t(W_1,X_{2,t},Y_t)-\bar{\psi}_t\right)\,\middle|\,\mc{S}}\right|\leq\sqrt{\frac{n}{p}}\leq\frac{\Delta_n}{p}, \label{eq:transfer_noise}
\end{align}
since $\sqrt{n}\leq\Delta_n$ for $n\geq3$ and $p\leq1$. Adding~\eqref{eq:transfer_mean} and~\eqref{eq:transfer_noise} gives~\eqref{eq:transfer}.
\end{IEEEproof}

\subsubsection{Divergence Bound From Correct Decoding} \label{sec:a-divergence}

We adapt the argument in~\cite[eq.~(94)]{tan2026face} to compare the distribution of $Y^n$ given the event $\mc{S}$ of correct decoding with the product of its unconditional marginals. By~\eqref{eq:lower_rect}, the restricted code is close enough to capacity to bound both this divergence, on which the cells of Part~A and the correlation bounds of Part~B rest, and the number of positions where the input marginals induced by the restricted code are far from $P_1^\star$ and $P_2^\star$.

Without conditioning on $\mc{S}$, the symbol $X_{j,t}$ has the distribution $P_{X_{j,t}}$ induced by the codewords of the messages in $\mc{M}_j$, that is, the empirical distribution of their symbols at position $t$. Let $P_t\triangleq P_{X_{1,t}}P_{X_{2,t}}$. Then $Y_t$ has the output distribution $P_{Y_t}$ of $P_t\ms{W}$, and we let $\imath_{1,t}$ and $\imath_{\Sigma,t}$ be the information densities~\eqref{eq:i1} and~\eqref{eq:iSigma} with $P_t$ in place of $P^\star$. The ratios inside their logarithms have numerators and denominators in $[w_{\min},1]$, where $w_{\min}>0$ is the smallest entry of $\ms{W}$, so
\begin{align}
    \left|\imath_{k,t}(x_1,x_2,y)\right|\leq\log\frac{1}{w_{\min}},\quad k\in\{1,\Sigma\}. \label{eq:density_bound}
\end{align}
For a product distribution $P$ on $\mc{X}_1\times\mc{X}_2$ and $(X_1,X_2,Y)\sim P\ms{W}$, let
\begin{align}
    I^{(\alpha)}(P)\triangleq(1-\alpha)I(X_1;Y|X_2)+\alpha I(X_1,X_2;Y), \label{eq:Ialpha}
\end{align}
so that $I^{(\alpha)}(P)\leq C_\alpha$ by~\eqref{eq:Calpha}, with equality only at $P=P^\star$. The divergence between the output distribution given $\mc{S}$ and the product of the distributions $P_{Y_t}$, $t\in[n]$, is
\begin{align}
    D_n\triangleq D\left(P_{Y^n|\mc{S}}\,\middle\|\,\prod_{t=1}^{n}P_{Y_t}\right). \label{eq:Dn}
\end{align}

\begin{lemma} \label{lem:divergence}
The codes restricted to $\mc{M}_1\times\mc{M}_2$ by Proposition~\ref{prop:rect} with $\eta=\eta_n$ satisfy
\begin{align}
    D_n+\sum_{t=1}^{n}\left(C_\alpha-I^{(\alpha)}(P_t)\right)=O(\Delta_n), \label{eq:divergence}
\end{align}
where every term on the left-hand side is nonnegative. Moreover, for every fixed $r>0$,
\begin{align}
    \left|\left\{t\in[n]\colon\|P_{X_{1,t}}-P_1^\star\|+\|P_{X_{2,t}}-P_2^\star\|>r\right\}\right|=O(\Delta_n). \label{eq:bad}
\end{align}
\end{lemma}

\begin{IEEEproof}
An output sequence $y^n$ that is decoded correctly determines the transmitted pair $(w_1,w_2)\in\mc{M}_1\times\mc{M}_2$, and
\begin{align}
    \Prob{Y^n=y^n\mid\mc{S}}=\frac{\ms{W}^n\big(y^n\big|f_1(w_1),f_2(w_2)\big)}{|\mc{M}_1||\mc{M}_2|\,p}. \label{eq:mass}
\end{align}
Dividing~\eqref{eq:mass} by $\prod_{t=1}^{n}P_{Y_t}(y_t)$ and taking the conditional expectation of the logarithm given $\mc{S}$ yields
\begin{align}
    \E{\sum_{t=1}^{n}\imath_{\Sigma,t}(X_{1,t},X_{2,t},Y_t)\,\middle|\,\mc{S}}=\log\left(|\mc{M}_1||\mc{M}_2|\,p\right)+D_n. \label{eq:idSigma}
\end{align}
For user~1, we regard $(W_2,Y^n)$ as the channel output and compare its distribution $P_{W_2Y^n|\mc{S}}$ with
\begin{align}
    \bar{P}_{W_2Y^n}(w_2,y^n)\triangleq\frac{1}{|\mc{M}_2|}\prod_{t=1}^{n}P_{Y_t|X_{2,t}}(y_t|x_{2,t}),\qquad x_2^n=f_2(w_2), \label{eq:Pbar}
\end{align}
under which the outputs are independent given $W_2$. On $\mc{S}$, $Y^n$ determines both messages, and~\eqref{eq:mass} is therefore also the probability of $(W_2,Y^n)$ given $\mc{S}$. Since the denominator of $\imath_{1,t}$ is $P_{Y_t|X_{2,t}}$, dividing~\eqref{eq:mass} by~\eqref{eq:Pbar}, we get, on $\mc{S}$,
\begin{align}
    \log\frac{P_{W_2Y^n|\mc{S}}(W_2,Y^n)}{\bar{P}_{W_2Y^n}(W_2,Y^n)}=\sum_{t=1}^{n}\imath_{1,t}(X_{1,t},X_{2,t},Y_t)-\log\left(|\mc{M}_1|\,p\right). \label{eq:llr1}
\end{align}
The conditional mean of the left-hand side of~\eqref{eq:llr1} given $\mc{S}$ is the divergence $D(P_{W_2Y^n|\mc{S}}\|\bar{P}_{W_2Y^n})$, and we obtain
\begin{align}
    \E{\sum_{t=1}^{n}\imath_{1,t}(X_{1,t},X_{2,t},Y_t)\,\middle|\,\mc{S}}-\log\left(|\mc{M}_1|\,p\right)=D\left(P_{W_2Y^n|\mc{S}}\,\middle\|\,\bar{P}_{W_2Y^n}\right)\geq0. \label{eq:id1}
\end{align}
Without the conditioning on $\mc{S}$, the means of $\imath_{1,t}$ and $\imath_{\Sigma,t}$ are the two mutual informations in~\eqref{eq:Ialpha} under $P_t$. By~\eqref{eq:density_bound}, \lemref{lem:transfer} applies to the weighted densities divided by $\log\frac{1}{w_{\min}}$, and
\begin{align}
    \E{\sum_{t=1}^{n}\left((1-\alpha)\,\imath_{1,t}(X_{1,t},X_{2,t},Y_t)+\alpha\,\imath_{\Sigma,t}(X_{1,t},X_{2,t},Y_t)\right)\,\middle|\,\mc{S}}=\sum_{t=1}^{n}I^{(\alpha)}(P_t)+O(\Delta_n). \label{eq:transfer_I}
\end{align}
Adding~\eqref{eq:idSigma} times $\alpha$ and~\eqref{eq:id1} times $1-\alpha$ and using~\eqref{eq:lower_rect},~\eqref{eq:transfer_I}, and $p\geq1-\varepsilon$, we obtain
\begin{align}
    nC_\alpha+\alpha D_n-O(\sqrt{n})\leq\log|\mc{M}_1|+\alpha\log|\mc{M}_2|+\log p+\alpha D_n\leq\sum_{t=1}^{n}I^{(\alpha)}(P_t)+O(\Delta_n), \label{eq:combine}
\end{align}
which proves~\eqref{eq:divergence}. For~\eqref{eq:bad}, $I^{(\alpha)}(P_1P_2)$ is continuous on the compact set $\mc{P}(\mc{X}_1)\times\mc{P}(\mc{X}_2)$ and, since $P^\star$ is the unique maximizer in~\eqref{eq:Calpha}, equals $C_\alpha$ only at $(P_1^\star,P_2^\star)$, so
\begin{align}
    \inf\left\{C_\alpha-I^{(\alpha)}(P_1P_2)\colon\|P_1-P_1^\star\|+\|P_2-P_2^\star\|\geq r\right\}>0. \label{eq:gap_r}
\end{align}
Each position counted in~\eqref{eq:bad} contributes at least this infimum to the sum in~\eqref{eq:divergence}. The constant in~\eqref{eq:bad} may therefore depend on $r$.
\end{IEEEproof}

The remainder $O(\Delta_n)$ in~\eqref{eq:combine} is too large to reach~\eqref{eq:target} directly, since $\Delta_n=\sqrt{n}\,(\log n)^2$. We use~\eqref{eq:divergence} to estimate the covariance matrix of the two sums of information densities, for which an error of $o(n)$ suffices. For the means, we choose the auxiliary output distributions in the converse for each pair of cells, so that the weighted sum of the two means given these cells but not $\mc{S}$ is at most $nC_\alpha$.

\subsubsection{Conditional Means Under a Partition} \label{sec:a-means}

If we partition $\mc{M}_1$ and $\mc{M}_2$ separately, the two messages remain independent given any pair of cells (Figure~\ref{fig:cells}(b)). We first bound how far conditioning on a cell can move the input marginals of \lemref{lem:divergence}.

A \emph{label} of user~$j$ is a finite-valued function $\Lambda_j$ of $W_j$ that identifies the cell of a partition of $\mc{M}_j$ containing $W_j$. Since $W_j$ is uniform on $\mc{M}_j$, the entropy $H(\Lambda_j)$ is the average loss in the logarithm of the codebook size when we restrict $\mc{M}_j$ to the cell containing $W_j$. We bound the change from $P_{X_{j,t}}$ to $P_{X_{j,t}|\Lambda_j}$ in terms of this entropy, uniformly over the choice of the label. By the chain rule, for every finite-valued function $\Lambda$ of the messages,
\begin{align}
    D\left(P_{\Lambda Y^n|\mc{S}}\,\middle\|\,P_\Lambda\prod_{t=1}^{n}P_{Y_t}\right)=D_n+\E{\log\frac{P_{\Lambda|Y^n,\mc{S}}(\Lambda|Y^n)}{P_\Lambda(\Lambda)}\,\middle|\,\mc{S}}\leq D_n+\frac{H(\Lambda)}{p}, \label{eq:label}
\end{align}
where the inequality bounds the numerator by one and applies the first bound in~\eqref{eq:condS} to $-\log P_\Lambda(\Lambda)$.

Every function of a symbol is a linear function of its indicator vector, and every function of a pair of symbols, such as the conditional mean of an information density given the two inputs, is a bilinear form in their indicator vectors. This turns means and covariances of functions of the codewords into linear algebra. We represent the inputs and the output at position~$t$ by the centered indicator vectors $\mb{A}_{j,t}\in\mathbb{R}^{|\mc{X}_j|}$ and $\mb{B}_t\in\mathbb{R}^{|\mc{Y}|}$ with the entries
\begin{align}
    \mb{A}_{j,t}(a)\triangleq\1{X_{j,t}=a}-P_{X_{j,t}}(a),\qquad\mb{B}_t(y)\triangleq\1{Y_t=y}-P_{Y_t}(y), \label{eq:A}
\end{align}
for $a\in\mc{X}_j$ and $y\in\mc{Y}$, which have mean zero, and we stack the codeword of user~$j$ into the vector $\mb{A}_j^n\triangleq(\mb{A}_{j,1},\dots,\mb{A}_{j,n})\in\mathbb{R}^{n|\mc{X}_j|}$. The change that a cell makes is the conditional mean of this vector given the label,
\begin{align}
    \bm{\mu}_j^n\triangleq\E{\mb{A}_j^n\mid\Lambda_j},\qquad\bm{\mu}_{j,t}=\E{\mb{A}_{j,t}\mid\Lambda_j}=P_{X_{j,t}|\Lambda_j}-P_{X_{j,t}}, \label{eq:mu_block}
\end{align}
where $\bm{\mu}_{j,t}$ is the block of $\bm{\mu}_j^n$ at position~$t$.
Near $P^\star$, condition~\eqref{eq:rank} lets us bound these changes in terms of the changes in the output marginals. In turn,~\eqref{eq:label} limits how much the output distribution given $\mc{S}$ can depend on a label of small entropy.

\begin{lemma} \label{lem:means}
For each $j\in\{1,2\}$ and every label $\Lambda_j$ of user~$j$,
\begin{align}
    \E{\left\|\bm{\mu}_j^n\right\|^2}=O\left(\Delta_n+H(\Lambda_j)\right), \label{eq:means}
\end{align}
where the constant implied by $O(\cdot)$ does not depend on the label.
\end{lemma}

\begin{IEEEproof}
We take $j=1$. Let $\bm{\nu}_t\triangleq\E{\mb{B}_t\mid\Lambda_1}$, the change that the cell makes in the output distribution at position $t$, and let $\ms{P}_{Y|X_1,t}$ be the matrix $\ms{P}^\star_{Y|X_1}$ with $P_{X_{2,t}}$ in place of $P_2^\star$. Since $W_2$ is independent of $W_1$, $P_{Y_t|W_1}$ is the row of $\ms{P}_{Y|X_1,t}$ that belongs to $X_{1,t}$, and therefore
\begin{align}
    \bm{\nu}_t=\ms{P}_{Y|X_1,t}^\top\bm{\mu}_{1,t}. \label{eq:shift}
\end{align}
The only linear relation among the rows of the matrix in~\eqref{eq:rank} involves both users, so the rows of $\ms{P}^\star_{Y|X_1}$ are linearly independent. By continuity, there exist $r_1>0$ and $c_1>0$ such that
\begin{align}
    \|\bm{\mu}_{1,t}\|\leq c_1\|\bm{\nu}_t\|\quad\text{whenever}\quad\left\|P_{X_{2,t}}-P_2^\star\right\|\leq r_1. \label{eq:left_inverse}
\end{align}
The other positions number $O(\Delta_n)$ by~\eqref{eq:bad}, and $\|\bm{\mu}_{1,t}\|^2\leq2$ at each of them; together, they contribute $O(\Delta_n)$ to the left-hand side of~\eqref{eq:means}. It remains to show that
\begin{align}
    \sum_{t=1}^{n}\E{\|\bm{\nu}_t\|^2}=O\left(\Delta_n+H(\Lambda_1)\right). \label{eq:nu_bound}
\end{align}

The bound~\eqref{eq:label} concerns the outputs given $\mc{S}$. The statistic
\begin{align}
    T\triangleq\sum_{t=1}^{n}\left(2\bm{\nu}_t^\top\mb{B}_t-\|\bm{\nu}_t\|^2\right) \label{eq:T}
\end{align}
carries this bound back to the unconditional distribution. Since $\bm{\nu}_t$ is a function of $\Lambda_1$, we have $\E{\bm{\nu}_t^\top\mb{B}_t}=\E{\|\bm{\nu}_t\|^2}$, and the summands of $T$ are functions of $(W_1,Y_t)$ bounded by $6$, so \lemref{lem:transfer} gives
\begin{align}
    \sum_{t=1}^{n}\E{\|\bm{\nu}_t\|^2}=\E{T}\leq\E{T\mid\mc{S}}+O(\Delta_n). \label{eq:T_transfer}
\end{align}
Since $\E{\mb{B}_t\mid\Lambda_1,\mc{S}}=P_{Y_t|\Lambda_1,\mc{S}}-P_{Y_t}$ and $2\mb{v}^\top\mb{w}-\|\mb{v}\|^2\leq\|\mb{w}\|^2$,
\begin{align}
    \E{T\mid\mc{S}}&\leq\sum_{t=1}^{n}\E{\left\|P_{Y_t|\Lambda_1,\mc{S}}-P_{Y_t}\right\|^2\,\middle|\,\mc{S}}\leq\sum_{t=1}^{n}\E{\left(\sum_{y\in\mc{Y}}\left|P_{Y_t|\Lambda_1,\mc{S}}(y)-P_{Y_t}(y)\right|\right)^2\,\middle|\,\mc{S}} \label{eq:l1_step}\\
    &\leq2\sum_{t=1}^{n}\E{D\left(P_{Y_t|\Lambda_1,\mc{S}}\,\middle\|\,P_{Y_t}\right)\,\middle|\,\mc{S}} \label{eq:pinsker}\\
    &\leq2\,\E{D\left(P_{Y^n|\Lambda_1,\mc{S}}\,\middle\|\,\prod_{t=1}^{n}P_{Y_t}\right)\,\middle|\,\mc{S}} \label{eq:chain}\\
    &\leq2D\left(P_{\Lambda_1Y^n|\mc{S}}\,\middle\|\,P_{\Lambda_1}\prod_{t=1}^{n}P_{Y_t}\right)\leq2D_n+\frac{2H(\Lambda_1)}{p}, \label{eq:chain2}
\end{align}
where the second inequality in~\eqref{eq:l1_step} bounds the Euclidean norm by the sum of the absolute values of the entries,~\eqref{eq:pinsker} is Pinsker's inequality~\cite[Th.~7.10]{polyanskiy2025},~\eqref{eq:chain} follows from the chain rule and the convexity of the divergence, the first inequality in~\eqref{eq:chain2} follows from the chain rule, and the second one is~\eqref{eq:label}. With~\eqref{eq:T_transfer} and $D_n=O(\Delta_n)$ from \lemref{lem:divergence}, this proves~\eqref{eq:nu_bound}.
\end{IEEEproof}

\subsubsection{Separate Partitions of the Two Codebooks} \label{sec:a-partition}

To approximate the interaction term by a Gaussian random vector, we need to control the fluctuations of the indicator vector $\mathbf{A}_j^n$ representing user~$j$'s codeword about its conditional mean within each cell. Let
\begin{align}
    \mb{Z}_j^n\triangleq\mb{A}_j^n-\bm{\mu}_j^n \label{eq:centered}
\end{align}
be the deviation of the codeword from the mean of its cell, with the block $\mb{Z}_{j,t}$ at position $t$. Within a pair of cells, fixing $\mb{Z}_1^n$ makes each component of the interaction linear in $\mb{Z}_2^n$. Its variance over $\mb{Z}_2^n$ is then a quadratic form in $\mb{Z}_1^n$. \lemref{lem:partition} constructs cells in which linear forms have sub-Gaussian tails and quadratic forms have small variances. It also bins the sums
\begin{align}
    L_{k,j}\triangleq\sum_{t=1}^{n}\E{\imath_{k,t}(X_{1,t},X_{2,t},Y_t)\mid X_{j,t}},\quad k\in\{1,\Sigma\},\ j\in\{1,2\}, \label{eq:L}
\end{align}
which depend only on the codeword of user~$j$. If $P_t$ were the same at every position, the type of that codeword would determine $L_{1,j}$ and $L_{\Sigma,j}$. Since $P_t$ can vary with $t$, we bin the sums themselves so that each varies by no more than one within a cell.

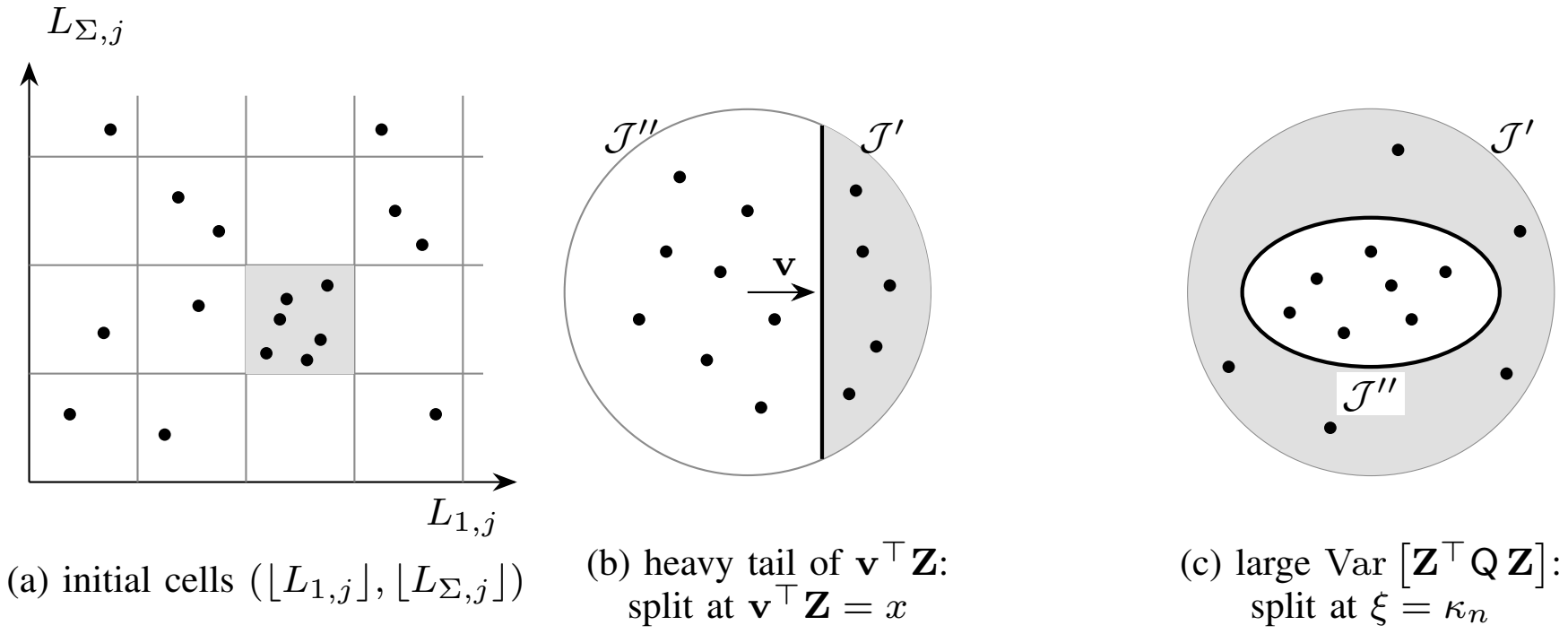
\begin{figure}[t]
\centering
\begin{tikzpicture}[>={Stealth[length=1.8mm]}, font=\footnotesize, x=1cm, y=1cm]
    % (a) initial cells: bins of the two sums
    \begin{scope}
        \draw[->] (0,0) -- (3.6,0) node[below left] {$L_{1,j}$};
        \draw[->] (0,0) -- (0,3.1) node[above right] {$L_{\Sigma,j}$};
        \foreach \x in {0.8,1.6,2.4,3.2} {\draw[black!45] (\x,0) -- (\x,2.85);}
        \foreach \y in {0.8,1.6,2.4} {\draw[black!45] (0,\y) -- (3.35,\y);}
        \fill[black!12] (1.6,0.8) rectangle (2.4,1.6);
        \foreach \p in {(0.3,0.5),(0.55,1.1),(1.0,0.35),(1.25,1.3),(1.75,0.95),(1.9,1.35),(2.15,1.05),(2.2,1.45),(1.85,1.2),(2.05,0.9),(2.7,2.0),(2.9,1.75),(1.1,2.1),(0.6,2.6),(3.0,0.5),(2.6,2.6),(1.4,1.85)}
            {\fill \p circle (1.3pt);}
        \node[align=center] at (1.75,-0.75) {(a) initial cells $(\lfloor L_{1,j}\rfloor,\lfloor L_{\Sigma,j}\rfloor)$};
    \end{scope}
    % (b) a split for the sub-Gaussian bound
    \begin{scope}[shift={(5.3,1.4)}]
        \draw[black!45] (0,0) circle (1.35);
        \fill[black!12] (0.55,-1.23) arc (-66:66:1.35) -- cycle;
        \draw[thick] (0.55,-1.23) -- (0.55,1.23);
        \foreach \p in {(-0.6,0.3),(-0.3,-0.5),(0.0,0.6),(-0.8,-0.2),(0.2,-0.2),(-0.2,0.15),(-0.5,0.85),(0.1,-0.85),(0.85,0.3),(0.95,-0.4),(1.05,0.05),(0.75,-0.75),(0.8,0.75)}
            {\fill \p circle (1.3pt);}
        \draw[->] (0,0) -- (0.5,0) node[above, pos=0.55] {$\mb{v}$};
        \node at (1.0,1.15) {$\mc{J}'$};
        \node at (-0.85,1.15) {$\mc{J}''$};
        \node[align=center] at (0.15,-2.15) {(b) heavy tail of $\mb{v}^\top\mb{Z}$:\\ split at $\mb{v}^\top\mb{Z}=x$};
    \end{scope}
    % (c) a split for the variance bound
    \begin{scope}[shift={(9.9,1.4)}]
        \draw[black!45] (0,0) circle (1.35);
        \fill[black!12] (0,0) circle (1.35);
        \fill[white] (0,0) ellipse (0.95 and 0.55);
        \draw[thick] (0,0) ellipse (0.95 and 0.55);
        \foreach \p in {(-0.4,0.1),(0.3,-0.2),(0.0,0.3),(-0.6,-0.15),(0.55,0.15),(0.15,0.05),(-0.2,-0.3),(1.1,0.45),(-1.05,-0.55),(0.2,1.05),(-0.3,-1.0),(1.0,-0.6)}
            {\fill \p circle (1.3pt);}
        \node at (0,0.0) [black!60] {};
        \node at (1.05,1.15) {$\mc{J}'$};
        \node at (0,-0.75) [fill=white, inner sep=1pt] {$\mc{J}''$};
        \node[align=center] at (0,-2.15) {(c) large $\Var{\mb{Z}^\top\ms{Q}\,\mb{Z}}$:\\ split at $\xi=\kappa_n$};
    \end{scope}
\end{tikzpicture}
\caption{The construction of the label $\Lambda_j$ in \lemref{lem:partition}. Each dot is a message of user~$j$. (a) The initial cells bin the sums~\eqref{eq:L}, so every refinement satisfies~\eqref{eq:part_L}. (b) and (c) A cell $\mc{J}$, shown schematically by a planar projection of $\mb{Z}=\mb{A}_j^n-\mathbb{E}[\mb{A}_j^n\mid\mc{J}]$. In (b), if a projection $\mb{v}^\top\mb{Z}$ has a heavy tail, the cell is split at a level $x$ of this projection, and the means of the two parts move apart. In (c), if a quadratic form $\mb{Z}^\top\ms{Q}\,\mb{Z}$ varies too much, the cell is split where its centered value $\xi$ exceeds a threshold $\kappa_n$, and the parts differ in their means or in their covariance matrices.}
\label{fig:split}
\end{figure}

\begin{lemma} \label{lem:partition}
Let $\beta_n=(\log n)^5$ as in~\eqref{eq:eta}. For all sufficiently large $n$ and each $j\in\{1,2\}$, there exists a label $\Lambda_j$ of user~$j$ such that
\begin{align}
    H(\Lambda_j)&=O\left(\frac{\sqrt{n}}{(\log n)^3}\right), \label{eq:part_entropy}\\
    \E{\|\bm{\mu}_j^n\|^2}&=O(\Delta_n), \label{eq:part_mean}\\
    \left|L_{k,j}-\E{L_{k,j}\mid\Lambda_j}\right|&\leq1,\quad k\in\{1,\Sigma\}, \label{eq:part_L}
\end{align}
and, for every vector $\mb{v}^n\in\mathbb{R}^{n|\mc{X}_j|}$ and every symmetric matrix $\ms{Q}\in\mathbb{R}^{n|\mc{X}_j|\times n|\mc{X}_j|}$,
\begin{align}
    \E{\exp\left\{(\mb{v}^n)^\top\mb{Z}_j^n\right\}\,\middle|\,\Lambda_j}&\leq\exp\left\{\beta_n\|\mb{v}^n\|^2\right\}, \label{eq:part_mgf}\\
    \Var{(\mb{Z}_j^n)^\top\ms{Q}\,\mb{Z}_j^n\,\middle|\,\Lambda_j}&\leq n^{\frac{3}{4}}\|\ms{Q}\|_{\mr{F}}^2. \label{eq:part_var}
\end{align}
\end{lemma}

\begin{IEEEproof}[Proof sketch]
The label is built by splitting cells, as in Figure~\ref{fig:split}. It starts from $(\lfloor L_{1,j}\rfloor,\lfloor L_{\Sigma,j}\rfloor)$, which gives~\eqref{eq:part_L}, and splits a cell in two whenever a projection of $\mb{Z}_j^n$ has a heavy tail or a quadratic form in $\mb{Z}_j^n$ has a large variance. A split costs the probability of the cell times the binary entropy of its proportion, and it either moves the means of the two new cells apart, which \lemref{lem:means} limits, or makes their covariance matrices differ, which increases a bounded potential. See \appref{app:partition}.
\end{IEEEproof}

\subsection{Part B: Gaussian Approximation Within a Pair of Cells} \label{sec:partB}

From here on, $\Lambda_1$ and $\Lambda_2$ are the labels in \lemref{lem:partition}, and $\bm{\Lambda}\triangleq(\Lambda_1,\Lambda_2)$. Given $\bm{\Lambda}$, the two messages are independent and uniformly distributed on a pair of cells. The covariance matrices of the codewords within their cells satisfy
\begin{align}
    \ms{K}_j\triangleq\Cov{\mb{A}_j^n\mid\Lambda_j}\preceq2\beta_n\ms{I},\quad j\in\{1,2\}. \label{eq:cov}
\end{align}
%Indeed, comparing the two sides of~\eqref{eq:part_mgf}, with $\tau\mb{v}^n$ in place of $\mb{v}^n$, to second order at $\tau=0$, we get
Indeed, replacing $\mb{v}^n$ by $\tau\mb{v}^n$ in~\eqref{eq:part_mgf}, we observe that the difference between the right- and left-hand sides is nonnegative for all $\tau\in\mathbb{R}$ and vanishes at $\tau=0$. Hence, its second derivative at $\tau=0$ is nonnegative, which gives
\begin{align}
    (\mb{v}^n)^\top\ms{K}_j\mb{v}^n=\frac{\mathrm{d}^2}{\mathrm{d}\tau^2}\E{\exp\left\{\tau(\mb{v}^n)^\top\mb{Z}_j^n\right\}\,\middle|\,\Lambda_j}\bigg|_{\tau=0}\leq\frac{\mathrm{d}^2}{\mathrm{d}\tau^2}\exp\left\{\tau^2\beta_n\|\mb{v}^n\|^2\right\}\bigg|_{\tau=0}=2\beta_n\|\mb{v}^n\|^2, \label{eq:cov_expand}
\end{align}
which is~\eqref{eq:cov}. The bound~\eqref{eq:cov} still allows correlations across positions. In the variance of the interaction term, the correlations of the two users at the same pair of positions enter as products. These products are summed over distinct positions and divided by $n$. If their contribution did not vanish, the dispersion would differ from its value for independent symbols. By the Cauchy--Schwarz inequality, their contribution vanishes in mean if each user's sum of squared correlations is $o(n)$ in mean.

\subsubsection{Correlations Between the Outputs at Different Positions} \label{sec:b-output}

Hence, our goal is to show that the cross-covariance terms arising from distinct channel uses contribute negligibly to the covariance matrix of the normalized interaction term, so that the limiting dispersion matrix coincides with that of constant composition codes. Rather than bounding the correlations between the input symbols directly, we first bound those between the corresponding outputs, for which we have the relative entropy bound established in Part~A.

For $s,t\in[n]$ with $s\neq t$, let
\begin{align}
    \ms{F}_{s,t}\triangleq
    \Cov{\mb{B}_s,\mb{B}_t\mid\bm{\Lambda}}, \label{eq:F}
\end{align}
and let $\ms{F}\in\mathbb{R}^{n|\mc{Y}|\times n|\mc{Y}|}$ be the symmetric matrix that consists of these $|\mc{Y}|\times|\mc{Y}|$ blocks, with zero diagonal blocks. We show that 
    $\|\ms{F}\|_{\mr{F}}^2=\sum_{s\neq t}\|\ms{F}_{s,t}\|_{\mr{F}}^2$ is $o(n)$ in mean given $\mc{S}$. Via~\eqref{eq:rank} and~\eqref{eq:twouse}, we subsequently obtain an analogous bound for the input covariance matrices of the two users. As explained above, the Cauchy--Schwarz inequality then ensures that the cross-covariance terms contribute only $o(1)$ in mean to the covariance matrix of the normalized interaction term; see~\eqref{eq:sigma_diag}.

To bound $\|\ms{F}\|_{\mr{F}}^2$, we evaluate the statistic
\begin{align}
    \Gamma\triangleq(\mb{B}^n)^\top\ms{F}\,\mb{B}^n
    =\sum_{s=1}^{n}\sum_{t\in[n]\setminus\{s\}}
    \mb{B}_s^\top\ms{F}_{s,t}\mb{B}_t,\qquad
    \mb{B}^n\triangleq(\mb{B}_1,\dots,\mb{B}_n),
    \label{eq:Gamma}
\end{align}
in two ways. The mean of $\Gamma$ given $\bm{\Lambda}$ equals $\|\ms{F}\|_{\mr{F}}^2$ up to a term due to the change in the output marginals. To bound the mean of $\Gamma$ given $\mc{S}$ from above, we use~\eqref{eq:label} and an exponential moment bound under the product output distribution. The following lemma gives the latter bound for independent blocks.

\begin{lemma}[Quadratic forms of independent vectors] \label{lem:quadform}
Let $d$ be a positive integer. There exist $c_2>0$ and $c_3>0$, depending only on $d$, with the following property. Let $\mb{V}\triangleq(\mb{V}_1,\dots,\mb{V}_n)$ consist of independent random vectors in $\mathbb{R}^d$ with mean zero and entries in $[-1,1]$, and let $\ms{Q}\in\mathbb{R}^{nd\times nd}$ be symmetric with zero diagonal blocks of size $d\times d$. Then
\begin{align}
    \E{\exp\left\{\tau\,\mb{V}^\top\ms{Q}\mb{V}\right\}}\leq\exp\left\{c_3\tau^2\|\ms{Q}\|_{\mr{F}}^2\right\}\quad\text{for every }\tau\in\mathbb{R}\text{ with }|\tau|\,\|\ms{Q}\|\leq c_2. \label{eq:quadform}
\end{align}
\end{lemma}

\begin{IEEEproof}
Inequality~\eqref{eq:quadform} is the bound on the moment generating function of the off-diagonal sum in the proof of the Hanson--Wright inequality~\cite[Th.~6.2.2]{vershynin2026}, with independent blocks in place of entries. Since the diagonal blocks of $\ms{Q}$ vanish, the decoupling step~\cite[Ex.~6.3(c)]{vershynin2026} applies to the independent vectors in $\mathbb{R}^{nd}$ with the block $\mb{V}_t$ at position~$t$ and zero blocks elsewhere. The decoupled form is bilinear in $\mb{V}$ and an independent copy, so replacing both by standard Gaussian vectors needs only that $\mb{V}$ be sub-Gaussian. For a unit vector $\mb{v}$ with blocks $\mb{v}_t$, the independent centered summands $\mb{v}_t^\top\mb{V}_t$ of $\mb{v}^\top\mb{V}$ satisfy $|\mb{v}_t^\top\mb{V}_t|\leq\sqrt{d}\,\|\mb{v}_t\|$, so $\mb{v}^\top\mb{V}$ has sub-Gaussian norm $O(\sqrt{d})$ by Hoeffding's inequality, and $c_2$ and $c_3$ depend only on~$d$.
\end{IEEEproof}

The two evaluations of $\Gamma$, with \lemref{lem:quadform} for the second, give the following bound.

\begin{lemma} \label{lem:outcorr}
The matrices~\eqref{eq:F} satisfy
\begin{align}
    \E{\|\ms{F}\|_{\mr{F}}^2\,\middle|\,\mc{S}}=\E{\sum_{s=1}^{n}\sum_{t\in[n]\setminus\{s\}}\|\ms{F}_{s,t}\|_{\mr{F}}^2\,\middle|\,\mc{S}}=o(n). \label{eq:outcorr}
\end{align}
\end{lemma}

Since $\ms{F}$ is a function of $\bm{\Lambda}$, the conditioning on $\mc{S}$ in~\eqref{eq:outcorr} acts only on the distribution of $\bm{\Lambda}$.

\begin{IEEEproof}
Let $c_4\triangleq2(|\mc{X}_1|+|\mc{X}_2|)$. In \appref{app:Gamma}, we show that, within every pair of cells,
\begin{align}
    \|\ms{F}\|&\leq c_4\beta_n, \label{eq:Fnorm}\\
    \Var{\Gamma\mid\bm{\Lambda}}&=O\left(n^{\frac{7}{4}}\beta_n\right). \label{eq:Gamma_var}
\end{align}

Under the distribution $P_{\bm{\Lambda}}\prod_{t=1}^{n}P_{Y_t}$ of $(\bm{\Lambda},Y^n)$, the vectors $\mb{B}_t$ are independent of $\bm{\Lambda}$ and of each other, with mean zero and entries in $[-1,1]$. By~\eqref{eq:Fnorm}, \lemref{lem:quadform} applies given $\bm{\Lambda}$ with
\begin{align}
    \tau_n\triangleq\frac{c_2}{c_4\beta_n}, \label{eq:tau}
\end{align}
and gives
\begin{align}
    \mathbb{E}_{P_{\bm{\Lambda}}\prod_{t=1}^{n}P_{Y_t}}\left[\exp\left\{\tau_n\Gamma-c_3\tau_n^2\|\ms{F}\|_{\mr{F}}^2\right\}\right]\leq1. \label{eq:mgf_product}
\end{align}
Applying the Donsker--Varadhan variational formula~\cite[Th.~4.6]{polyanskiy2025} to the two distributions of $(\bm{\Lambda},Y^n)$ in~\eqref{eq:label} and to the function in~\eqref{eq:mgf_product}, we get
\begin{align}
    \E{\tau_n\Gamma-c_3\tau_n^2\|\ms{F}\|_{\mr{F}}^2\,\middle|\,\mc{S}}\leq D_n+\frac{H(\Lambda_1)+H(\Lambda_2)}{p}, \label{eq:Gamma_upper}
\end{align}
where $D_n$ is the divergence~\eqref{eq:Dn} and $p=\Prob{\mc{S}}$ as in~\eqref{eq:rect_success}.

In the other direction, let $\bm{\mu}_Y^n\triangleq\E{\mb{B}^n\mid\bm{\Lambda}}$. Since $\ms{F}$ has zero diagonal blocks,~\eqref{eq:Gamma} and~\eqref{eq:Fnorm} give
\begin{align}
    \E{\Gamma\mid\bm{\Lambda}}=\|\ms{F}\|_{\mr{F}}^2+(\bm{\mu}_Y^n)^\top\ms{F}\,\bm{\mu}_Y^n\geq\|\ms{F}\|_{\mr{F}}^2-c_4\beta_n\|\bm{\mu}_Y^n\|^2. \label{eq:Gamma_mean}
\end{align}
The block of $\bm{\mu}_Y^n$ at $t$ is $P_{Y_t|\bm{\Lambda}}-P_{Y_t}$, the image under $\ms{W}$ of $P_{X_{1,t}|\Lambda_1}P_{X_{2,t}|\Lambda_2}-P_{X_{1,t}}P_{X_{2,t}}$, so its norm is $O(\|\bm{\mu}_{1,t}\|+\|\bm{\mu}_{2,t}\|)$, and~\eqref{eq:part_mean} gives
\begin{align}
    \E{\|\bm{\mu}_Y^n\|^2}=O(\Delta_n). \label{eq:nu_mean}
\end{align}
To use~\eqref{eq:Gamma_mean} given $\mc{S}$, we apply the second bound in~\eqref{eq:condS} to $\Gamma-\E{\Gamma\mid\bm{\Lambda}}$, whose second moment is the average of the conditional variance in~\eqref{eq:Gamma_var}. Applying the first bound in~\eqref{eq:condS} to $\|\bm{\mu}_Y^n\|^2$ and using~\eqref{eq:nu_mean}, we obtain
\begin{align}
    \E{\Gamma\mid\mc{S}}\geq\E{\|\ms{F}\|_{\mr{F}}^2\,\middle|\,\mc{S}}-O\left(\beta_n\Delta_n+n^{\frac{7}{8}}\beta_n^{\frac{1}{2}}\right). \label{eq:Gamma_lower}
\end{align}
For all sufficiently large $n$, we have $c_3\tau_n\leq\frac{1}{2}$, and combining~\eqref{eq:Gamma_upper} with~\eqref{eq:Gamma_lower}, \lemref{lem:divergence}, and~\eqref{eq:part_entropy} gives
\begin{align}
    \E{\|\ms{F}\|_{\mr{F}}^2\,\middle|\,\mc{S}}\leq\frac{2}{\tau_n}\left(D_n+\frac{H(\Lambda_1)+H(\Lambda_2)}{p}\right)+O\left(\beta_n\Delta_n+n^{\frac{7}{8}}\beta_n^{\frac{1}{2}}\right)=O\left(n^{\frac{7}{8}}(\log n)^{\frac{5}{2}}\right), \label{eq:outcorr_bound}
\end{align}
where~\eqref{eq:eta} and~\eqref{eq:tau} give the last step, and~\eqref{eq:outcorr} follows.
\end{IEEEproof}

\subsubsection{Correlations Between the Inputs at Different Positions} \label{sec:b-input}

Given a pair of cells, the pairs $(X_{1,s},X_{1,t})$ and $(X_{2,s},X_{2,t})$ are independent, and $Y_s$ and $Y_t$ are the outputs of two channel uses with these inputs. For inputs with the marginals $P_1^\star$ and $P_2^\star$, condition~\eqref{eq:twouse} states that such outputs are independent only if the inputs of each user are, and the following lemma makes this quantitative near $P^\star$.

\begin{lemma}[Two channel uses] \label{lem:twouse}
There exist $r_2>0$ and $c_5>0$ with the following property. For $j\in\{1,2\}$, let $P_{X_jX_j'}$ be a joint distribution on $\mc{X}_j\times\mc{X}_j$ whose two marginals are within distance $r_2$ of $P_j^\star$, and let $P_{YY'}$ be given by~\eqref{eq:twouse_law}. Then, regarding joint distributions as matrices,
\begin{align}
    \sum_{j=1}^{2}\left\|P_{X_jX_j'}-P_{X_j}P_{X_j'}\right\|_{\mr{F}}^2\leq c_5\left\|P_{YY'}-P_YP_{Y'}\right\|_{\mr{F}}^2. \label{eq:twouse_quant}
\end{align}
\end{lemma}

\begin{IEEEproof}
Let $\ms{R}_j\triangleq P_{X_jX_j'}-P_{X_j}P_{X_j'}$, and let $\ms{R}$ be the block diagonal matrix with the blocks $\ms{R}_1$ and $\ms{R}_2$. Let $\ms{P}^\star$ be the matrix in~\eqref{eq:rank}, and let $\ms{P}$ and $\ms{P}'$ be the same matrix with the marginals $(P_{X_1},P_{X_2})$ and $(P_{X_1'},P_{X_2'})$ in place of $(P_1^\star,P_2^\star)$. Expanding~\eqref{eq:twouse_law} with $P_{X_jX_j'}=P_{X_j}P_{X_j'}+\ms{R}_j$ gives
\begin{align}
    P_{YY'}-P_YP_{Y'}=\ms{P}^\top\ms{R}\,\ms{P}'+\ms{R}_{12}, \label{eq:twouse_expand}
\end{align}
where
\begin{align}
    \ms{R}_{12}(y,y')&\triangleq\sum_{x_1,x_1'\in\mc{X}_1}\,\sum_{x_2,x_2'\in\mc{X}_2}\ms{R}_1(x_1,x_1')\ms{R}_2(x_2,x_2')\ms{W}(y|x_1,x_2)\ms{W}(y'|x_1',x_2'), \label{eq:R12_def}\\
    \|\ms{R}_{12}\|_{\mr{F}}&\leq|\mc{X}_1||\mc{X}_2|\,\|\ms{R}_1\|_{\mr{F}}\|\ms{R}_2\|_{\mr{F}}\leq|\mc{X}_1||\mc{X}_2|\,\|\ms{R}\|_{\mr{F}}^2. \label{eq:R12}
\end{align}
The rows and the columns of $\ms{R}$ lie in the subspace $\mc{V}$ of vectors whose first $|\mc{X}_1|$ entries and last $|\mc{X}_2|$ entries each sum to zero. By~\eqref{eq:rank}, the null space of $(\ms{P}^\star)^\top$ is spanned by $(P_1^\star,-P_2^\star)$, which is not in $\mc{V}$, so $(\ms{P}^\star)^\top$ is one-to-one on $\mc{V}$.

Suppose that~\eqref{eq:twouse_quant} fails for every choice of $r_2$ and $c_5$. Then there are joint distributions whose marginals converge to $P_1^\star$ and $P_2^\star$, with $\ms{R}\neq\mathbf{0}$ and
\begin{align}
    \frac{\left\|P_{YY'}-P_YP_{Y'}\right\|_{\mr{F}}}{\|\ms{R}\|_{\mr{F}}}\to0. \label{eq:ratio}
\end{align}
Along a subsequence, the joint distributions converge, $\ms{R}\to\bar{\ms{R}}$, and $\frac{\ms{R}}{\|\ms{R}\|_{\mr{F}}}\to\tilde{\ms{R}}$. If $\bar{\ms{R}}\neq\mathbf{0}$, the limit distributions have the marginals $P_1^\star$ and $P_2^\star$, are not both product distributions, and give $P_{YY'}=P_Y^\star P_Y^\star$, which contradicts~\eqref{eq:twouse}. If $\bar{\ms{R}}=\mathbf{0}$, then $\frac{\ms{R}_{12}}{\|\ms{R}\|_{\mr{F}}}\to\mathbf{0}$ by~\eqref{eq:R12}, and dividing~\eqref{eq:twouse_expand} by $\|\ms{R}\|_{\mr{F}}$ gives, by~\eqref{eq:ratio},
\begin{align}
    (\ms{P}^\star)^\top\tilde{\ms{R}}\,\ms{P}^\star=\mathbf{0}. \label{eq:limit_R}
\end{align}
The columns of $\tilde{\ms{R}}\,\ms{P}^\star$ lie in $\mc{V}$, so $\tilde{\ms{R}}\,\ms{P}^\star=\mathbf{0}$; the rows of $\tilde{\ms{R}}$ also lie in $\mc{V}$ and are mapped to zero by $(\ms{P}^\star)^\top$, so $\tilde{\ms{R}}=\mathbf{0}$, which is impossible since $\|\tilde{\ms{R}}\|_{\mr{F}}=1$.
\end{IEEEproof}

The input correlations are the blocks
\begin{align}
    \ms{K}_{j,s,t}\triangleq\Cov{\mb{A}_{j,s},\mb{A}_{j,t}\mid\Lambda_j},\quad s,t\in[n], \label{eq:Kjst}
\end{align}
of $\ms{K}_j$. Within a pair of cells, the cross-covariance matrix of the indicator vectors of two symbols is their joint distribution minus the product of their marginal distributions. Hence, for distinct positions $s$ and $t$ at which the distributions of the symbols in the cells are close to $P_1^\star$ and $P_2^\star$, \lemref{lem:twouse} applies with $\ms{K}_{j,s,t}$ in place of $\ms{R}_j$ and $\ms{F}_{s,t}$ in place of $P_{YY'}-P_YP_{Y'}$. To obtain the following bound from \lemref{lem:outcorr}, we account for the other positions and remove the conditioning on~$\mc{S}$.

\begin{lemma} \label{lem:incorr}
For each $j\in\{1,2\}$,
\begin{align}
    \E{\sum_{s=1}^{n}\sum_{t\in[n]\setminus\{s\}}\|\ms{K}_{j,s,t}\|_{\mr{F}}^2}=o(n). \label{eq:incorr}
\end{align}
\end{lemma}

\begin{IEEEproof}
Fix a pair of cells, and let
\begin{align}
    \mc{T}\triangleq\left\{t\in[n]\colon\left\|P_{X_{1,t}|\Lambda_1}-P_1^\star\right\|>r_2\text{ or }\left\|P_{X_{2,t}|\Lambda_2}-P_2^\star\right\|>r_2\right\} \label{eq:badset}
\end{align}
be the positions where \lemref{lem:twouse} does not apply. If $s,t\notin\mc{T}$ and $s\neq t$, then \lemref{lem:twouse} gives
\begin{align}
    \|\ms{K}_{1,s,t}\|_{\mr{F}}^2+\|\ms{K}_{2,s,t}\|_{\mr{F}}^2\leq c_5\|\ms{F}_{s,t}\|_{\mr{F}}^2. \label{eq:K_good}
\end{align}
A position in $\mc{T}$ enters one block row and one block column of $\ms{K}_j$. Since $\ms{K}_j^2\preceq2\beta_n\ms{K}_j$ by~\eqref{eq:cov} and the trace of the covariance matrix of an indicator vector is at most one,
\begin{align}
    \sum_{s=1}^{n}\|\ms{K}_{j,s,t}\|_{\mr{F}}^2=\mr{tr}\left((\ms{K}_j^2)_{t,t}\right)\leq2\beta_n\,\mr{tr}(\ms{K}_{j,t,t})\leq2\beta_n, \label{eq:row}
\end{align}
where $(\ms{K}_j^2)_{t,t}$ is the diagonal block of $\ms{K}_j^2$ at $t$. By~\eqref{eq:K_good} and~\eqref{eq:row},
\begin{align}
    \sum_{j=1}^{2}\sum_{s=1}^{n}\sum_{t\in[n]\setminus\{s\}}\|\ms{K}_{j,s,t}\|_{\mr{F}}^2\leq c_5\|\ms{F}\|_{\mr{F}}^2+8\beta_n|\mc{T}|. \label{eq:K_F}
\end{align}
A position is in $\mc{T}$ only if~\eqref{eq:bad} with $r=\frac{r_2}{2}$ counts it or $\|\bm{\mu}_{1,t}\|+\|\bm{\mu}_{2,t}\|>\frac{r_2}{2}$, so the first bound in~\eqref{eq:condS},~\eqref{eq:bad}, and~\eqref{eq:part_mean} give
\begin{align}
    \E{|\mc{T}|\,\middle|\,\mc{S}}=O(\Delta_n). \label{eq:T_size}
\end{align}
With \lemref{lem:outcorr} and $\beta_n\Delta_n=\sqrt{n}\,(\log n)^7=o(n)$, the mean of~\eqref{eq:K_F} given $\mc{S}$ is $o(n)$. It remains to drop the conditioning on $\mc{S}$. For each $j$, the double sum in~\eqref{eq:incorr} is a function of $W_j$ alone, at most $\|\ms{K}_j\|_{\mr{F}}^2\leq2\beta_nn$ by~\eqref{eq:cov}, so~\eqref{eq:rect_product} changes its mean by at most
\begin{align}
    \frac{8}{p}\eta_n\beta_nn=\frac{8}{p}\sqrt{n}\,(\log n)^7=o(n), \label{eq:drop_S}
\end{align}
and~\eqref{eq:incorr} holds.
\end{IEEEproof}

\subsubsection{Gaussian Approximation} \label{sec:b-gauss}

We now split the sums of the information densities within a pair of cells. For $k\in\{1,\Sigma\}$ and $t\in[n]$, let $\ms{H}_{k,t}\in\mathbb{R}^{|\mc{X}_1|\times|\mc{X}_2|}$ be the matrix of the channel means of the densities,
\begin{align}
    \ms{H}_{k,t}(x_1,x_2)\triangleq\sum_{y\in\mc{Y}}\ms{W}(y|x_1,x_2)\,\imath_{k,t}(x_1,x_2,y), \label{eq:H}
\end{align}
and define the \emph{interaction term} and the \emph{noise term},
\begin{align}
    J_k&\triangleq\frac{1}{\sqrt{n}}\sum_{t=1}^{n}\mb{Z}_{1,t}^\top\ms{H}_{k,t}\mb{Z}_{2,t}, \label{eq:J}\\
    N_k&\triangleq\frac{1}{\sqrt{n}}\sum_{t=1}^{n}\left(\imath_{k,t}(X_{1,t},X_{2,t},Y_t)-\ms{H}_{k,t}(X_{1,t},X_{2,t})\right), \label{eq:N}
\end{align}
with $\mb{J}\triangleq(J_1,J_\Sigma)^\top$ and $\mb{N}\triangleq(N_1,N_\Sigma)^\top$. By~\eqref{eq:A},~\eqref{eq:mu_block}, and~\eqref{eq:centered},
\begin{align}
    \ms{H}_{k,t}(X_{1,t},X_{2,t})=\left(\mb{Z}_{1,t}+P_{X_{1,t}|\Lambda_1}\right)^\top\ms{H}_{k,t}\left(\mb{Z}_{2,t}+P_{X_{2,t}|\Lambda_2}\right), \label{eq:H_bilinear}
\end{align}
so
\begin{align}
    \sum_{t=1}^{n}\imath_{k,t}(X_{1,t},X_{2,t},Y_t)=\sqrt{n}\,(J_k+N_k)+\sum_{t=1}^{n}\left(\mb{Z}_{1,t}^\top\ms{H}_{k,t}P_{X_{2,t}|\Lambda_2}+P_{X_{1,t}|\Lambda_1}^\top\ms{H}_{k,t}\mb{Z}_{2,t}+P_{X_{1,t}|\Lambda_1}^\top\ms{H}_{k,t}P_{X_{2,t}|\Lambda_2}\right). \label{eq:decomp}
\end{align}
Given the pair of cells, the last sum in~\eqref{eq:decomp} is a function of $W_1$, plus a function of $W_2$, plus a constant. The coefficients of the two linear forms use the other user's marginals within a cell, whereas the sums in~\eqref{eq:L} use the marginals on the whole rectangle. The interaction term and the noise term carry the two parts of the dispersion matrix,
\begin{align}
    \ms{V}_{\mr{N}}\triangleq\E{\Cov{\bm{\imath}\mid X_1,X_2}},\qquad\ms{V}_{\mr{J}}\triangleq\ms{V}_\alpha-\ms{V}_{\mr{N}}, \label{eq:VJN}
\end{align}
where $(X_1,X_2,Y)\sim P^\star\ms{W}$. By the law of total covariance and~\eqref{eq:V},
\begin{align}
    \ms{V}_{\mr{J}}=\Cov{\E{\bm{\imath}\mid X_1,X_2}-\E{\bm{\imath}\mid X_1}-\E{\bm{\imath}\mid X_2}}. \label{eq:VJ_cov}
\end{align}

The bound in \lemref{lem:incorr} lets us approximate the variance of the interaction term. To determine its distribution, we use the fact that, given the cells, the vectors $\mb{Z}_1^n$ and $\mb{Z}_2^n$ in~\eqref{eq:centered} are independent and each satisfies~\eqref{eq:part_mgf} and~\eqref{eq:part_var}. The following lemma approximates a bilinear form in such vectors by a Gaussian random variable with the same variance.

\begin{lemma}[Bilinear forms] \label{lem:bilinear}
Let $c_6\geq1$ and $v_0>0$, and let $\beta_n=(\log n)^5$ as in~\eqref{eq:eta}. There exists $\delta_n\to0$, depending only on $c_6$ and $v_0$, with the following property. Let $d_1,d_2\leq c_6n$, and let $\mb{Z}_1\in\mathbb{R}^{d_1}$ and $\mb{Z}_2\in\mathbb{R}^{d_2}$ be independent random vectors with finitely many values, mean zero, and $\|\mb{Z}_j\|^2\leq c_6n$ such that, for $j\in\{1,2\}$, every $\mb{v}\in\mathbb{R}^{d_j}$, and every symmetric $\ms{Q}\in\mathbb{R}^{d_j\times d_j}$,
\begin{align}
    \E{\exp\left\{\mb{v}^\top\mb{Z}_j\right\}}&\leq\exp\left\{\beta_n\|\mb{v}\|^2\right\}, \label{eq:bil_mgf}\\
    \Var{\mb{Z}_j^\top\ms{Q}\,\mb{Z}_j}&\leq n^{\frac{3}{4}}\|\ms{Q}\|_{\mr{F}}^2. \label{eq:bil_var}
\end{align}
Let $\ms{H}\in\mathbb{R}^{d_1\times d_2}$ satisfy $\|\ms{H}\|\leq c_6$, and let
\begin{align}
    \sigma^2\triangleq\frac{1}{n}\E{\left(\mb{Z}_1^\top\ms{H}\mb{Z}_2\right)^2}. \label{eq:sigma_bil}
\end{align}
If $\sigma^2\leq v_0$, then
\begin{align}
    \left|\E{\exp\left\{\frac{\mathrm{i}}{\sqrt{n}}\,\mb{Z}_1^\top\ms{H}\mb{Z}_2\right\}}-\exp\left\{-\frac{\sigma^2}{2}\right\}\right|\leq\delta_n. \label{eq:bilinear}
\end{align}
\end{lemma}

\begin{IEEEproof}[Proof sketch]
Let $J\triangleq\frac{1}{\sqrt{n}}\mb{Z}_1^\top\ms{H}\mb{Z}_2$, so that $\Var{J}=\sigma^2$. Using the sub-Gaussianity assumption~\eqref{eq:bil_mgf}, a Gaussian comparison theorem~\cite{vanhandel2025}, and a coupling result~\cite{hua2026}, we couple $\mb{Z}_1$ to a Gaussian random vector $\mb{G}\sim\mc{N}(\mathbf{0},s_n\ms{I})$, where $s_n=O(\beta_n)$, such that $\E{\mb{G}\mid\mb{Z}_1}=\mb{Z}_1$. We take the pair $(\mb{Z}_1,\mb{G})$ to be independent of $\mb{Z}_2$. Define the corresponding bilinear form $J_{\mr{G}}\triangleq\frac{1}{\sqrt{n}}\mb{G}^\top\ms{H}\mb{Z}_2$. 
The advantage of this coupling is that $J_{\mr{G}}$ is Gaussian given $\mb{Z}_2$, while $\E{J_{\mr{G}}\mid\mb{Z}_1,\mb{Z}_2}=J$. However, the coupling introduces additional variance, which we must account for to recover the moments of $J$. To this end, define $V\triangleq\Var{J_{\mr{G}}\mid\mb{Z}_2}-\Var{J_{\mr{G}}\mid\mb{Z}_1,\mb{Z}_2}$.   By the law of total variance, $\E{V}=\Var{J}=\sigma^2$. Using the quadratic form variance bound~\eqref{eq:bil_var}, we further show that $\E{(V-\sigma^2)^2}=o(1)$. Combining this concentration result with bounds on the higher conditional cumulants of $J_{\mr{G}}-J$ given $(\mb{Z}_1,\mb{Z}_2)$, we show that each fixed moment of $J$ differs by $o(1)$ from the corresponding moment of $\mc{N}(0,\sigma^2)$. A Taylor expansion of the characteristic function then yields~\eqref{eq:bilinear}. See \appref{app:bilinear} for the details.
\end{IEEEproof}
% \begin{IEEEproof}
% Independently of $\mb{Z}_2$, we couple $\mb{Z}_1$ to a Gaussian vector whose conditional mean given $\mb{Z}_1$ is $\mb{Z}_1$. Replacing $\mb{Z}_1$ by this vector makes the normalized bilinear form Gaussian given $\mb{Z}_2$. Given $\mb{Z}_1$ and $\mb{Z}_2$, the mean of the new form is the original form. The variance of the new form given $\mb{Z}_2$ minus its variance given $\mb{Z}_1$ and $\mb{Z}_2$ concentrates at $\sigma^2$. Using this fact and bounds on the higher conditional cumulants, we show that each fixed moment of the original form differs by $o(1)$ from the corresponding moment of $\mc{N}(0,\sigma^2)$. See \appref{app:bilinear}.
% \end{IEEEproof}

Given the messages, $\mb{J}$ is fixed and the summands of $\mb{N}$ are independent. We show that the conditional characteristic function of $\mb{N}$ approaches that of $\mc{N}(\mathbf{0},\ms{V}_{\mr{N}})$ in mean over the messages. We then apply \lemref{lem:bilinear} to each projection $\mb{u}^\top\mb{J}$ to obtain the joint Gaussian approximation for $\mb{J}+\mb{N}$.

\begin{lemma}[Gaussian approximation] \label{lem:gauss}
For every $\mb{u}\in\mathbb{R}^2$,
\begin{align}
    \lim_{n\to\infty}\E{\left|\E{\exp\left\{\mathrm{i}\,\mb{u}^\top(\mb{J}+\mb{N})\right\}\,\middle|\,\bm{\Lambda}}-\exp\left\{-\frac{1}{2}\mb{u}^\top\ms{V}_\alpha\mb{u}\right\}\right|}&=0, \label{eq:gauss}\\
    \lim_{n\to\infty}\E{\left|\E{(\mb{u}^\top\mb{J})^2\,\middle|\,\bm{\Lambda}}-\mb{u}^\top\ms{V}_{\mr{J}}\mb{u}\right|}&=0. \label{eq:gauss_var}
\end{align}
\end{lemma}

\begin{IEEEproof}
Fix $\mb{u}$, and let the constants implied by $O(\cdot)$ depend on it. Since $\mb{J}$ and $\bm{\Lambda}$ are functions of the messages, $\ms{V}_\alpha=\ms{V}_{\mr{J}}+\ms{V}_{\mr{N}}$, and characteristic functions are bounded by one,
\begin{align}
    \left|\E{\exp\left\{\mathrm{i}\,\mb{u}^\top(\mb{J}+\mb{N})\right\}\,\middle|\,\bm{\Lambda}}-\exp\left\{-\frac{1}{2}\mb{u}^\top\ms{V}_\alpha\mb{u}\right\}\right|&\leq\E{\left|\E{\exp\left\{\mathrm{i}\,\mb{u}^\top\mb{N}\right\}\,\middle|\,W_1,W_2}-\exp\left\{-\frac{1}{2}\mb{u}^\top\ms{V}_{\mr{N}}\mb{u}\right\}\right|\,\middle|\,\bm{\Lambda}}\notag\\
    &\quad+\left|\E{\exp\left\{\mathrm{i}\,\mb{u}^\top\mb{J}\right\}\,\middle|\,\bm{\Lambda}}-\exp\left\{-\frac{1}{2}\mb{u}^\top\ms{V}_{\mr{J}}\mb{u}\right\}\right|. \label{eq:cf_split}
\end{align}
We show that both terms on the right-hand side of~\eqref{eq:cf_split} vanish in mean.

\emph{Noise term:} Given the messages, $\mb{u}^\top\mb{N}$ is a sum of $n$ independent terms with mean zero and absolute values $O(n^{-\frac{1}{2}})$. Expanding the characteristic function of each term to second order, we get
\begin{align}
    \E{\exp\left\{\mathrm{i}\,\mb{u}^\top\mb{N}\right\}\,\middle|\,W_1,W_2}=\exp\left\{-\frac{1}{2}\mb{u}^\top\Cov{\mb{N}\mid W_1,W_2}\mb{u}\right\}+O\left(n^{-\frac{1}{2}}\right). \label{eq:noise_cf}
\end{align}
Each entry of $\Cov{\mb{N}\mid W_1,W_2}$ is an average over $t\in[n]$ of bounded functions of $(X_{1,t},X_{2,t})$. We claim that, for all functions $\psi_t\colon\mc{X}_1\times\mc{X}_2\to[-1,1]$, $t\in[n]$, such averages satisfy
\begin{align}
    \E{\left|\sum_{t=1}^{n}\left(\psi_t(X_{1,t},X_{2,t})-\E{\psi_t(X_{1,t},X_{2,t})}\right)\right|}=O\left(\sqrt{n\Delta_n}\right), \label{eq:avg}
\end{align}
where $\Delta_n=\sqrt{n}\,(\log n)^2$ is the sequence in~\eqref{eq:eta}. To prove~\eqref{eq:avg}, let $\ms{\Theta}_t$ be the $|\mc{X}_1|\times|\mc{X}_2|$ matrix of the values of $\psi_t$, and let $\ms{\Theta}$ be the block diagonal matrix with the blocks $\ms{\Theta}_t$. Then
\begin{align}
    \sum_{t=1}^{n}\left(\psi_t(X_{1,t},X_{2,t})-\E{\psi_t(X_{1,t},X_{2,t})}\right)=(\mb{A}_1^n)^\top\ms{\Theta}\,\mb{A}_2^n+\sum_{t=1}^{n}\left(\mb{A}_{1,t}^\top\ms{\Theta}_tP_{X_{2,t}}+P_{X_{1,t}}^\top\ms{\Theta}_t\mb{A}_{2,t}\right). \label{eq:avg_decomp}
\end{align}
By the law of total covariance,~\eqref{eq:part_mean}, and~\eqref{eq:cov},
\begin{align}
    \left\|\Cov{\mb{A}_j^n}\right\|\leq2\beta_n+\E{\|\bm{\mu}_j^n\|^2}=O(\Delta_n),\qquad\mr{tr}\left(\Cov{\mb{A}_j^n}\right)\leq n. \label{eq:covA}
\end{align}
Since $\mb{A}_1^n$ and $\mb{A}_2^n$ are independent with mean zero,~\eqref{eq:covA} bounds the second moments of the three forms in~\eqref{eq:avg_decomp} by $O(n\Delta_n)$, and~\eqref{eq:avg} follows by the Cauchy--Schwarz inequality. The mean of $\Cov{\mb{N}\mid W_1,W_2}$ is the average over $t$ of $\ms{V}_{\mr{N}}$ with $P_t=P_{X_{1,t}}P_{X_{2,t}}$ in place of $P^\star$, which is continuous in $P_t$, and all but $O(\Delta_n)$ positions have $P_t$ near $P^\star$ by~\eqref{eq:bad}. With~\eqref{eq:avg}, we obtain
\begin{align}
    \lim_{n\to\infty}\E{\left\|\Cov{\mb{N}\mid W_1,W_2}-\ms{V}_{\mr{N}}\right\|}=0, \label{eq:noise_cov}
\end{align}
and~\eqref{eq:noise_cf} and the inequality
\begin{align}
    \left|\exp\left\{-\frac{a}{2}\right\}-\exp\left\{-\frac{b}{2}\right\}\right|\leq\frac{1}{2}|a-b|,\quad a,b\geq0, \label{eq:exp_lip}
\end{align}
show that the first term on the right-hand side of~\eqref{eq:cf_split} vanishes in mean.

\emph{Interaction term:} Given the cells, we identify the conditional variance of $\mb{u}^\top\mb{J}$, which proves~\eqref{eq:gauss_var}, and then apply \lemref{lem:bilinear}. Let $\ms{H}_{\mb{u},t}\triangleq u_1\ms{H}_{1,t}+u_\Sigma\ms{H}_{\Sigma,t}$, and let $\ms{H}$ be the block diagonal matrix with the blocks $\ms{H}_{\mb{u},t}$, so that $\mb{u}^\top\mb{J}=\frac{1}{\sqrt{n}}(\mb{Z}_1^n)^\top\ms{H}\mb{Z}_2^n$. Given $\bm{\Lambda}$, the vectors $\mb{Z}_1^n$ and $\mb{Z}_2^n$ are independent with mean zero and satisfy~\eqref{eq:bil_mgf} and~\eqref{eq:bil_var} by~\eqref{eq:part_mgf} and~\eqref{eq:part_var}. The other hypotheses of \lemref{lem:bilinear} hold with $d_j=n|\mc{X}_j|$, since $\|\mb{Z}_j^n\|^2\leq2n$ and, by~\eqref{eq:density_bound}, $\|\ms{H}\|\leq c_6$ for the constant
\begin{align}
    c_6\triangleq\max\left\{2,\,|\mc{X}_1|,\,|\mc{X}_2|,\,(|u_1|+|u_\Sigma|)\sqrt{|\mc{X}_1||\mc{X}_2|}\log\frac{1}{w_{\min}}\right\}. \label{eq:c6}
\end{align}
Given $\bm{\Lambda}$, the $\sigma^2$ in~\eqref{eq:sigma_bil} is the conditional variance of $\mb{u}^\top\mb{J}$. Expanding the square and factoring the expectation across $\mb{Z}_1^n$ and $\mb{Z}_2^n$, we obtain
\begin{align}
    \sigma^2=\E{(\mb{u}^\top\mb{J})^2\,\middle|\,\bm{\Lambda}}=\frac{1}{n}\sum_{s=1}^{n}\sum_{t=1}^{n}\mr{tr}\left(\ms{H}_{\mb{u},s}\ms{K}_{2,s,t}\ms{H}_{\mb{u},t}^\top\ms{K}_{1,t,s}\right). \label{eq:sigma}
\end{align}
A term with $s\neq t$ is at most $c_6^2\|\ms{K}_{1,t,s}\|_{\mr{F}}\|\ms{K}_{2,s,t}\|_{\mr{F}}$ in absolute value, so, by the Cauchy--Schwarz inequality and \lemref{lem:incorr}, these terms contribute $o(1)$ in mean,
\begin{align}
    \E{\left|\sigma^2-\frac{1}{n}\sum_{t=1}^{n}\mr{tr}\left(\ms{H}_{\mb{u},t}\ms{K}_{2,t,t}\ms{H}_{\mb{u},t}^\top\ms{K}_{1,t,t}\right)\right|}=o(1). \label{eq:sigma_diag}
\end{align}
In a term with $s=t$, we replace $\ms{K}_{j,t,t}=\Cov{\mb{A}_{j,t}\mid\Lambda_j}$ by $\Cov{\mb{A}_{j,t}}$. By~\eqref{eq:mu_block} and the Cauchy--Schwarz inequality,
\begin{align}
    \left\|\ms{K}_{j,t,t}-\Cov{\mb{A}_{j,t}}\right\|_{\mr{F}}\leq3\|\bm{\mu}_{j,t}\|,\qquad\E{\sum_{t=1}^{n}\|\bm{\mu}_{j,t}\|}\leq\sqrt{n\E{\|\bm{\mu}_j^n\|^2}}=O\left(\sqrt{n\Delta_n}\right). \label{eq:K_diag}
\end{align}
As these covariance matrices have Frobenius norms at most one, the replacement changes the sum in~\eqref{eq:sigma_diag} by $O(\sqrt{\Delta_n/n})$ in mean. The new term is the variance of $\mb{A}_{1,t}^\top\ms{H}_{\mb{u},t}\mb{A}_{2,t}$, which is $\mb{u}^\top\ms{V}_{\mr{J}}\mb{u}$ with $P_t$ in place of $P^\star$, by~\eqref{eq:VJ_cov} and by~\eqref{eq:H_bilinear} with $\mb{A}_{j,t}$ and $P_{X_{j,t}}$ in place of $\mb{Z}_{j,t}$ and $P_{X_{j,t}|\Lambda_j}$. Continuity and~\eqref{eq:bad} then give~\eqref{eq:gauss_var}.

Finally, let $v_0\triangleq\mb{u}^\top\ms{V}_{\mr{J}}\mb{u}+1$, and let $\delta_n\to0$ be the sequence in \lemref{lem:bilinear} for this $v_0$ and the constant~\eqref{eq:c6}. If $\sigma^2\leq v_0$, then
\begin{align}
    \left|\E{\exp\left\{\mathrm{i}\,\mb{u}^\top\mb{J}\right\}\,\middle|\,\bm{\Lambda}}-\exp\left\{-\frac{1}{2}\mb{u}^\top\ms{V}_{\mr{J}}\mb{u}\right\}\right|&\leq\left|\E{\exp\left\{\mathrm{i}\,\mb{u}^\top\mb{J}\right\}\,\middle|\,\bm{\Lambda}}-\exp\left\{-\frac{\sigma^2}{2}\right\}\right|+\frac{1}{2}\left|\sigma^2-\mb{u}^\top\ms{V}_{\mr{J}}\mb{u}\right| \label{eq:inter_triangle}\\
    &\leq\delta_n+\frac{1}{2}\left|\sigma^2-\mb{u}^\top\ms{V}_{\mr{J}}\mb{u}\right|, \label{eq:inter_small}
\end{align}
where~\eqref{eq:inter_triangle} is the triangle inequality with~\eqref{eq:exp_lip}, and~\eqref{eq:inter_small} is \lemref{lem:bilinear}. If $\sigma^2>v_0$, the left-hand side of~\eqref{eq:inter_triangle} is at most two, since characteristic functions are bounded by one. In both cases,
\begin{align}
    \left|\E{\exp\left\{\mathrm{i}\,\mb{u}^\top\mb{J}\right\}\,\middle|\,\bm{\Lambda}}-\exp\left\{-\frac{1}{2}\mb{u}^\top\ms{V}_{\mr{J}}\mb{u}\right\}\right|\leq\delta_n+\frac{1}{2}\left|\sigma^2-\mb{u}^\top\ms{V}_{\mr{J}}\mb{u}\right|+2\cdot\1{\sigma^2>v_0}. \label{eq:inter_bound}
\end{align}
By Markov's inequality, $\Prob{\sigma^2>v_0}\leq\E{|\sigma^2-\mb{u}^\top\ms{V}_{\mr{J}}\mb{u}|}$, so~\eqref{eq:gauss_var} makes the mean of the right-hand side of~\eqref{eq:inter_bound} vanish, which completes the proof of~\eqref{eq:gauss}.
\end{IEEEproof}
\subsection{Part C: Converse Bound for One Pair of Cells} \label{sec:partC}

\subsubsection{Output Distributions of a Pair of Cells} \label{sec:c-ref}

Given $\bm{\Lambda}$, the symbols $X_{1,t}$ and $X_{2,t}$ are independent, with the distribution
\begin{align}
    P_{t|\bm{\Lambda}}\triangleq P_{X_{1,t}|\Lambda_1}P_{X_{2,t}|\Lambda_2}. \label{eq:Pcell}
\end{align}
Let $\tilde{\imath}_{1,t}$ and $\tilde{\imath}_{\Sigma,t}$ be the information densities~\eqref{eq:i1} and~\eqref{eq:iSigma} with $P_{t|\bm{\Lambda}}$ in place of $P^\star$, let $\tilde{\bm{\imath}}_t$ be the vector of their values at $(X_{1,t},X_{2,t},Y_t)$, and let
\begin{align}
    \bm{\zeta}\triangleq\frac{1}{\sqrt{n}}\sum_{t=1}^{n}\left(\tilde{\bm{\imath}}_t-\E{\tilde{\bm{\imath}}_t\mid\bm{\Lambda}}\right). \label{eq:zeta}
\end{align}
The entries of $\E{\tilde{\bm{\imath}}_t\mid\bm{\Lambda}}$ are the two mutual informations in~\eqref{eq:Ialpha} under $P_{t|\bm{\Lambda}}$, so~\eqref{eq:Calpha} gives
\begin{align}
    \sum_{t=1}^{n}(1-\alpha,\ \alpha)\,\E{\tilde{\bm{\imath}}_t\mid\bm{\Lambda}}=\sum_{t=1}^{n}I^{(\alpha)}(P_{t|\bm{\Lambda}})\leq nC_\alpha. \label{eq:cell_mean}
\end{align}
With the densities based on $P_t$, each conditional mean would equal the corresponding mutual information plus a divergence. Even on average over the pairs of cells,~\eqref{eq:part_mean} bounds the sum of these divergences only by $O(\Delta_n)$, too large on the $\sqrt{n}$ scale. Adapting the densities to $P_{t|\bm{\Lambda}}$ gives~\eqref{eq:cell_mean} for every pair. The following lemma transfers the Gaussian approximation for $\mb{J}+\mb{N}$ to the centered sum $\bm{\zeta}$ for these new densities.

\begin{lemma} \label{lem:cell}
The vector $\bm{\zeta}$ in~\eqref{eq:zeta} and the terms $\mb{J}$ and $\mb{N}$ in~\eqref{eq:J} and~\eqref{eq:N} satisfy
\begin{align}
    \lim_{n\to\infty}\E{\left\|\bm{\zeta}-\mb{J}-\mb{N}\right\|^2}=0. \label{eq:cell}
\end{align}
\end{lemma}

\begin{IEEEproof}
For $k\in\{1,\Sigma\}$, the densities $\imath_{k,t}$ and $\tilde{\imath}_{k,t}$ differ only in their denominators. These lie in $[w_{\min},1]$, where $w_{\min}$ is the smallest entry of $\ms{W}$, and differ by $O(\|\bm{\mu}_{1,t}\|+\|\bm{\mu}_{2,t}\|)$ by~\eqref{eq:mu_block}. Since the logarithm is Lipschitz on $[w_{\min},1]$, the difference of the two densities at the transmitted symbols and the output satisfies
\begin{align}
    \chi_{k,t}\triangleq\imath_{k,t}(X_{1,t},X_{2,t},Y_t)-\tilde{\imath}_{k,t}(X_{1,t},X_{2,t},Y_t)=O\left(\|\bm{\mu}_{1,t}\|+\|\bm{\mu}_{2,t}\|\right). \label{eq:g_bound}
\end{align}
By~\eqref{eq:L} and~\eqref{eq:H},
\begin{align}
    L_{k,1}=\sum_{t=1}^{n}\left(\mb{A}_{1,t}+P_{X_{1,t}}\right)^\top\ms{H}_{k,t}P_{X_{2,t}},\qquad L_{k,1}-\E{L_{k,1}\mid\Lambda_1}=\sum_{t=1}^{n}\mb{Z}_{1,t}^\top\ms{H}_{k,t}P_{X_{2,t}}, \label{eq:L_centered}
\end{align}
and likewise for user~2. Writing $P_{X_{j,t}|\Lambda_j}=P_{X_{j,t}}+\bm{\mu}_{j,t}$ in~\eqref{eq:decomp}, subtracting $\sum_{t=1}^{n}\chi_{k,t}$, and centering given $\bm{\Lambda}$, we obtain, with $\zeta_k$ the entry of $\bm{\zeta}$ that belongs to $k$,
\begin{align}
    \sqrt{n}\left(\zeta_k-J_k-N_k\right)=\sum_{j=1}^{2}\left(L_{k,j}-\E{L_{k,j}\mid\Lambda_j}\right)+\sum_{t=1}^{n}\left(\mb{Z}_{1,t}^\top\ms{H}_{k,t}\bm{\mu}_{2,t}+\bm{\mu}_{1,t}^\top\ms{H}_{k,t}\mb{Z}_{2,t}\right)-\sum_{t=1}^{n}\left(\chi_{k,t}-\E{\chi_{k,t}\mid\bm{\Lambda}}\right). \label{eq:cell_decomp}
\end{align}
By~\eqref{eq:part_L}, the first sum in~\eqref{eq:cell_decomp} is at most two in absolute value. The second accounts for the change in the coefficients of the linear forms in~\eqref{eq:decomp}, and the third for the change in the denominators of the information densities. We claim that
\begin{align}
    \E{\left(\sum_{t=1}^{n}\left(\mb{Z}_{1,t}^\top\ms{H}_{k,t}\bm{\mu}_{2,t}+\bm{\mu}_{1,t}^\top\ms{H}_{k,t}\mb{Z}_{2,t}\right)\right)^2\,\middle|\,\bm{\Lambda}}&=O\left(\beta_n\left(\|\bm{\mu}_1^n\|^2+\|\bm{\mu}_2^n\|^2\right)\right), \label{eq:cross}\\
    \Var{\sum_{t=1}^{n}\chi_{k,t}\,\middle|\,\bm{\Lambda}}&=O\left(\beta_n^2\left(\|\bm{\mu}_1^n\|^2+\|\bm{\mu}_2^n\|^2\right)\right). \label{eq:g_var}
\end{align}
Given $\bm{\Lambda}$, the sum in~\eqref{eq:cross} is linear in $\mb{Z}_1^n$ and in $\mb{Z}_2^n$, with coefficients of size $O(\|\bm{\mu}_{2,t}\|)$ and $O(\|\bm{\mu}_{1,t}\|)$ at position $t$, so~\eqref{eq:cov} gives~\eqref{eq:cross}. For~\eqref{eq:g_var}, fix $\bm{\Lambda}$, and average $\chi_{k,t}$ over the channel output at fixed inputs. These means form a matrix $\ms{G}_t$ with entries $O(\|\bm{\mu}_{1,t}\|+\|\bm{\mu}_{2,t}\|)$, and, given the messages, the deviations of the $\chi_{k,t}$, $t\in[n]$, from these means are independent and centered, with variances $O(\|\bm{\mu}_{1,t}\|^2+\|\bm{\mu}_{2,t}\|^2)$ by~\eqref{eq:g_bound}. Expanding the sum of the conditional means about the cell marginals as in~\eqref{eq:avg_decomp} gives a constant, two linear forms, and a bilinear form. With $\ms{G}$ the block diagonal matrix with blocks $\ms{G}_t$, the bilinear form satisfies
\begin{align}
    \E{\left((\mb{Z}_1^n)^\top\ms{G}\,\mb{Z}_2^n\right)^2\,\middle|\,\bm{\Lambda}}=\mr{tr}\left(\ms{G}\ms{K}_2\ms{G}^\top\ms{K}_1\right)\leq4\beta_n^2\|\ms{G}\|_{\mr{F}}^2 \label{eq:bilinear_moment}
\end{align}
by~\eqref{eq:cov}. The linear forms are bounded as in~\eqref{eq:cross}, which proves~\eqref{eq:g_var}. By~\eqref{eq:part_mean}, the means of the right-hand sides of~\eqref{eq:cross} and~\eqref{eq:g_var} are at most of the order
\begin{align}
    \beta_n^2\Delta_n=\sqrt{n}\,(\log n)^{12}=o(n), \label{eq:cell_order}
\end{align}
and dividing~\eqref{eq:cell_decomp} by $\sqrt{n}$ yields~\eqref{eq:cell}.
\end{IEEEproof}

\subsubsection{Selection of a Pair of Cells} \label{sec:c-select}

Lemmas~\ref{lem:gauss} and~\ref{lem:cell} give the Gaussian approximation on average over the pairs of cells. We need one pair on which the approximation holds and the error probability is at most $\varepsilon+o(1)$. Restricting each codebook to its chosen cell must also cost only $o(\sqrt{n})$ in the logarithm of its size, so that the converse on this pair gives~\eqref{eq:target} for the original code.

\begin{lemma}[Selection of a pair of cells] \label{lem:select}
For all sufficiently large $n$, there is a value $\bm{\lambda}_n=(\lambda_{1,n},\lambda_{2,n})$ of $\bm{\Lambda}$ such that
\begin{align}
    \Prob{\mc{S}\mid\bm{\Lambda}=\bm{\lambda}_n}&\geq1-\varepsilon-o(1), \label{eq:sel_success}\\
    \log\frac{1}{P_{\Lambda_1}(\lambda_{1,n})}+\log\frac{1}{P_{\Lambda_2}(\lambda_{2,n})}&=o(\sqrt{n}), \label{eq:sel_size}
\end{align}
and the distribution of $\bm{\zeta}$ given $\bm{\Lambda}=\bm{\lambda}_n$ converges weakly to $\mc{N}(\mathbf{0},\ms{V}_\alpha)$ as $n\to\infty$.
\end{lemma}

\begin{IEEEproof}
In~\eqref{eq:gauss} the convergence holds for each fixed $\mb{u}$. If we select the cells separately at each $\mb{u}$, we need not obtain the same pair. We therefore integrate over $\mb{u}$ with the standard Gaussian density $\gamma$ on $\mathbb{R}^2$ and define
\begin{align}
    \omega_n&\triangleq\int_{\mathbb{R}^2}\left|\E{\exp\left\{\mathrm{i}\,\mb{u}^\top\bm{\zeta}\right\}\,\middle|\,\bm{\Lambda}}-\exp\left\{-\frac{1}{2}\mb{u}^\top\ms{V}_\alpha\mb{u}\right\}\right|\gamma(\mb{u})\,\mathrm{d}\mb{u}+\sum_{\mb{u}\in\{(1,0)^\top,(0,1)^\top\}}\left|\E{(\mb{u}^\top\mb{J})^2\,\middle|\,\bm{\Lambda}}-\mb{u}^\top\ms{V}_{\mr{J}}\mb{u}\right|\notag\\
    &\quad+\E{\left\|\bm{\zeta}-\mb{J}-\mb{N}\right\|^2\,\middle|\,\bm{\Lambda}}+\frac{1}{\sqrt{n}}\left(\log\frac{1}{P_{\Lambda_1}(\Lambda_1)}+\log\frac{1}{P_{\Lambda_2}(\Lambda_2)}\right). \label{eq:omega}
\end{align}
For the sequence of pairs we select, the two moment terms in~\eqref{eq:omega} will give a common Lipschitz bound on the conditional characteristic functions, so that a vanishing integral implies convergence at every $\mb{u}$. The last term is the loss, relative to the rectangle, in the sum of the logarithms of the codebook sizes divided by $\sqrt n$. We first show that
\begin{align}
    \lim_{n\to\infty}\E{\omega_n}=0. \label{eq:omega_mean}
\end{align}
For every $\mb{u}\in\mathbb{R}^2$, the inequality $|\exp\{\mathrm{i}a\}-\exp\{\mathrm{i}b\}|\leq|a-b|$ for $a,b\in\mathbb{R}$ and the Cauchy--Schwarz inequality give
\begin{align}
    \left|\E{\exp\left\{\mathrm{i}\,\mb{u}^\top\bm{\zeta}\right\}\,\middle|\,\bm{\Lambda}}-\E{\exp\left\{\mathrm{i}\,\mb{u}^\top(\mb{J}+\mb{N})\right\}\,\middle|\,\bm{\Lambda}}\right|\leq\|\mb{u}\|\sqrt{\E{\left\|\bm{\zeta}-\mb{J}-\mb{N}\right\|^2\,\middle|\,\bm{\Lambda}}}, \label{eq:cf_zeta}
\end{align}
and, with the triangle inequality and Jensen's inequality,
\begin{align}
    \E{\left|\E{\exp\left\{\mathrm{i}\,\mb{u}^\top\bm{\zeta}\right\}\,\middle|\,\bm{\Lambda}}-\exp\left\{-\frac{1}{2}\mb{u}^\top\ms{V}_\alpha\mb{u}\right\}\right|}&\leq\E{\left|\E{\exp\left\{\mathrm{i}\,\mb{u}^\top(\mb{J}+\mb{N})\right\}\,\middle|\,\bm{\Lambda}}-\exp\left\{-\frac{1}{2}\mb{u}^\top\ms{V}_\alpha\mb{u}\right\}\right|}\notag\\*
    &\quad+\|\mb{u}\|\sqrt{\E{\left\|\bm{\zeta}-\mb{J}-\mb{N}\right\|^2}}, \label{eq:cf_zeta_mean}
\end{align}
whose right-hand side tends to zero by~\eqref{eq:gauss} and~\eqref{eq:cell}. Characteristic functions are bounded by one, so the absolute difference in the first term of~\eqref{eq:omega} is at most two, and Tonelli's theorem and dominated convergence give vanishing mean for this term. By~\eqref{eq:gauss_var} and~\eqref{eq:cell}, the means of the two moment terms also vanish. The last term has mean $\frac{1}{\sqrt{n}}(H(\Lambda_1)+H(\Lambda_2))$, so~\eqref{eq:part_entropy} completes the proof of~\eqref{eq:omega_mean}.

Let $n$ be large enough that $\E{\omega_n}<1$. By Markov's inequality,
\begin{align}
    \Prob{\omega_n\leq\sqrt{\E{\omega_n}}}\geq1-\sqrt{\E{\omega_n}}. \label{eq:omega_markov}
\end{align}
As $\omega_n$ is a function of $\bm{\Lambda}$,~\eqref{eq:rect_success} and~\eqref{eq:omega_markov} give
\begin{align}
    \E{1-\Prob{\mc{S}\mid\bm{\Lambda}}\,\middle|\,\omega_n\leq\sqrt{\E{\omega_n}}}=\frac{\Prob{\mc{S}^{\mr{c}}\cap\left\{\omega_n\leq\sqrt{\E{\omega_n}}\right\}}}{\Prob{\omega_n\leq\sqrt{\E{\omega_n}}}}\leq\frac{\varepsilon}{1-\sqrt{\E{\omega_n}}}. \label{eq:err_mean}
\end{align}
Thus, among the pairs with $\omega_n\leq\sqrt{\E{\omega_n}}$, there is a pair $\bm{\lambda}_n$ for which
\begin{align}
    \Prob{\mc{S}\mid\bm{\Lambda}=\bm{\lambda}_n}\geq1-\frac{\varepsilon}{1-\sqrt{\E{\omega_n}}}, \label{eq:sel_bound}
\end{align}
which gives~\eqref{eq:sel_success} by~\eqref{eq:omega_mean}. At $\bm{\Lambda}=\bm{\lambda}_n$, each nonnegative term in~\eqref{eq:omega} is at most $\sqrt{\E{\omega_n}}$. The last term gives~\eqref{eq:sel_size}.

For the weak convergence, let
\begin{align}
    \varphi_n(\mb{u})\triangleq\left|\E{\exp\left\{\mathrm{i}\,\mb{u}^\top\bm{\zeta}\right\}\,\middle|\,\bm{\Lambda}=\bm{\lambda}_n}-\exp\left\{-\frac{1}{2}\mb{u}^\top\ms{V}_\alpha\mb{u}\right\}\right|,\quad\mb{u}\in\mathbb{R}^2. \label{eq:phi_n}
\end{align}
By L\'evy's continuity theorem, it suffices to show that $\varphi_n(\mb{u})\to0$ for every $\mb{u}\in\mathbb{R}^2$. At $\bm{\lambda}_n$, the first term in~\eqref{eq:omega} is the integral of $\varphi_n$ with respect to $\gamma(\mb{u})\,\mathrm{d}\mb{u}$, so
\begin{align}
    \int_{\mathbb{R}^2}\varphi_n(\mb{u})\gamma(\mb{u})\,\mathrm{d}\mb{u}\leq\sqrt{\E{\omega_n}}. \label{eq:phi_int}
\end{align}
To turn this integral bound into a bound at every $\mb{u}$, we show that $\varphi_n$ is Lipschitz with a bounded constant. At $\bm{\lambda}_n$, the second and the third terms in~\eqref{eq:omega} are at most $\sqrt{\E{\omega_n}}$, and $\E{\|\mb{N}\|^2\mid W_1,W_2}=O(1)$, as the $n$ bounded summands of $\sqrt{n}\,\mb{N}$ are independent and centered given the messages. As $\bm{\zeta}=\mb{J}+\mb{N}+(\bm{\zeta}-\mb{J}-\mb{N})$, we get
\begin{align}
    \E{\|\bm{\zeta}\|^2\,\middle|\,\bm{\Lambda}=\bm{\lambda}_n}\leq3\left(\mr{tr}(\ms{V}_{\mr{J}})+\sqrt{\E{\omega_n}}\right)+3\,\E{\|\mb{N}\|^2\,\middle|\,\bm{\Lambda}=\bm{\lambda}_n}+3\sqrt{\E{\omega_n}}=O(1). \label{eq:zeta_second}
\end{align}
Applying $|\exp\{\mathrm{i}a\}-\exp\{\mathrm{i}b\}|\leq|a-b|$ and the Cauchy--Schwarz inequality as for~\eqref{eq:cf_zeta}, to $\bm{\zeta}$ given $\bm{\Lambda}=\bm{\lambda}_n$ and to $(G_1,G_\Sigma)^\top\sim\mc{N}(\mathbf{0},\ms{V}_\alpha)$, we get, for all $\mb{u},\mb{u}'\in\mathbb{R}^2$,
\begin{align}
    \left|\varphi_n(\mb{u})-\varphi_n(\mb{u}')\right|\leq\left(\sqrt{\E{\|\bm{\zeta}\|^2\,\middle|\,\bm{\Lambda}=\bm{\lambda}_n}}+\sqrt{\mr{tr}(\ms{V}_\alpha)}\right)\|\mb{u}-\mb{u}'\|\leq c_{10}\|\mb{u}-\mb{u}'\|, \label{eq:phi_lip}
\end{align}
where, by~\eqref{eq:zeta_second}, the constant $c_{10}$ does not depend on $n$.
Fix $\mb{u}\in\mathbb{R}^2$ and $r>0$, and let $\mc{U}$ be the disk of radius $r$ centered at $\mb{u}$. By~\eqref{eq:phi_lip}, $\varphi_n\geq\varphi_n(\mb{u})-c_{10}r$ on $\mc{U}$, and~\eqref{eq:phi_int} gives
\begin{align}
    \left(\varphi_n(\mb{u})-c_{10}r\right)\int_{\mc{U}}\gamma(\mb{u}')\,\mathrm{d}\mb{u}'\leq\sqrt{\E{\omega_n}}. \label{eq:phi_disk}
\end{align}
The integral in~\eqref{eq:phi_disk} is positive and does not depend on $n$. Hence, by~\eqref{eq:omega_mean}, $\limsup_{n\to\infty}\varphi_n(\mb{u})\leq c_{10}r$, and since $r>0$ is arbitrary, $\varphi_n(\mb{u})\to0$, and the weak convergence follows.
\end{IEEEproof}

\subsubsection{Completion of the Proof} \label{sec:c-end}

Given $\bm{\Lambda}=\bm{\lambda}_n$, the messages $W_1$ and $W_2$ are independent and uniformly distributed on the two cells that $\lambda_{1,n}$ and $\lambda_{2,n}$ indicate. As $W_j$ is uniformly distributed on $\mc{M}_j$, the number of messages in the cell of user~$j$ is
\begin{align}
    \tilde{M}_j\triangleq P_{\Lambda_j}(\lambda_{j,n})|\mc{M}_j|,\quad j\in\{1,2\}. \label{eq:Mcell}
\end{align}
We relabel the messages of each cell as $1,\dots,\tilde{M}_j$, restrict the encoders to the two cells, and keep, for each message pair $(m_1,m_2)$ of the two cells, the decoding set $\{y^n\colon g(y^n)=(m_1,m_2)\}$. The result is a code with the codebook sizes $\tilde{M}_1$ and $\tilde{M}_2$, the probability of correct decoding $\Prob{\mc{S}\mid\bm{\Lambda}=\bm{\lambda}_n}$, and disjoint decoding sets that need not cover $\mc{Y}^n$, since $g$ can output a pair outside the two cells.

In~\cite[Lem.~4]{han1998}, Han gives a nonasymptotic information-spectrum converse for the MAC, which extends the point-to-point Verd\'u--Han converse~\cite{verdu1994general}. We use the following version with arbitrary auxiliary output distributions and only the user-1 and sum-rate constraints.

\begin{lemma}[Two-active-constraint Verd\'u--Han converse for the MAC~{\cite[Lem.~7]{tan2026corner}}] \label{lem:han}
Let $W_1$ and $W_2$ be independent and uniformly distributed on $[M_1]$ and $[M_2]$, let $X_j^n=f_j(W_j)$ for $j\in\{1,2\}$, let $Y^n$ be the output of $\ms{W}^n$ with these inputs, and let $\mc{E}\triangleq\{Y^n\in\mc{D}_{W_1,W_2}\}$, where the sets $\mc{D}_{m_1,m_2}\subseteq\mc{Y}^n$ are disjoint. For an arbitrary conditional distribution $Q_{Y^n|X_2^n}$ and an arbitrary distribution $Q_{Y^n}$, let
\begin{align}
    \imath_1^n\triangleq\log\frac{\ms{W}^n(Y^n|X_1^n,X_2^n)}{Q_{Y^n|X_2^n}(Y^n|X_2^n)},\qquad\imath_\Sigma^n\triangleq\log\frac{\ms{W}^n(Y^n|X_1^n,X_2^n)}{Q_{Y^n}(Y^n)}. \label{eq:han_dens}
\end{align}
Then, for every $\kappa>0$,
\begin{align}
    \Prob{\mc{E}}\leq\Prob{\left\{\imath_1^n>\log M_1-\kappa\right\}\cap\left\{\imath_\Sigma^n>\log(M_1M_2)-\kappa\right\}}+2\exp\{-\kappa\}. \label{eq:han}
\end{align}
\end{lemma}

\iffalse
\begin{IEEEproof}
Let $\mc{A}_1\triangleq\{\imath_1^n\leq\log M_1-\kappa\}$. By~\eqref{eq:han_dens}, on $\mc{A}_1$,
\begin{align}
    \ms{W}^n(Y^n|X_1^n,X_2^n)\leq M_1\exp\{-\kappa\}\,Q_{Y^n|X_2^n}(Y^n|X_2^n), \label{eq:han_A1}
\end{align}
so
\begin{align}
    \Prob{\mc{E}\cap\mc{A}_1}\leq\frac{\exp\{-\kappa\}}{M_2}\sum_{m_2=1}^{M_2}\sum_{m_1=1}^{M_1}Q_{Y^n|X_2^n}\left(\mc{D}_{m_1,m_2}\,\middle|\,f_2(m_2)\right)\leq\exp\{-\kappa\}, \label{eq:han_1}
\end{align}
because the sets $\mc{D}_{m_1,m_2}$ with a fixed $m_2$ are disjoint. With $\mc{A}_\Sigma\triangleq\{\imath_\Sigma^n\leq\log(M_1M_2)-\kappa\}$, the same argument over all message pairs gives $\Prob{\mc{E}\cap\mc{A}_\Sigma}\leq\exp\{-\kappa\}$. Since $\mc{E}\subseteq(\mc{A}_1^{\mr{c}}\cap\mc{A}_\Sigma^{\mr{c}})\cup(\mc{E}\cap\mc{A}_1)\cup(\mc{E}\cap\mc{A}_\Sigma)$, the union bound gives~\eqref{eq:han}.
\end{IEEEproof}\fi

We apply \lemref{lem:han} with the codebook sizes $\tilde{M}_j$ and $\kappa=\log n$. For $Q_{Y^n|X_2^n}$ and $Q_{Y^n}$, we take the products over $t$ of the denominators of $\tilde{\imath}_{1,t}$ and $\tilde{\imath}_{\Sigma,t}$ at $\bm{\Lambda}=\bm{\lambda}_n$, respectively. The two information densities in~\eqref{eq:han_dens} are then the entries of $\sum_{t=1}^n\tilde{\bm{\imath}}_t$. By~\eqref{eq:zeta} and~\eqref{eq:han},
\begin{align}
    \Prob{\mc{S}\mid\bm{\Lambda}=\bm{\lambda}_n}\leq\Prob{\bm{\zeta}\geq\mb{b}_n\mid\bm{\Lambda}=\bm{\lambda}_n}+\frac{2}{n}, \label{eq:vh}
\end{align}
where vectors are compared entrywise and
\begin{align}
    \mb{b}_n\triangleq\frac{1}{\sqrt{n}}\left(\begin{bmatrix}\log\tilde{M}_1-\log n\\\log(\tilde{M}_1\tilde{M}_2)-\log n\end{bmatrix}-\sum_{t=1}^{n}\E{\tilde{\bm{\imath}}_t\,\middle|\,\bm{\Lambda}=\bm{\lambda}_n}\right). \label{eq:thresholds}
\end{align}
Weighting the entries of $\mb{b}_n$ by $1-\alpha$ and $\alpha$, we get from~\eqref{eq:cell_mean} and~\eqref{eq:thresholds}, and then from~\eqref{eq:size_loss},~\eqref{eq:sel_size}, and~\eqref{eq:Mcell},
\begin{align}
    (1-\alpha,\ \alpha)\,\mb{b}_n\geq\frac{\log\tilde{M}_1+\alpha\log\tilde{M}_2-nC_\alpha-\log n}{\sqrt{n}}\geq\frac{\log M_{1,n}+\alpha\log M_{2,n}-nC_\alpha}{\sqrt{n}}-o(1). \label{eq:weighted_b}
\end{align}

By~\eqref{eq:lower}, the right-hand side of~\eqref{eq:weighted_b} is bounded below. Each entry of $\mb{b}_n$ is bounded above, since otherwise, along a subsequence, the right-hand side of~\eqref{eq:vh} would tend to zero by the weak convergence in \lemref{lem:select}, contradicting~\eqref{eq:sel_success}. As $1-\alpha$ and $\alpha$ are positive, the entries of $\mb{b}_n$ are also bounded below, so both sides of~\eqref{eq:weighted_b} are bounded.

Choose a subsequence along which the right-hand side of~\eqref{eq:weighted_b} tends to the limit superior in~\eqref{eq:target} and $\mb{b}_n$ converges to some $\mb{b}=(b_1,b_\Sigma)^\top$. For every $\delta>0$, $\mb{b}_n\geq\mb{b}-\delta(1,1)^\top$ for all large $n$ in the subsequence. The portmanteau theorem~\cite[Th.~D.10]{dembo2010}, applied to the closed set $\{\mb{x}\in\mathbb{R}^2\colon\mb{x}\geq\mb{b}-\delta(1,1)^\top\}$ and combined with \lemref{lem:select},~\eqref{eq:sel_success}, and~\eqref{eq:vh}, gives
\begin{align}
    \Prob{\{G_1\geq b_1-\delta\}\cap\{G_\Sigma\geq b_\Sigma-\delta\}}\geq\limsup_{n\to\infty}\Prob{\bm{\zeta}\geq\mb{b}-\delta(1,1)^\top\,\middle|\,\bm{\Lambda}=\bm{\lambda}_n}\geq1-\varepsilon, \label{eq:limit_feasible}
\end{align}
where the limit superior is along the subsequence. Letting $\delta\to0$ in~\eqref{eq:limit_feasible} shows that $\mb{b}$ satisfies~\eqref{eq:feasible}. By~\eqref{eq:B} and~\eqref{eq:weighted_b}, the limit superior in~\eqref{eq:target} is at most $(1-\alpha)b_1+\alpha b_\Sigma\leq B_\alpha(\varepsilon)$, which proves~\eqref{eq:target} and \thmref{thm:converse} for $\alpha\in(0,1)$.

\subsection{Part D: The Sum-Rate Case \texorpdfstring{$\alpha=1$}{alpha = 1}} \label{sec:partD}

For $\alpha=1$, the proof of Parts~A to~C applies through~\eqref{eq:weighted_b}. Indeed, in the proof of \lemref{lem:divergence} and in~\eqref{eq:cell_mean} and~\eqref{eq:weighted_b}, we need only $1-\alpha\geq0$ and $\alpha>0$.

Write $\mb{b}_n=(b_{n,1},b_{n,\Sigma})^\top$. Since the weight of $b_{n,1}$ vanishes,~\eqref{eq:weighted_b} no longer bounds it from below. Only $b_{n,\Sigma}$ enters the objective, so we drop the user-1 constraint in~\eqref{eq:vh} and obtain
\begin{align}
    \Prob{\mc{S}\mid\bm{\Lambda}=\bm{\lambda}_n}\leq\Prob{\zeta_\Sigma\geq b_{n,\Sigma}\mid\bm{\Lambda}=\bm{\lambda}_n}+\frac{2}{n}. \label{eq:vh_sum}
\end{align}
Along a subsequence attaining the limit superior in~\eqref{eq:target}, the bounds~\eqref{eq:weighted_b} and~\eqref{eq:vh_sum} keep $b_{n,\Sigma}$ bounded. Passing to a further subsequence on which it converges to $b_\Sigma$ and arguing as in~\eqref{eq:limit_feasible}, we get
\begin{align}
    \Prob{G_\Sigma\geq b_\Sigma}\geq1-\varepsilon. \label{eq:limit_sum}
\end{align}
Since $G_\Sigma$ has the variance $\Var{\imath_\Sigma(X_1,X_2,Y)}$ by~\eqref{eq:V} and~\eqref{eq:optimality},~\eqref{eq:limit_sum} holds only if
\begin{align}
    b_\Sigma\leq-\sqrt{\Var{\imath_\Sigma(X_1,X_2,Y)}}\,Q^{-1}(\varepsilon)=B_1(\varepsilon), \label{eq:b_sum}
\end{align}
where the equality is~\eqref{eq:B1}. By~\eqref{eq:weighted_b} and~\eqref{eq:b_sum}, the limit superior in~\eqref{eq:target} is at most $b_\Sigma\leq B_1(\varepsilon)$, which proves~\eqref{eq:target} for $\alpha=1$ and completes the proof of \thmref{thm:converse}.

%\section{Dependent Symbols Can Improve the Second-Order Term} \label{sec:dependent}
\section{Dependence Between Input Symbols Across Channel Uses Can Improve the Second-Order Term} \label{sec:dependent}

The conclusion of \thmref{thm:converse} can fail when both conditions~\eqref{eq:rank} and~\eqref{eq:twouse} are violated.
%Without conditions~\eqref{eq:rank} and~\eqref{eq:twouse}, the conclusion of \thmref{thm:converse} can fail. 
For a family of binary-input DM-MACs that satisfy the other conditions of \thmref{thm:converse} for $\alpha=1$, codes whose symbols are dependent within pairs of channel uses achieve, at every $\varepsilon<\frac{1}{2}$, a larger coefficient of $\sqrt{n}$ than $B_1(\varepsilon)$. Let $\mc{X}_1=\mc{X}_2=\mc{Y}=\{0,1\}$, fix $q\in(0,\frac{1}{2})$, and let
\begin{align}
    \ms{W}=\
    \begin{array}{@{}r@{\ \ }c@{}}
        & \begin{array}{@{}w{c}{1.15cm}w{c}{1.15cm}@{}}y=0&y=1\end{array}\\[3pt]
        \begin{array}{@{}r@{}}(0,0)\rule[-1.4ex]{0pt}{4ex}\\(0,1)\rule[-1.4ex]{0pt}{4ex}\\(1,0)\rule[-1.4ex]{0pt}{4ex}\\(1,1)\rule[-1.4ex]{0pt}{4ex}\end{array}
        & \left[\begin{array}{@{}w{c}{1.15cm}w{c}{1.15cm}@{}}1-q\rule[-1.4ex]{0pt}{4ex}&q\\\frac{1}{2}\rule[-1.4ex]{0pt}{4ex}&\frac{1}{2}\\\frac{1}{2}\rule[-1.4ex]{0pt}{4ex}&\frac{1}{2}\\q\rule[-1.4ex]{0pt}{4ex}&1-q\end{array}\right]
    \end{array}. \label{eq:dep_channel}
\end{align}
If the two inputs agree, the output is their common value passed through a binary symmetric channel with crossover probability $q$; otherwise, the output is uniformly distributed.

\begin{proposition} \label{prop:dependent}
Let $\alpha=1$ and $q\in(0,\frac{1}{2})$. For the DM-MAC~\eqref{eq:dep_channel}, the maximum in~\eqref{eq:Calpha} equals $\frac{1}{2}(\log2-h(q))$ and is attained only by the uniform distributions on $\{0,1\}$. Moreover, $\ms{W}>0$ and~\eqref{eq:gap} hold, but neither~\eqref{eq:rank} nor~\eqref{eq:twouse} does. With $(X_1,X_2,Y)\sim P^\star\ms{W}$, for every $\varepsilon\in(0,\frac{1}{2})$,
\begin{align}
    \liminf_{n\to\infty}\frac{C_1^*(n,\varepsilon)-nC_1}{\sqrt{n}}\geq-\sqrt{\E{\Var{\imath_\Sigma(X_1,X_2,Y)\mid X_1,X_2}}}\,Q^{-1}(\varepsilon)>B_1(\varepsilon). \label{eq:dep_main}
\end{align}
\end{proposition}

By~\eqref{eq:B1}, $B_1(\varepsilon)=-\sqrt{\Var{\imath_\Sigma(X_1,X_2,Y)}}\,Q^{-1}(\varepsilon)$. In~\eqref{eq:dep_main}, the variance is smaller by $\Var{\E{\imath_\Sigma(X_1,X_2,Y)\mid X_1,X_2}}>0$, the sum-rate entry of $\ms{V}_{\mr{J}}$ in~\eqref{eq:VJ_cov}. In the limiting case of the codes in the proof, user~2 repeats each of its symbols at the next channel use, and user~1 follows each of its symbols by its complement. The inputs then agree at exactly one use of every pair, and the sum over the channel uses of the conditional mean $\E{\imath_\Sigma(X_1,X_2,Y)\mid X_1,X_2}$, which depends only on whether the inputs agree, does not fluctuate. A similar reduction in the variance of the codeword inner product accounts for the gain from varying the power split in the relative interior of the sum-rate face of the Gaussian MAC~\cite{tan2026face}.

\begin{IEEEproof}
\emph{Capacity:} Let $(X_1,X_2,Y)\sim P_1P_2\ms{W}$, write $\pi_j\triangleq P_j(1)$ for $j\in\{1,2\}$, let $P_{\mr{u}}$ be uniform on $\{0,1\}$, and let
\begin{align}
    d_q\triangleq\log2-h(q). \label{eq:dep_T}
\end{align}
By~\eqref{eq:dep_channel}, $H(Y|X_1,X_2)=h(q)\Prob{X_1=X_2}+(\log2)\Prob{X_1\neq X_2}$, so that
\begin{align}
    I(X_1,X_2;Y)=d_q\,\Prob{X_1=X_2}-D(P_Y\|P_{\mr{u}}). \label{eq:dep_I}
\end{align}
Here, $2\Prob{X_1=X_2}-1=(\pi_1+\pi_2-1)^2-(\pi_1-\pi_2)^2$, and $P_Y(1)-\frac{1}{2}=\frac{1-2q}{2}(\pi_1+\pi_2-1)$, so Pinsker's inequality~\cite[Th.~7.10]{polyanskiy2025} bounds the divergence in~\eqref{eq:dep_I} from below by $\frac{1}{2}(1-2q)^2(\pi_1+\pi_2-1)^2$. Inserting these into~\eqref{eq:dep_I} gives
\begin{align}
    I(X_1,X_2;Y)\leq\frac{d_q}{2}-\frac{(1-2q)^2-d_q}{2}\left(\pi_1+\pi_2-1\right)^2-\frac{d_q}{2}\left(\pi_1-\pi_2\right)^2. \label{eq:dep_cap}
\end{align}
Both coefficients of the squares are positive: $d_q>0$ since $q\neq\frac{1}{2}$, and $\log x<x-1$ for $x\neq1$, with $x=2q$ and $x=2(1-q)$, gives $d_q=q\log(2q)+(1-q)\log(2(1-q))<(1-2q)^2$. Thus, $I(X_1,X_2;Y)\leq\frac{d_q}{2}$, with equality if and only if $\pi_1=\pi_2=\frac{1}{2}$.

\emph{Conditions:} Every entry of~\eqref{eq:dep_channel} is positive. For each $y$, the matrix $\ms{W}_y\in\mathbb{R}^{2\times2}$ with the entries $\ms{W}(y|x_1,x_2)$ in row $x_1$ and column $x_2$ satisfies $\det\ms{W}_y=-\frac{1}{4}(1-2q)^2\neq0$. Under $P^\star$, $P_{X_1X_2|Y=y}$ is proportional to $\ms{W}_y$, so $X_1$ and $X_2$ are dependent given $Y$, and~\eqref{eq:gap} holds. The matrix in~\eqref{eq:rank} has only $|\mc{Y}|=2$ columns, and its rank is at most $2<|\mc{X}_1|+|\mc{X}_2|-1$.

\emph{Second inequality in~\eqref{eq:dep_main}:} As $P_Y^\star$ is uniform, $\imath_\Sigma(x_1,x_2,y)=\log(2\ms{W}(y|x_1,x_2))$, and~\eqref{eq:dep_channel} gives
\begin{align}
    \E{\imath_\Sigma(X_1,X_2,Y)\mid X_1,X_2}=d_q\1{X_1=X_2}. \label{eq:dep_cmean}
\end{align}
Hence, $\Var{\E{\imath_\Sigma(X_1,X_2,Y)\mid X_1,X_2}}=\frac{1}{4}d_q^2>0$, and, with $Q^{-1}(\varepsilon)>0$ for $\varepsilon<\frac{1}{2}$,~\eqref{eq:B1} and the law of total variance give the second inequality in~\eqref{eq:dep_main}.

\emph{Codes with dependent symbols:} For $\rho\in[0,1)$, we group the channel uses into consecutive pairs and let the inputs $(X_j,X_j')$ of user~$j$ at the two uses of a pair have the distribution
\begin{align}
    P_{X_1X_1'}=\frac{1}{4}\begin{bmatrix}1-\rho&1+\rho\\1+\rho&1-\rho\end{bmatrix},\qquad P_{X_2X_2'}=\frac{1}{4}\begin{bmatrix}1+\rho&1-\rho\\1-\rho&1+\rho\end{bmatrix}, \label{eq:dep_pairs}
\end{align}
with rows indexed by $x_j$ and columns indexed by $x_j'$. All marginals are uniform, and the correlations of the two users are
\begin{align}
    \E{(-1)^{X_1+X_1'}}=-\rho,\qquad\E{(-1)^{X_2+X_2'}}=\rho. \label{eq:dep_corr}
\end{align}
By~\eqref{eq:dep_channel}, $\ms{W}(y|x_1,x_2)-\frac{1}{2}$ is proportional to $(-1)^y\left((-1)^{x_1}+(-1)^{x_2}\right)$. Hence, these correlations enter the distribution of the outputs $(Y,Y')$ of a pair only through their sum, which is zero, so $(Y,Y')$ is uniformly distributed on $\{0,1\}^2$. For $\rho\in(0,1)$, the distributions~\eqref{eq:dep_pairs} are not product distributions, so~\eqref{eq:twouse} fails.

We regard a pair of channel uses as one use of the paired DM-MAC with input alphabets $\mc{X}_1^2$ and $\mc{X}_2^2$, output alphabet $\mc{Y}^2$, and transition probabilities $\ms{W}(y|x_1,x_2)\ms{W}(y'|x_1',x_2')$. Grouping channel uses in pairs doubles all rates per use of the paired channel, so its capacity region is $2\mc{C}$. Under~\eqref{eq:dep_pairs}, since $(Y,Y')$ is uniform, the sum-rate information density of the paired channel is $\imath_\Sigma(x_1,x_2,y)+\imath_\Sigma(x_1',x_2',y')$, with the mean $2C_1$. By~\eqref{eq:dep_cmean}, the law of total variance, and the independence of $Y$ and $Y'$ given the inputs,
\begin{align}
    \Var{\imath_\Sigma(X_1,X_2,Y)+\imath_\Sigma(X_1',X_2',Y')}&=2\Var{\imath_\Sigma(X_1,X_2,Y)}+\frac{d_q^2}{2}\,\E{(-1)^{X_1+X_1'}}\E{(-1)^{X_2+X_2'}} \label{eq:dep_pairvar1}\\
    &=2\,\E{\Var{\imath_\Sigma(X_1,X_2,Y)\mid X_1,X_2}}+\frac{1-\rho^2}{2}d_q^2. \label{eq:dep_pairvar}
\end{align}
The correlations in~\eqref{eq:dep_corr} cancel in the output distribution, but for $\rho>0$ their product in~\eqref{eq:dep_pairvar1} reduces the variance. For $\rho<1$, both input distributions in~\eqref{eq:dep_pairs} have full support. Given $(y,y')$, the posterior probability matrix of the two input pairs has the same rank as $\ms{W}_y\otimes\ms{W}_{y'}$, namely four. Thus, as in~\eqref{eq:gap}, there is a rate pair with sum $2C_1$ at which both individual rate constraints are inactive. By~\eqref{eq:dep_cmean} and the uniform marginals, the conditional mean of the paired sum-rate density given either user's input pair is $2C_1$. Hence, neither subtraction in~\eqref{eq:V} affects the variance in~\eqref{eq:dep_pairvar}. Applying the constant composition inner bound in~\cite[eq.~(21)]{scarlett2015cc} to $\frac{n}{2}$ uses of the paired channel, we obtain, for every fixed $\rho\in[0,1)$ and even $n$,
\begin{align}
    \log(M_1M_2)\geq nC_1-\sqrt{n\left(\E{\Var{\imath_\Sigma(X_1,X_2,Y)\mid X_1,X_2}}+\frac{1-\rho^2}{4}d_q^2\right)}\,Q^{-1}(\varepsilon)+o(\sqrt{n}). \label{eq:dep_pairs_code}
\end{align}
Fixing the type of the pairs also fixes the type of the individual symbols. For odd $n$, we leave one channel use idle, which does not affect the second-order term. Subtracting $nC_1$ from both sides of~\eqref{eq:dep_pairs_code} and normalizing by $\sqrt{n}$, we first take the limit inferior as $n\to\infty$ with $\rho$ fixed and then let $\rho\to1^-$. This establishes the first inequality in~\eqref{eq:dep_main}.
\end{IEEEproof}

\section{Generalized Adder Channels} \label{sec:adder}

In~\eqref{eq:dep_channel}, the output depends on the inputs only through their sum, and the output distribution given sum one is the average of the other two. We now consider binary-input channels for which the three output distributions given the sum are linearly independent. If the maximizing product distribution is unique and has full support, we recover~\eqref{eq:expansion} even when~\eqref{eq:rank} fails or some transition probabilities are zero.

\subsection{Definition and Result} \label{sec:adder-result}

Let $\mc{X}_1=\mc{X}_2=\{0,1\}$, let $\mc{Y}$ be a finite set, and let $\tilde{\ms{W}}$ be a channel from $\{0,1,2\}$ to $\mc{Y}$, that is, a $3\times|\mc{Y}|$ stochastic matrix. We call the DM-MAC
\begin{align}
    \ms{W}(y|x_1,x_2)=\tilde{\ms{W}}(y|x_1+x_2) \label{eq:gadder}
\end{align}
a \emph{generalized adder channel} if
\begin{align}
    \rank\tilde{\ms{W}}=3, \label{eq:gadder_rank}
\end{align}
that is, if the three conditional output distributions given the sum are linearly independent. Two examples are the binary erasure adder channel, which outputs $X_1+X_2$ with probability $1-\delta$ and an erasure symbol $?$ with probability $\delta\in[0,1)$, and the binary adder channel with binary noise, $Y=X_1+X_2+E$, where $E\in\{0,1\}$ is independent of the inputs and $\pi_E\triangleq\Prob{E=1}\in(0,1)$. For $\delta=0$, the former is the binary adder channel $Y=X_1+X_2$~\cite[Ex.~15.3.3]{coverthomas}. Their channels from the sum to the output are, respectively,
\begin{align}
    \tilde{\ms{W}}=\
    \begin{array}{@{}r@{\ \ }c@{}}
        & \begin{array}{@{}w{c}{0.9cm}w{c}{0.9cm}w{c}{0.9cm}w{c}{0.7cm}@{}}y=0&y=1&y=2&y=\,?\end{array}\\[3pt]
        \begin{array}{@{}r@{}}0\rule[-1.4ex]{0pt}{4ex}\\1\rule[-1.4ex]{0pt}{4ex}\\2\rule[-1.4ex]{0pt}{4ex}\end{array}
        & \left[\begin{array}{@{}w{c}{0.9cm}w{c}{0.9cm}w{c}{0.9cm}w{c}{0.7cm}@{}}1-\delta\rule[-1.4ex]{0pt}{4ex}&0&0&\delta\\0\rule[-1.4ex]{0pt}{4ex}&1-\delta&0&\delta\\0\rule[-1.4ex]{0pt}{4ex}&0&1-\delta&\delta\end{array}\right]
    \end{array},\qquad
    \tilde{\ms{W}}=\
    \begin{array}{@{}r@{\ \ }c@{}}
        & \begin{array}{@{}w{c}{1.2cm}w{c}{1.2cm}w{c}{1.2cm}w{c}{0.7cm}@{}}y=0&y=1&y=2&y=3\end{array}\\[3pt]
        \begin{array}{@{}r@{}}0\rule[-1.4ex]{0pt}{4ex}\\1\rule[-1.4ex]{0pt}{4ex}\\2\rule[-1.4ex]{0pt}{4ex}\end{array}
        & \left[\begin{array}{@{}w{c}{1.2cm}w{c}{1.2cm}w{c}{1.2cm}w{c}{0.7cm}@{}}1-\pi_E\rule[-1.4ex]{0pt}{4ex}&\pi_E&0&0\\0\rule[-1.4ex]{0pt}{4ex}&1-\pi_E&\pi_E&0\\0\rule[-1.4ex]{0pt}{4ex}&0&1-\pi_E&\pi_E\end{array}\right]
    \end{array}. \label{eq:adder_examples}
\end{align}
In both matrices, the first three columns are linearly independent, so~\eqref{eq:gadder_rank} holds. The following theorem gives the second-order term for generalized adder channels.

\begin{theorem}[Generalized adder channels] \label{thm:adder}
Fix $\alpha\in(0,1]$. Consider a generalized adder channel for which the maximum in~\eqref{eq:Calpha} is attained by a unique product distribution $P^\star$, and suppose that $P^\star$ has full support. Then, for every $\varepsilon\in(0,1)$,
\begin{align}
    C_\alpha^*(n,\varepsilon)=nC_\alpha+\sqrt{n}\,B_\alpha(\varepsilon)+o(\sqrt{n}). \label{eq:adder_expansion}
\end{align}
\end{theorem}
\begin{IEEEproof}
See \secref{sec:adder-proof}.
\end{IEEEproof}

When $P_1^\star=P_2^\star$, the two matrices in~\eqref{eq:rank} coincide, so~\eqref{eq:rank} fails. For $\alpha=1$, the maximizing marginals coincide by symmetry and uniqueness. In contrast,~\eqref{eq:gadder_rank} cannot be dropped, as Proposition~\ref{prop:dependent} shows.

The following proposition shows that both examples satisfy the assumptions of \thmref{thm:adder} for every $\alpha\in(0,1]$.

\begin{proposition} \label{prop:adder}
For the binary erasure adder channel, the binary adder channel with binary noise, and every $\alpha\in(0,1]$, the maximum in~\eqref{eq:Calpha} is attained by a unique product distribution, which has full support and, for the binary erasure adder channel, is uniform. By \thmref{thm:adder},~\eqref{eq:adder_expansion} holds for both channels, every $\alpha\in(0,1]$, and every $\varepsilon\in(0,1)$.
\end{proposition}

\begin{IEEEproof}
Let $(X_1,X_2,Y)\sim P_1P_2\ms{W}$, let $\pi_j=P_j(1)$ for $j\in\{1,2\}$ as in the proof of Proposition~\ref{prop:dependent}, and set $E\equiv0$ for the binary erasure adder channel, whose erasures are independent of the inputs. With $I^{(\alpha)}$ as in~\eqref{eq:Ialpha}, writing the two mutual informations as differences of entropies gives
\begin{align}
    I^{(\alpha)}(P_1P_2)=c\left((1-\alpha)H(X_1+E)+\alpha H(X_1+X_2+E)\right)-H(E), \label{eq:adder_I}
\end{align}
with $c=1-\delta$ for the binary erasure adder channel and $c=1$ for the binary adder channel with binary noise. By the Shepp--Olkin theorem~\cite[Th.~1.2]{hillion2017}, \eqref{eq:adder_I} is concave in $(\pi_1,\pi_2)$.

Replacing a constant $X_j$ by an independent uniform bit strictly increases $H(X_1+X_2+E)$, since the new distribution is an equal mixture of two distinct translates of the original one. Similarly, $H(X_1+E)$ increases if $j=1$ and is unchanged if $j=2$. Thus, every maximizer lies in $(0,1)^2$.

If there were two distinct maximizers, by concavity~\eqref{eq:adder_I} would be constant on the segment joining them. Both entropies are real analytic in the open square, since the nonzero probabilities of the two sums are positive polynomials there. Hence,~\eqref{eq:adder_I} would be constant along the whole chord through the maximizers, including its endpoints by continuity. This contradicts the preceding observation. Finally, for the binary erasure adder channel, replacing $(X_1,X_2)$ by $(1-X_1,1-X_2)$ does not change~\eqref{eq:adder_I}, so its unique maximizer is uniform.
\end{IEEEproof}

Proposition~\ref{prop:adder} determines the coefficient for the binary erasure adder channel considered in~\cite[Sec.~VI-A]{kosut2022wringing}. Without erasures, $\imath_\Sigma$ equals $\log 4$ when the inputs agree and $\log 2$ otherwise. Thus, all of the sum-rate dispersion comes from the fluctuations in the number of agreements.

For $\alpha=1$, the binary erasure adder channel is the adder-erasure random access channel in~\cite[eq.~(23)]{yavas2020Random} with two active transmitters, and the codes in~\cite[Th.~1]{yavas2020Random} achieve the second-order term $\sqrt{n}\,B_1(\varepsilon)$ of its sum rate. Every code for this random access channel yields a code as in Definition~\ref{def:code} at a negligible cost, so Proposition~\ref{prop:adder} shows that this term is optimal.

\subsection{Proof of \texorpdfstring{\thmref{thm:adder}}{Theorem 3}} \label{sec:adder-proof}

We first show~\eqref{eq:gap}, so that \thmref{thm:ach} applies. For the converse, we follow \secref{sec:converse} with modified auxiliary output distributions when $\ms{W}$ has zero entries. In the variance calculation~\eqref{eq:sigma}, we bound the products of the input correlations directly instead of applying Lemmas~\ref{lem:twouse} and~\ref{lem:incorr}.

\subsubsection{Properties of Generalized Adder Channels} \label{sec:adder-props}

As in the proof of Proposition~\ref{prop:dependent}, we check~\eqref{eq:gap} by the rank of the posterior probability matrix. Since $P^\star$ has full support, conditional independence would imply that $\tilde{\ms{W}}(y|1)^2=\tilde{\ms{W}}(y|0)\tilde{\ms{W}}(y|2)$ for every $y$. Then
\begin{align}
    1=\sum_{y\in\mc{Y}}\tilde{\ms{W}}(y|1)=\sum_{y\in\mc{Y}}\sqrt{\tilde{\ms{W}}(y|0)\tilde{\ms{W}}(y|2)}\leq1, \label{eq:gadder_cs}
\end{align}
and equality in the Cauchy--Schwarz inequality would give $\tilde{\ms{W}}(\cdot|0)=\tilde{\ms{W}}(\cdot|2)$, contrary to~\eqref{eq:gadder_rank}. Hence, $X_1$ and $X_2$ are dependent given $Y=y$ for some $y$, and~\eqref{eq:gap} holds. For~\eqref{eq:left_inverse}, we need only that each matrix in~\eqref{eq:rank} have full row rank. For user~1, the two rows are mixtures of rows 0 and 1 and of rows 1 and 2 of $\tilde{\ms{W}}$, respectively. By full support and~\eqref{eq:gadder_rank}, they are distinct and hence linearly independent. The same holds for user~2.

\subsubsection{Zero Transition Probabilities} \label{sec:adder-zeros}

With zero entries in $\ms{W}$, the denominators of the information densities need not be bounded away from zero. We modify them only away from $P^\star$, where the gap in~\eqref{eq:gap_r} allows a small increase in the means. For a constant $c_{11}>0$, replace $P_{Y_t}$ by
\begin{align}
    \check{P}_{Y_t}(y)\triangleq\frac{\max\{P_{Y_t}(y),c_{11}P_Y^\star(y)\}}{\sum_{y'\in\mc{Y}}\max\{P_{Y_t}(y'),c_{11}P_Y^\star(y')\}}. \label{eq:smooth}
\end{align}
Define $\check{P}_{Y_t|X_{2,t}}$ in the same way for each $x_2$ using~\eqref{eq:PY2} and its counterpart under $P_t$. Use~\eqref{eq:smooth} also for the denominators in Part~C, with $P_{t|\bm{\Lambda}}$ in place of $P_t$. Set the densities to zero where $\ms{W}(y|x_1,x_2)=0$.

Since the normalizing sums are at most $1+c_{11}$, the mean of either density under any product input distribution $P$ increases by at most $\log(1+c_{11})$. For $c_{11}\leq\frac{1}{2}$, the denominators are unchanged in a fixed neighborhood of $P^\star$. By~\eqref{eq:gap_r}, we can therefore choose $c_{11}$ so that the increase is at most $\frac{1}{2}(C_\alpha-I^{(\alpha)}(P))$ for every $P$. By full support, the modified denominators are bounded away from zero wherever $\ms{W}(y|x_1,x_2)>0$. Since the maximum in~\eqref{eq:smooth} is Lipschitz, the densities are uniformly bounded and Lipschitz in the input marginals.

Let $\check{D}_n$ be the divergence in~\eqref{eq:Dn} with $\check{P}_{Y_t}$ in place of $P_{Y_t}$. With the modified densities, the argument in~\eqref{eq:combine} yields
\begin{align}
    \alpha\check{D}_n+\frac{1}{2}\sum_{t=1}^n\left(C_\alpha-I^{(\alpha)}(P_t)\right)=O(\Delta_n). \label{eq:Dn_check}
\end{align}
Thus, by~\eqref{eq:gap_r}, only $O(\Delta_n)$ of the marginals in $\check{D}_n$ differ from $P_{Y_t}$. Replacing any one of them by $P_{Y_t}$ increases the divergence by at most $D(P_{Y_t|\mc{S}}\|P_{Y_t})$, which is at most $\log\frac{1}{p}$ by~\eqref{eq:condS}. Hence,~\eqref{eq:divergence} holds, and the rest of Part~A and the proof of \lemref{lem:outcorr} apply with the original bounds.

In Part~B, the densities are bounded and agree with the original ones near $P^\star$, so the noise covariance and the diagonal terms in~\eqref{eq:sigma} have the same limits. In Part~C, the weighted mean in~\eqref{eq:cell_mean} is still at most $nC_\alpha$, and the Lipschitz property implies~\eqref{eq:g_bound}. It remains to prove~\eqref{eq:sigma_diag}.

\subsubsection{Products of Input Correlations} \label{sec:adder-equal}

When the two users have the same input marginals, opposite correlations of the two users can cancel at the output to first order, as in~\eqref{eq:dep_corr}. Thus, we cannot in general use~\eqref{eq:twouse_quant} to bound the correlations of each user separately.

The proof of \thmref{thm:converse} uses \lemref{lem:incorr} only for~\eqref{eq:sigma_diag}, through the bound
\begin{align}
    \left|\mr{tr}\left(\ms{H}_{\mb{u},s}\ms{K}_{2,s,t}\ms{H}_{\mb{u},t}^\top\ms{K}_{1,t,s}\right)\right|\leq\|\ms{H}_{\mb{u},s}\|\|\ms{H}_{\mb{u},t}\|\|\ms{K}_{1,s,t}\|_{\mr{F}}\|\ms{K}_{2,s,t}\|_{\mr{F}} \label{eq:sigma_cs}
\end{align}
on the terms with $s\neq t$ in~\eqref{eq:sigma}. The products in~\eqref{eq:sigma_cs} are the counterparts of the product in~\eqref{eq:dep_pairvar1}. Using two outputs, we can bound the sum of their squares, but we need the sum of their absolute values. For example, if each row has $\sqrt{n}$ nonzero entries, all of order $n^{-\frac12}$, the former is $o(n)$ and the latter is of order $n$. In the following lemma, we use three outputs to bound the latter sum.

\begin{lemma}[Products of input correlations] \label{lem:products}
Under the conditions of \thmref{thm:adder},
\begin{align}
    \lim_{n\to\infty}\frac{1}{n}\E{\sum_{s=1}^{n}\sum_{t\in[n]\setminus\{s\}}\|\ms{K}_{1,s,t}\|_{\mr{F}}\|\ms{K}_{2,s,t}\|_{\mr{F}}}=0. \label{eq:products}
\end{align}
\end{lemma}

\begin{IEEEproof}[Proof of \lemref{lem:products}]
For $j\in\{1,2\}$ and $t\in[n]$, let
\begin{align}
    \pi_{j,t}\triangleq P_{X_{j,t}|\Lambda_j}(1),\qquad Z_{j,t}\triangleq X_{j,t}-\pi_{j,t}. \label{eq:offsets}
\end{align}
By~\eqref{eq:A},~\eqref{eq:mu_block}, and~\eqref{eq:centered}, $\mb{Z}_{j,t}=Z_{j,t}(-1,1)^\top$. For $i,s\in[n]$, let
\begin{align}
    \mb{k}_{j,i}(s)\triangleq\E{Z_{j,i}Z_{j,s}\mid\Lambda_j}\1{s\neq i},\qquad\Pi_n\triangleq\sum_{i=1}^{n}\|\mb{k}_{1,i}\|^2\|\mb{k}_{2,i}\|^2, \label{eq:Pi}
\end{align}
where $\mb{k}_{j,i}\in\mathbb{R}^n$ has the entries $\mb{k}_{j,i}(s)$. Then $\|\ms{K}_{j,s,t}\|_{\mr{F}}=2|\mb{k}_{j,s}(t)|$ for $s\neq t$, and, by the Cauchy--Schwarz inequality over $t$ and then over $s$,
\begin{align}
    \sum_{s=1}^{n}\sum_{t\in[n]\setminus\{s\}}\|\ms{K}_{1,s,t}\|_{\mr{F}}\|\ms{K}_{2,s,t}\|_{\mr{F}}\leq4\sum_{s=1}^{n}\|\mb{k}_{1,s}\|\|\mb{k}_{2,s}\|\leq4\sqrt{n\Pi_n}, \label{eq:Pi_reduce}
\end{align}
so it suffices to show that $\E{\Pi_n}=o(n)$. Applied to the vectors with the blocks $\frac{1}{2}\mb{v}(t)(-1,1)^\top$,~\eqref{eq:part_mgf} gives, for every $\mb{v}\in\mathbb{R}^n$,
\begin{align}
    \E{\exp\left\{\sum_{t=1}^{n}\mb{v}(t)Z_{j,t}\right\}\,\middle|\,\Lambda_j}&\leq\exp\left\{\frac{\beta_n}{2}\|\mb{v}\|^2\right\}, \label{eq:binary_mgf}\\
    \E{\left(\sum_{t=1}^{n}\mb{v}(t)Z_{j,t}\right)^2\,\middle|\,\Lambda_j}&\leq\beta_n\|\mb{v}\|^2, \label{eq:binary_var}
\end{align}
where~\eqref{eq:binary_var} follows from~\eqref{eq:binary_mgf} as in~\eqref{eq:cov_expand}. Hence, with $\E{Z_{j,i}^2\mid\Lambda_j}\leq\frac{1}{4}$ and the Cauchy--Schwarz inequality,~\eqref{eq:binary_var} implies
\begin{align}
    \|\mb{k}_{j,i}\|^2\leq\frac{\beta_n}{4}, \label{eq:k_row}
\end{align}
so that $\Pi_n\leq\frac{1}{16}\beta_n^2n$.

\emph{Functions of the output:} By~\eqref{eq:gadder_rank}, every function of $x_1+x_2$ is the conditional mean of a function of the output. Hence, there are functions $\psi_+$ and $\psi_\times$ on $\mc{Y}$ such that
\begin{align}
    \E{\psi_+(Y)\mid X_1,X_2}=X_1+X_2,\qquad\E{\psi_\times(Y)\mid X_1,X_2}=X_1X_2, \label{eq:readouts}
\end{align}
and we let $c_9\triangleq\max_{y\in\mc{Y}}(|\psi_+(y)|+|\psi_\times(y)|)$. For $j\in\{1,2\}$ and $t\in[n]$, the function $\psi_{j,t}\triangleq\psi_\times-\pi_{j,t}\psi_+$ satisfies, by~\eqref{eq:offsets} and~\eqref{eq:readouts},
\begin{align}
    \E{\psi_{1,t}(Y_t)\mid X_{1,t},X_{2,t},\bm{\Lambda}}=Z_{1,t}Z_{2,t}+(\pi_{2,t}-\pi_{1,t})Z_{1,t}-\pi_{1,t}^2, \label{eq:readout}
\end{align}
and likewise for $j=2$ with the users exchanged. For $s\neq t$, we pair $\psi_{1,s}$ with $\psi_{2,t}$ so that the linear terms in their conditional means involve different users. The outputs $Y_s$ and $Y_t$ are independent given the inputs, and the codewords of the two users are independent given $\bm{\Lambda}$, so~\eqref{eq:readouts} and~\eqref{eq:readout} give
\begin{align}
    \Cov{\psi_{1,s}(Y_s),\psi_{2,t}(Y_t)\mid\bm{\Lambda}}&=\mb{k}_{1,s}(t)\mb{k}_{2,s}(t), \label{eq:readout_cov}\\
    \Cov{\psi_{1,s}(Y_s),\psi_+(Y_t)\mid\bm{\Lambda}}&=(\pi_{2,s}-\pi_{1,s})\mb{k}_{1,s}(t). \label{eq:readout_cov2}
\end{align}
Each covariance in~\eqref{eq:readout_cov} and~\eqref{eq:readout_cov2} is a bilinear form in two bounded vectors with matrix $\ms{F}_{s,t}$. Thus, by~\eqref{eq:outcorr_bound},
\begin{align}
    \E{\sum_{i=1}^{n}\sum_{s\in[n]\setminus\{i\}}\left(\mb{k}_{1,i}(s)\mb{k}_{2,i}(s)\right)^2+\sum_{i=1}^{n}(\pi_{2,i}-\pi_{1,i})^2\|\mb{k}_{1,i}\|^2\,\middle|\,\mc{S}}=O\left(n^{\frac{7}{8}}(\log n)^{\frac{5}{2}}\right)=o\left(\frac{n}{\beta_n^4}\right). \label{eq:pair_prod}
\end{align}

\emph{A statistic of order three:} Expanding $\Pi_n$ in~\eqref{eq:Pi} gives a sum over $i,s,t$. The terms with $s=t$ make up the first sum in~\eqref{eq:pair_prod}. For distinct positions, we use $\psi_{1,i}$ at $i$ and $\psi_+$ at $s$ and $t$. Partition $[n]$ into $\mc{I}_0$, $\mc{I}_1$, and $\mc{I}_2$. For $i\in\mc{I}_0$ and $j\in\{1,2\}$, let
\begin{align}
    \ell_{j,i}\triangleq\sum_{s\in\mc{I}_j}\mb{k}_{j,i}(s)\left(\psi_+(Y_s)-\E{\psi_+(Y_s)\mid\bm{\Lambda}}\right),\qquad\Gamma_3\triangleq\sum_{i\in\mc{I}_0}\left(\psi_{1,i}(Y_i)-\mathbb{E}_{P_{Y_i}}[\psi_{1,i}]\right)\ell_{1,i}\ell_{2,i}, \label{eq:Gamma3}
\end{align}
where $\mathbb{E}_{P_{Y_i}}[\psi_{1,i}]$ is the mean of $\psi_{1,i}$ under $P_{Y_i}$. We follow the proof of \lemref{lem:outcorr}. Under the product distribution in~\eqref{eq:label}, condition on $\bm{\Lambda}$ and the outputs outside $\mc{I}_0$. The weights $\ell_{1,i}\ell_{2,i}$ are then fixed and the centered factors indexed by $\mc{I}_0$ are independent with mean zero and range of length at most $2c_9$. Replacing \lemref{lem:quadform} by Hoeffding's lemma~\cite[Lem.~2.2]{boucheron2013} in the argument for~\eqref{eq:Gamma_upper}, we obtain, for every $\tau\in\mathbb{R}$,
\begin{align}
    \E{\tau\Gamma_3-\frac{c_9^2\tau^2}{2}\sum_{i\in\mc{I}_0}\ell_{1,i}^2\ell_{2,i}^2\,\middle|\,\mc{S}}\leq D_n+\frac{H(\Lambda_1)+H(\Lambda_2)}{p}. \label{eq:Gamma3_upper}
\end{align}

In the other direction, fix $\bm{\Lambda}$. Given the inputs, the outputs are independent, the conditional mean of $\psi_{1,i}(Y_i)$ is given by~\eqref{eq:readout}, and, by~\eqref{eq:offsets} and~\eqref{eq:readouts},
\begin{align}
    \E{\psi_+(Y_s)-\E{\psi_+(Y_s)\mid\bm{\Lambda}}\,\middle|\,X_{1,s},X_{2,s},\bm{\Lambda}}=Z_{1,s}+Z_{2,s}. \label{eq:cond_mean_hat}
\end{align}
For distinct $i$, $s$, and $t$, independence of the two codewords given $\bm{\Lambda}$ and the centering in~\eqref{eq:offsets} imply
\begin{align}
    \E{Z_{1,i}Z_{2,i}(Z_{1,s}+Z_{2,s})(Z_{1,t}+Z_{2,t})\mid\bm{\Lambda}}=\mb{k}_{1,i}(s)\mb{k}_{2,i}(t)+\mb{k}_{1,i}(t)\mb{k}_{2,i}(s). \label{eq:triple_mean}
\end{align}
If each position is assigned to one of the three sets independently and uniformly at random, each triple of distinct positions lies in $\mc{I}_0\times\mc{I}_1\times\mc{I}_2$ with probability $\frac{1}{27}$. Since $\mb{k}_{j,i}(i)=0$, for each pair of cells we can choose a partition such that
\begin{align}
    \sum_{i\in\mc{I}_0}\sum_{s\in\mc{I}_1}\sum_{t\in\mc{I}_2}\mb{k}_{1,i}(s)\mb{k}_{2,i}(t)\left(\mb{k}_{1,i}(s)\mb{k}_{2,i}(t)+\mb{k}_{1,i}(t)\mb{k}_{2,i}(s)\right)\geq\frac{\Pi_n}{27}-\frac{2}{27}\sum_{i=1}^{n}\sum_{s\in[n]\setminus\{i\}}\left(\mb{k}_{1,i}(s)\mb{k}_{2,i}(s)\right)^2, \label{eq:triple}
\end{align}
where we drop the nonnegative term $\frac{1}{27}\sum_{i=1}^{n}(\mb{k}_{1,i}^\top\mb{k}_{2,i})^2$ of the mean over the random partition. By~\eqref{eq:triple_mean}, the left-hand side of~\eqref{eq:triple} is the part of $\E{\Gamma_3\mid\bm{\Lambda}}$ that comes from the term $Z_{1,i}Z_{2,i}$ in~\eqref{eq:readout}. The linear term in~\eqref{eq:readout} is $(\pi_{2,i}-\pi_{1,i})Z_{1,i}$. Centering $\psi_{1,i}$ under $P_{Y_i}$ also leaves the constant
\begin{align}
    \E{\psi_{1,i}(Y_i)\mid\bm{\Lambda}}-\mathbb{E}_{P_{Y_i}}[\psi_{1,i}]=\left(\pi_{1,i}-P_{X_{1,i}}(1)\right)\left(P_{X_{2,i}}(1)-\pi_{1,i}\right), \label{eq:offset}
\end{align}
whose absolute value is at most $\|\bm{\mu}_{1,i}\|$ by~\eqref{eq:mu_block}. For the linear term, only the product of the two user-1 components in~\eqref{eq:cond_mean_hat} contributes to the mean. For the constant, the products for both users contribute. By~\eqref{eq:binary_var}, the Cauchy--Schwarz inequality, and~\eqref{eq:triple},
\begin{align}
    \E{\Gamma_3\mid\bm{\Lambda}}\geq\frac{\Pi_n}{27}-\frac{2}{27}\sum_{i=1}^{n}\sum_{s\in[n]\setminus\{i\}}\left(\mb{k}_{1,i}(s)\mb{k}_{2,i}(s)\right)^2-\beta_n\sum_{i=1}^{n}\left(|\pi_{2,i}-\pi_{1,i}|+2\|\bm{\mu}_{1,i}\|\right)\|\mb{k}_{1,i}\|\|\mb{k}_{2,i}\|. \label{eq:Gamma3_cond}
\end{align}
By the Cauchy--Schwarz inequality and~\eqref{eq:k_row}, the conditional mean given $\mc{S}$ of the square of the last term in~\eqref{eq:Gamma3_cond} is at most
\begin{align}
    \frac{n\beta_n^3}{2}\E{\sum_{i=1}^n\left((\pi_{2,i}-\pi_{1,i})^2+4\|\bm{\mu}_{1,i}\|^2\right)\|\mb{k}_{1,i}\|^2\,\middle|\,\mc{S}}=o(n^2), \label{eq:Gamma3_mean}
\end{align}
by~\eqref{eq:condS},~\eqref{eq:part_mean},~\eqref{eq:k_row}, and~\eqref{eq:pair_prod}. Thus, both subtracted terms in~\eqref{eq:Gamma3_cond} are $o(n)$ in mean given $\mc{S}$.

\emph{Variance within a pair of cells:} Given $\bm{\Lambda}$, $\ell_{j,i}$ is the sum of two linear forms in the codewords and of a weighted sum of output noises that are independent given the messages, all with the coefficients $\mb{k}_{j,i}(s)$. By~\eqref{eq:binary_mgf} and Hoeffding's lemma, it is sub-Gaussian with a variance proxy of order $\beta_n\|\mb{k}_{j,i}\|^2$, so that
\begin{align}
    \E{\ell_{1,i}^2\ell_{2,i}^2\,\middle|\,\bm{\Lambda}}=O\left(\beta_n^2\|\mb{k}_{1,i}\|^2\|\mb{k}_{2,i}\|^2\right). \label{eq:ell_moment}
\end{align}
To pass from cell means to the mean given $\mc{S}$ as in~\eqref{eq:Gamma_lower}, we apply the Cauchy--Schwarz inequality to the centered statistic and $\1{\mc{S}}$, first given $\bm{\Lambda}$ and then over $\bm{\Lambda}$. This yields
\begin{align}
    \left|\E{\Gamma_3-\E{\Gamma_3\mid\bm{\Lambda}}\,\middle|\,\mc{S}}\right|^2\leq\frac{1}{p}\E{\Var{\Gamma_3\mid\bm{\Lambda}}\,\middle|\,\mc{S}}. \label{eq:total_var}
\end{align}
Fix the cells. Given the messages, we apply the Efron--Stein inequality~\cite[Th.~3.1]{boucheron2013} to the three independent groups of outputs. For $\mc{I}_0$,~\eqref{eq:k_row} and~\eqref{eq:ell_moment} bound the expected conditional variance by $O(n\beta_n^4)$. For $j=1,2$, the weights in~\eqref{eq:Gamma3} form a submatrix of the covariance matrix of $(Z_{j,1},\dots,Z_{j,n})$, of norm at most $\beta_n$ by~\eqref{eq:binary_var}. Since the first factors in~\eqref{eq:Gamma3} are bounded and $\E{\ell_{j,i}^2\mid\bm{\Lambda}}=O(\beta_n^2)$, the same bound holds for $\mc{I}_1$ and $\mc{I}_2$.

It remains to bound the variance of $\E{\Gamma_3\mid W_1,W_2}$. By conditional independence and~\eqref{eq:cond_mean_hat},
\begin{align}
    \E{\Gamma_3\mid W_1,W_2}=\sum_{i\in\mc{I}_0}\left(\E{\psi_{1,i}(Y_i)\mid W_1,W_2}-\mathbb{E}_{P_{Y_i}}[\psi_{1,i}]\right)\prod_{j=1}^{2}\sum_{s\in\mc{I}_j}\mb{k}_{j,i}(s)\left(Z_{1,s}+Z_{2,s}\right), \label{eq:Gamma3_W}
\end{align}
where the first factor is given by~\eqref{eq:readout} and~\eqref{eq:offset}. Split each linear form in~\eqref{eq:Gamma3_W} into its parts in the two codewords. By~\eqref{eq:binary_mgf} and~\eqref{eq:k_row}, each part has fourth moment $O(\beta_n^4)$.

Consider first the four sums involving $Z_{1,i}Z_{2,i}$. If both linear forms involve user~1, the sum given $W_1$ is centered and linear in the symbols of user~2. Its variance averaged over $W_1$ is $O(n\beta_n^5)$ by~\eqref{eq:binary_var} and the fourth-moment bound. The same holds with the users exchanged.

In each of the two mixed sums, fixing either message leaves a quadratic form in the other user's symbols. Row $i$ of its matrix is the corresponding row of weights in~\eqref{eq:Gamma3_W} multiplied by the fixed user's centered symbol and linear form. By~\eqref{eq:binary_var} and~\eqref{eq:k_row}, the squared Frobenius norm of the matrix has mean $O(n\beta_n^3)$. Symmetrize the matrix and apply~\eqref{eq:part_var} to the coordinates for symbol~1. Adding the expected conditional variances as in~\eqref{eq:Gamma_split} bounds the variance of each sum by $O(n^{\frac{7}{4}}\beta_n^3)$.

By~\eqref{eq:binary_mgf} and the triangle inequality in mean square, the conditional root mean square of the remaining terms in~\eqref{eq:Gamma3_W} is bounded by a constant times the magnitude of the last term in~\eqref{eq:Gamma3_cond}. By~\eqref{eq:Gamma3_mean}, the right-hand side of~\eqref{eq:total_var} is therefore $o(n^2)$.

Finally, $\Pi_n$ is a sum of $n$ products of a function of $W_1$ and a function of $W_2$ with values in $[0,\frac{1}{4}\beta_n]$, so~\eqref{eq:rect_product} gives
\begin{align}
    \E{\Pi_n}\leq\E{\Pi_n\mid\mc{S}}+o(n). \label{eq:Pi_transfer}
\end{align}
By~\eqref{eq:condS},~\eqref{eq:k_row}, and~\eqref{eq:ell_moment}, the sum multiplying $\tau^2$ in~\eqref{eq:Gamma3_upper} is $O(n\beta_n^4)$ in mean given $\mc{S}$. Take $\tau=n^{-\frac{1}{4}}$ in~\eqref{eq:Gamma3_upper}. By~\eqref{eq:Gamma3_cond}--\eqref{eq:total_var},
\begin{align}
    \frac{1}{27}\E{\Pi_n\mid\mc{S}}&\leq\E{\Gamma_3\mid\mc{S}}+o(n) \label{eq:Pi_final}\\*
    &\leq O\left(n^{\frac14}\Delta_n+n^{\frac34}\beta_n^4\right)+o(n)=o(n), \label{eq:Pi_S}
\end{align}
where we use~\eqref{eq:divergence},~\eqref{eq:part_entropy}, and~\eqref{eq:Gamma3_upper} in~\eqref{eq:Pi_S}. Hence,~\eqref{eq:Pi_transfer} and~\eqref{eq:Pi_reduce} prove~\eqref{eq:products}.
\end{IEEEproof}

Since the matrices $\ms{H}_{\mb{u},t}$ are uniformly bounded for each fixed $\mb{u}$,~\eqref{eq:sigma_cs} and \lemref{lem:products} imply~\eqref{eq:sigma_diag}. The rest of the proof of \lemref{lem:gauss} and Parts~C and~D in \secref{sec:converse} now yield~\eqref{eq:converse}, completing the proof of \thmref{thm:adder}.

\section{Conclusion and Open Problems} \label{sec:conclusion}

\subsection{Summary of Contributions}
For every DM-MAC satisfying the conditions of \thmref{thm:converse}, the constant composition inner bound of Scarlett \emph{et al.}~\cite{scarlett2015cc} is tight for the second-order weighted sum rate at every fixed average error probability between zero and one. Our converse determines the coefficient of $\sqrt{n}$ left open by Kosut's bound~\cite{kosut2022wringing}. Under~\eqref{eq:gap}, the coefficient in the i.i.d.\ random coding bound~\cite{tan2014dispersions} at $P^\star$ equals $B_\alpha(\varepsilon)$ for $\alpha=1$ and can be smaller, but never larger, for $\alpha<1$ (Proposition~\ref{prop:iid}). Our separate converse for generalized adder channels establishes tightness at every weight for the binary adder channel and its versions with erasures and with binary noise.

%\subsection{Open Problems}
\subsection{Open Problems in the Second-Order Analysis of DM-MACs}

The first open problem is to determine the optimal second-order weighted sum rate for \emph{every} DM-MAC. In the binary-input, binary-output MAC~\eqref{eq:dep_channel} with uniform inputs, only positions where the bits agree carry information. In~\eqref{eq:dep_pairs} with $\rho>0$, user~2 repeats its bit and user~1 flips its bit, each with probability $\frac{1+\rho}{2}$. The outputs remain independent, but the number of agreements fluctuates less, giving a coefficient larger than $B_1(\varepsilon)$ for $\varepsilon<\frac{1}{2}$. Over longer blocks, pairwise independence of the outputs need not imply joint independence. For fixed input marginals, dependence among the outputs reduces their joint entropy without changing the conditional entropy given the codewords. In general, we do not know how much two separate encoders can gain from smaller fluctuations once we account for this loss. 

\begin{figure}
    \centering
    % Input-ready TikZ; requires \usepackage{amsmath,tikz}. No TikZ libraries.
% Native width: about 17 cm. Use figure* for a two-column manuscript.
% Suggested use:
% \begin{figure}[t]
%   \centering
%   \input{dm_mac_boundary_challenges}
%   \caption{Two roles of coded time sharing at a boundary point $R^\star$
%   of the DM-MAC capacity region. (a) Three product input distributions
%   induce pentagons with corners $\mathbf{A}$, $\mathbf{B}=(\mathbf{A}+\mathbf{C})/2$, and $\mathbf{C}$ on the same
%   supporting line, where $0<\alpha<1$. None of the three pentagons
%   contains $R^\star$. (b) Let $U$ index these input distributions
%   in the order $(\mathbf{A},\mathbf{B},\mathbf{C})$. The two choices $P_U$ and $P'_U$
%   yield the same $R^\star$ but may yield different dispersion
%   matrices $\mathsf V$ and $\mathsf V'$. Each box represents one sixth
%   of the block. The ellipses are schematic Gaussian contours for the
%   user-1 and sum-rate information densities. (c) Starting from $P'_U$,
%   reassigning $\beta\sqrt n$ channel uses from $\mathbf{A}$ to $\mathbf{C}$, for fixed
%   $\beta>0$, shifts the second-order rate pair from $L$ to
%   $L^\prime=L+\beta(\mathbf{C}-\mathbf{A})$ without changing its
%   weighted sum or the limiting dispersion matrix. Rounding is omitted.}
%   \label{fig:boundary-challenges}
% \end{figure}
\begingroup
\begin{tikzpicture}[
  x=1cm,y=1cm,line join=round,line cap=round,
  text=black,draw=black,font=\fontsize{9}{10.5}\selectfont,
  boundary title/.style={font=\bfseries\fontsize{9}{10.5}\selectfont,
    inner sep=0pt,align=center},
  boundary label/.style={inner sep=1.3pt},
  boundary axis/.style={->,>=stealth,line width=.5pt},
  boundary guide/.style={densely dashed,line width=.42pt},
  boundary segment/.style={line width=1.05pt},
  boundary foot/.style={inner sep=0pt,align=center,
    font=\fontsize{9}{10.5}\selectfont}
]
% Three panels of equal height. All lettering uses the manuscript family.
\path[use as bounding box] (0,-.06) rectangle (17,5.10);
\foreach \pos in {5.55,11.52}
  \draw[line width=.32pt,black!55] (\pos,.05)--(\pos,5.00);
\node[boundary title] at (2.72,4.82) {(a) A prescribed rate pair};
\node[boundary title] at (8.535,4.82) {(b) Two choices of $P_U$};
\node[boundary title] at (14.31,4.82) {(c) A second-order shift};

% (a) The common supporting line has slope -3/2 (alpha=2/3);
% each pentagon's sum-rate edge has slope -1. R* is 1/3 of the way
% from A to C. The diagram illustrates geometry, not a particular MAC.
\begin{scope}[shift={(.51,.64)}]
  \coordinate (dmBndA) at (1.62,3.15);
  \coordinate (dmBndB) at (2.52,1.80);
  \coordinate (dmBndC) at (3.42,.45);
  \coordinate (dmBndR) at (2.22,2.25);
  \fill[black!6] (0,0)--(3.42,0)--(dmBndC)--(2.94,.93)
    --(2.52,.93)--(dmBndB)--(2.31,2.01)--(1.62,2.01)
    --(dmBndA)--(1.21,3.56)--(0,3.56)--cycle;
  \draw[line width=.58pt] (0,3.56)--(1.21,3.56)--(dmBndA)--(1.62,0);
  \draw[line width=.58pt] (0,2.01)--(2.31,2.01)--(dmBndB)--(2.52,0);
  \draw[line width=.58pt] (0,.93)--(2.94,.93)--(dmBndC)--(3.42,0);
  \draw[boundary axis] (0,0)--(4.34,0) node[right,boundary label] {$R_1$};
  \draw[boundary axis] (0,0)--(0,3.75) node[above,boundary label] {$R_2$};
  \draw[boundary guide] (1.15,3.855)--(3.66,.09);
  \draw[boundary segment] (dmBndA)--(dmBndC);
  \foreach \p in {dmBndA,dmBndB,dmBndC}
    \fill (\p) circle[radius=1.65pt];
  \node[boundary label,anchor=south west] at (1.64,3.14) {$\mathbf{A}$};
  \node[boundary label,anchor=south west] at (2.54,1.77) {$\mathbf{B}$};
  \node[boundary label,anchor=south west] at (3.44,.43) {$\mathbf{C}$};
  \draw[fill=white,line width=.9pt] (dmBndR) circle[radius=2.32pt];
  \draw[line width=.43pt] (2.32,2.29)--(2.68,2.45)--(2.99,2.45);
  \node[boundary label,anchor=west] at (3.00,2.45) {$\mathbf{R}^\star$};
  \node[boundary label] at (3.42,3.60) {$R_1+\alpha R_2=C_\alpha$};
  \draw[->,>=stealth,line width=.4pt] (2.99,3.38)--(1.91,2.78);
\end{scope}
\node[boundary foot] at (2.72,.17)
  {$\mathbf{R}^\star=\tfrac13\mathbf{A}+\tfrac23\mathbf{B}=\tfrac23\mathbf{A}+\tfrac13\mathbf{C}$};

% (b) The fractions are exact. The contour shapes are illustrative only.
% The two covariance averages can differ when 2 V_B differs from V_A+V_C.
\begin{scope}[shift={(5.55,0)}]
  \foreach \y in {3.44,1.58}{
    \draw[boundary axis] (3.92,\y)--(5.52,\y);
    \draw[boundary axis] (4.72,{\y-.67})--(4.72,{\y+.73});
    \draw[->,>=stealth,line width=.65pt] (3.39,\y)--(3.83,\y);
    \draw[line width=.5pt] (.35,{\y-.235}) rectangle (3.23,{\y+.235});
    \foreach \i in {1,...,5}
      \draw[line width=.4pt] ({.35+.48*\i},{\y-.235})--({.35+.48*\i},{\y+.235});
  }
  \foreach \i/\topstate/\bottomstate in {0/A/A,1/A/A,2/B/A,3/B/A,4/B/C,5/B/C}{
    \node[inner sep=0pt] at ({.59+.48*\i},3.44) {$\mathbf{\topstate}$};
    \node[inner sep=0pt] at ({.59+.48*\i},1.58) {$\mathbf{\bottomstate}$};
  }
  \node[inner sep=0pt] at (1.79,4.08) {$P_U=(\tfrac13,\tfrac23,0)$};
  \node[inner sep=0pt] at (1.79,2.22) {$P'_U=(\tfrac23,0,\tfrac13)$};
  \begin{scope}[shift={(4.72,3.44)},rotate=34]
    \draw[line width=.67pt] (0,0) ellipse[x radius=.735,y radius=.303];
    \draw[line width=.45pt] (0,0) ellipse[x radius=.40,y radius=.165];
  \end{scope}
  \begin{scope}[shift={(4.72,1.58)},rotate=65]
    \draw[line width=.67pt] (0,0) ellipse[x radius=.585,y radius=.443];
    \draw[line width=.45pt] (0,0) ellipse[x radius=.318,y radius=.241];
  \end{scope}
  \node[boundary label] at (5.33,2.96) {$\mathsf V$};
  \node[boundary label] at (5.38,1.09) {$\mathsf V'$};
\end{scope}
\node[boundary foot] at (8.535,.17) {Same $\mathbf{R}^\star$, possibly different dispersions};

% (c) Axes are second-order offsets, not first-order rates.
% L' - L has the same slope as the exposed face in (a).
\begin{scope}[shift={(11.52,0)}]
  \node[inner sep=0pt] at (2.79,4.08)
    {$P'_{U,n}=P'_U+\frac{\beta}{\sqrt n}(-1,0,1)$};
  \draw[boundary axis] (.47,1.98)--(4.84,1.98)
    node[boundary label,right] {$r_1$};
  \draw[boundary axis] (2.50,.55)--(2.50,3.46)
    node[boundary label,right] {$r_2$};
  \coordinate (dmBndL) at (1.49,3.13);
  \coordinate (dmBndLp) at (2.99,.88);
  \draw[boundary guide] (1.23,3.52)--(3.22,.535);
  \draw[boundary guide] (dmBndL)--(2.99,3.13)--(dmBndLp);
  \draw[boundary segment,->,>=stealth,shorten >=2.9pt]
    (dmBndL)--(dmBndLp);
  \fill (dmBndL) circle[radius=1.8pt];
  \draw[fill=white,line width=.82pt] (dmBndLp) circle[radius=2.05pt];
  \node[boundary label,anchor=east] at (1.40,3.13) {$\mathbf{r}$};
  \node[boundary label,anchor=west] at (3.09,.88) {$\mathbf{r}'$};
  \node[boundary label,anchor=south] at (1.95,3.155) {$\Delta r_1$};
  \node[boundary label,anchor=west] at (3.04,2.55) {$\Delta r_2$};
  \node[boundary label] at (1.22,1.18) {$\Delta\mathbf{r}=\beta(\mathbf{C}-\mathbf{A})$};
\end{scope}
\node[boundary foot] at (14.31,.17) {$\Delta r_1+\alpha\Delta r_2=0$};
\end{tikzpicture}%
\endgroup%
    \caption{Two roles of coded time sharing at a boundary point $\mb{R}^\star$    of the DM-MAC capacity region. (a) Three product input distributions    induce pentagons with corners $\mathbf{A}$, $\mathbf{B}=(\mathbf{A}+\mathbf{C})/2$, and $\mathbf{C}$ on the same   supporting line, where $0<\alpha<1$. None of the three pentagons    contains $\mb{R}^\star$. (b) Let $U$ index these input distributions    in the order $(\mathbf{A},\mathbf{B},\mathbf{C})$. The two choices $P_U$ and $P'_U$    yield the same $\mb{R}^\star$ but may yield different dispersion    matrices $\mathsf V$ and $\mathsf V'$. Each box represents one sixth    of the block. The ellipses are schematic Gaussian contours for the    user-1 and sum-rate information densities. (c) Starting from $P'_U$,    reassigning $\beta\sqrt n$ channel uses from $\mathbf{A}$ to $\mathbf{C}$, for fixed    $\beta>0$, shifts the second-order rate pair from $\mb{r}$ to    $\mb{r}'=\mb{r}+\beta(\mathbf{C}-\mathbf{A})$ without changing its
   weighted sum or the limiting dispersion matrix.  }
    \label{fig:challenges}
\end{figure}
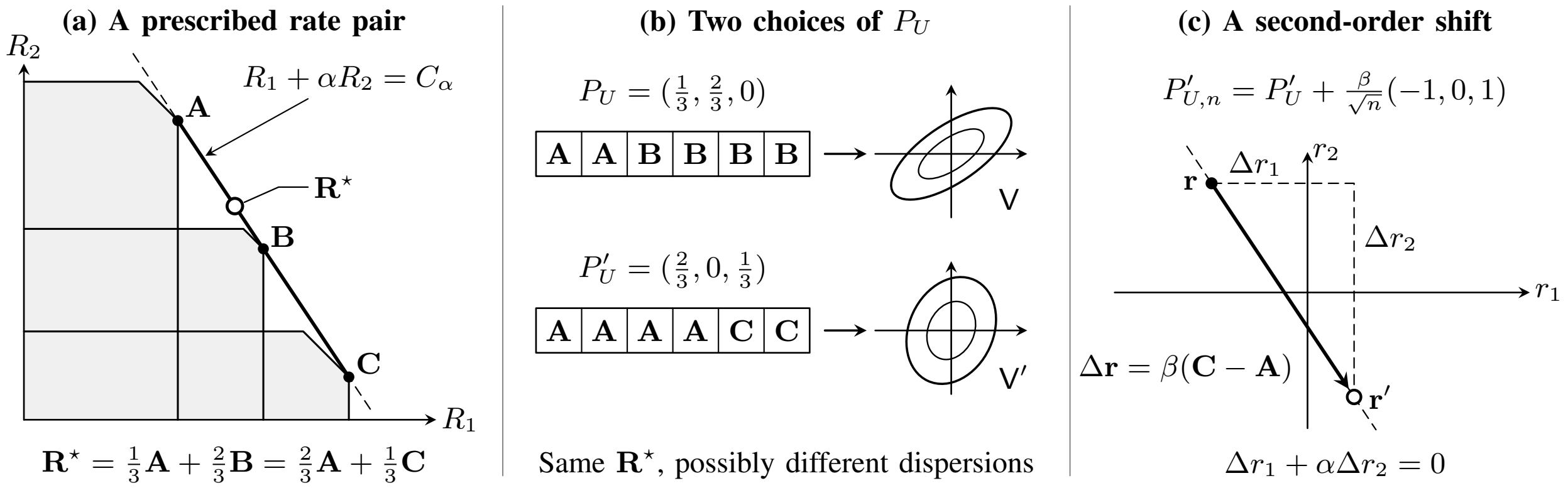

The second, and more ambitious, open problem is to characterize the second-order rate region at every point on the boundary of the capacity region. Although a single product input distribution suffices to attain the weighted-sum capacity, attaining a prescribed boundary point $\mb{R}^\star$ may require time sharing among several maximizing product input distributions, with the proportions specified by the time-sharing distribution $P_U$. In Figure~\ref{fig:challenges}(a), for example, $\mb{R}^\star$ lies on the supporting line $R_1+\alpha R_2=C_\alpha$ but outside all three pentagons depicted. Moreover, even when time sharing is unnecessary at first order, it may be necessary for second-order optimality, as demonstrated by Tan~\cite{tan2026face} for the Gaussian MAC in the relative interior of the sum-rate face when $\varepsilon<1/2$. For the DM-MAC, distinct time-sharing distributions $P_U$ and $P'_U$ attaining the same boundary point may yield different dispersion matrices, as illustrated in Figure~\ref{fig:challenges}(b). This is reminiscent of the $V_{\min}/V_{\max}$ phenomenon for point-to-point channels~\cite{hayashi,polyanskiy2010Channel, strassen1962}. The argument in Part~B of our converse must also be extended to accommodate correlations between symbols at channel uses with different maximizing input distributions.

An additional difficulty arises from perturbations of $P_U$ on the $n^{-1/2}$ scale. Reassigning on the order of $\sqrt{n}$ channel uses among input distributions attaining different rate pairs on the same supporting line can shift the individual second-order rates in opposite directions without changing the limiting first-order rate pair, the limiting dispersion matrix, or the weighted sum of the second-order rates~\cite[Th.~1]{scarlett2015cc}. In Figure~\ref{fig:challenges}(c), for example, reassigning $\beta\sqrt{n}$ channel uses from $\mathbf{A}$ to $\mathbf{C}$ changes the pair $\mb{r}=(r_1,r_2)$ of second-order rates of the two users, the coefficients of $\sqrt{n}$ in $\log M_1$ and $\log M_2$, by $\Delta\mb{r}=\beta(\mathbf{C}-\mathbf{A})$, which satisfies $\Delta r_1+\alpha\Delta r_2=0$. Such shifts are immaterial to the weighted sum rate considered in this paper but may be essential to characterizing the full second-order rate region. A matching converse must account for these shifts, the local geometry of the capacity region at $\mb{R}^\star$, and the joint distribution of the information densities corresponding to the active rate constraints.
\appendices

\section{Proof of \texorpdfstring{\lemref{lem:partition}}{Lemma 4}} \label{app:partition}

Fix $n$ and $j\in\{1,2\}$, and write $\mb{A}$ for $\mb{A}_j^n$. Throughout this proof, we identify any subset $\mc{J}\subseteq\mc{M}_j$ of the message set of user~$j$ with the event $\{W_j\in\mc{J}\}$. For a label $\Lambda$, let
\begin{align}
    \Phi(\Lambda)\triangleq\E{\left\|\E{\mb{A}\mid\Lambda}\right\|^2}, \label{eq:PhiK}
\end{align}
so that $\Phi(\Lambda)=O(\Delta_n+H(\Lambda))$ by \lemref{lem:means}, uniformly in $\Lambda$. The construction starts from
\begin{align}
    \Lambda_{j,0}\triangleq\left(\lfloor L_{1,j}\rfloor,\lfloor L_{\Sigma,j}\rfloor\right). \label{eq:Lambda0}
\end{align}
By~\eqref{eq:density_bound}, $|L_{k,j}|\leq n\log\frac{1}{w_{\min}}$, so $\Lambda_{j,0}$ takes $O(n^2)$ values and $H(\Lambda_{j,0})=O(\log n)$. Within a cell of $\Lambda_{j,0}$, each $L_{k,j}$ varies by no more than one, so every refinement of $\Lambda_{j,0}$ satisfies~\eqref{eq:part_L}.

A \emph{split} replaces a cell $\mc{J}$ of the current label $\Lambda$ by two nonempty sets $\mc{J}'$ and $\mc{J}''\triangleq\mc{J}\setminus\mc{J}'$. With $\rho\triangleq\Prob{\mc{J}'\mid\mc{J}}$, the new label $\Lambda'$ satisfies
\begin{align}
    H(\Lambda')-H(\Lambda)&=\Prob{\mc{J}}\,h(\rho), \label{eq:split_entropy}\\
    \Phi(\Lambda')-\Phi(\Lambda)&=\Prob{\mc{J}}\,\rho(1-\rho)\left\|\E{\mb{A}\mid\mc{J}'}-\E{\mb{A}\mid\mc{J}''}\right\|^2. \label{eq:split_energy}
\end{align}
We refer to the increase in entropy in~\eqref{eq:split_entropy} as the \emph{cost} of the split.
A split of the first kind partitions a cell according to whether  $\mb{v}^\top\mb{Z}$ exceeds a threshold (Figure~\ref{fig:split}(b)). Such splits are performed until every cell satisfies a sub-Gaussian tail bound that implies~\eqref{eq:part_mgf}. A split of the second kind partitions a cell that violates~\eqref{eq:part_var} according to whether a quadratic form exceeds a threshold (Figure~\ref{fig:split}(c)). Splits of the first kind are then performed, if necessary, to restore the  tail bound in both  cells. The construction ends because $\mc{M}_j$ is finite. To show~\eqref{eq:part_entropy}, we bound the cost of each split of the first kind by a small multiple of the  increase in $\Phi$. For a split of the second kind, we bound its cost in terms of the increases in $\Phi$ and a second potential $\Psi$ over the group consisting of this split and the subsequent splits of the first kind needed to restore the sub-Gaussian tail bound. %The potential $\Psi$ is defined in terms of the conditional means and covariance matrices of the cells and is bounded above by $4\beta_n n$. }%Summing these bounds over the successive refinements of the partition yields the desired bound on the entropy of the final label.} 

%A split of the first kind cuts a cell at a level of a projection $\mb{v}^\top\mb{Z}$ with a heavy tail, as in Figure~\ref{fig:split}(b), and such splits are made until every cell satisfies a tail bound that gives~\eqref{eq:part_mgf}. A split of the second kind cuts a cell that violates~\eqref{eq:part_var} at a level of a quadratic form, as in Figure~\ref{fig:split}(c), and splits of the first kind then restore the tail bound in its two parts. The construction ends because $\mc{M}_j$ is finite. We bound the cost~\eqref{eq:split_entropy} of each split by small multiples of the increases of $\Phi$ and, for a split of the second kind, of the increase of a second potential, built from the covariance matrices of the cells and never larger than $4\beta_n n$.

\subsection{Splits for the Sub-Gaussian Bound}

By the equivalence of the sub-Gaussian properties~\cite[Prop.~2.6.1]{vershynin2026}, there is an absolute constant $c_7>0$ such that every random variable $Z$ with mean zero and every $\theta>0$ satisfy
\begin{align}
    \Prob{|Z|>x}\leq2\exp\left\{-\frac{x^2}{2\theta}\right\}\text{ for all }x>0\quad\implies\quad\E{\exp\{\tau Z\}}\leq\exp\left\{c_7\theta\tau^2\right\}\text{ for all }\tau\in\mathbb{R}. \label{eq:subg}
\end{align}
Let
\begin{align}
    \theta_n\triangleq\frac{\beta_n}{c_7},\qquad\mb{Z}\triangleq\mb{A}-\E{\mb{A}\mid\mc{J}}, \label{eq:thetaZ}
\end{align}
where $\mc{J}$ is a cell of the current label. If a unit vector $\mb{v}$ and $x>0$ satisfy
\begin{align}
    \Prob{\mb{v}^\top\mb{Z}>x\,\middle|\,\mc{J}}>\exp\left\{-\frac{x^2}{2\theta_n}\right\}, \label{eq:lin_violation}
\end{align}
we split $\mc{J}$ according to whether $\mb{v}^\top\mb{Z}>x$, so that $\rho$ is the left-hand side of~\eqref{eq:lin_violation}. Since $\E{\mb{v}^\top\mb{Z}\mid\mc{J}}=0$, $\rho<1$ and
\begin{align}
    z\triangleq\E{\mb{v}^\top\mb{Z}\,\middle|\,\mc{J}'}>x,\qquad\E{\mb{v}^\top\mb{Z}\,\middle|\,\mc{J}''}=-\frac{\rho z}{1-\rho}. \label{eq:lin_means}
\end{align}
Projecting the difference in~\eqref{eq:split_energy} on $\mb{v}$ and using~\eqref{eq:lin_means}, we get
\begin{align}
    \frac{\Phi(\Lambda')-\Phi(\Lambda)}{\Prob{\mc{J}}}\geq\frac{\rho z^2}{1-\rho}>\frac{2\theta_n\rho\log\frac{1}{\rho}}{1-\rho}\geq\theta_n\,h(\rho). \label{eq:lin_charge}
\end{align}
The strict inequality in~\eqref{eq:lin_charge} follows from~\eqref{eq:lin_violation} and $z>x$. The last inequality uses $\log u\leq u-1$ at $u=\rho$ and at $\frac{1}{1-\rho}$. Comparing with \eqref{eq:split_entropy}, a split of the first kind costs at most $\frac{c_7}{\beta_n}$ times its increase of $\Phi$.

When no cell admits such a split, the failure of~\eqref{eq:lin_violation} with $\mb{v}$ and $-\mb{v}$ shows that every projection of $\mb{Z}$ on a unit vector satisfies the hypothesis of~\eqref{eq:subg} with $\theta=\theta_n$. Since $c_7\theta_n=\beta_n$, every cell then satisfies~\eqref{eq:part_mgf}, and, as in~\eqref{eq:cov},
\begin{align}
    \Cov{\mb{A}\mid\mc{J}}\preceq2\beta_n\ms{I}. \label{eq:cov_bound}
\end{align}

\subsection{Splits for the Variance Bound}

Suppose now that every cell satisfies~\eqref{eq:cov_bound} and that a cell $\mc{J}$ violates~\eqref{eq:part_var} for a symmetric $\ms{Q}$ with $\|\ms{Q}\|_{\mr{F}}=1$, that is,
\begin{align}
    \Var{\mb{Z}^\top\ms{Q}\,\mb{Z}\,\middle|\,\mc{J}}>n^{\frac{3}{4}}. \label{eq:quad_violation}
\end{align}
This $\mb{Z}$ stays centered on $\mc{J}$ after $\mc{J}$ is split, while each later test~\eqref{eq:lin_violation} centers on its own cell. Every block of $\mb{Z}$ is the indicator vector of $X_{j,t}$ minus its distribution within $\mc{J}$, so $\|\mb{Z}\|^2\leq2n$. Let
\begin{align}
    \xi\triangleq\mb{Z}^\top\ms{Q}\,\mb{Z}-\E{\mb{Z}^\top\ms{Q}\,\mb{Z}\,\middle|\,\mc{J}},\qquad \kappa_n\triangleq\frac{n^{\frac{3}{8}}}{\sqrt{2}}. \label{eq:xi}
\end{align}
Since $|\xi|\leq4n$ and $2\kappa_n^2=n^{\frac{3}{4}}$, splitting the second moment of $\xi$ at $\kappa_n$ and using~\eqref{eq:quad_violation}, we get, after replacing $\ms{Q}$ by $-\ms{Q}$ if necessary,
\begin{align}
    \Prob{\xi>\kappa_n\mid\mc{J}}\geq\frac{1}{2}\Prob{|\xi|>\kappa_n\mid\mc{J}}\geq\frac{\Var{\xi\mid\mc{J}}-\kappa_n^2}{32n^2}>\frac{\kappa_n^2}{32n^2}=\frac{1}{64n^{\frac{5}{4}}}. \label{eq:level}
\end{align}
We split $\mc{J}$ according to whether $\xi>\kappa_n$, so that $\rho=\Prob{\xi>\kappa_n\mid\mc{J}}$ in~\eqref{eq:split_entropy}, and $\rho<1$ because $\E{\xi\mid\mc{J}}=0$. Splits of the first kind in the two parts then restore~\eqref{eq:cov_bound}. Let $\Lambda$ and $\Lambda^+$ be the labels before this split of the second kind and after the splits of the first kind that follow it, and let
\begin{align}
    \bm{\mu}^+\triangleq\E{\mb{Z}\mid\Lambda^+},\qquad\ms{K}^+\triangleq\Cov{\mb{Z}\mid\Lambda^+},\qquad\ms{D}\triangleq\E{\bm{\mu}^+(\bm{\mu}^+)^\top\,\middle|\,\mc{J}},\qquad v\triangleq\E{\left\|\ms{K}^+-\E{\ms{K}^+\mid\mc{J}}\right\|_{\mr{F}}^2\,\middle|\,\mc{J}}. \label{eq:Mv}
\end{align}

Among the cells of $\Lambda^+$ contained in $\mc{J}$, the mean squared deviations of the means and of the covariance matrices from their averages are $\mr{tr}(\ms{D})$ and $v$. With $\ms{K}\triangleq\Cov{\mb{A}\mid\mc{J}}$, the law of total covariance gives
\begin{align}
    \E{\ms{K}^+\mid\mc{J}}=\ms{K}-\ms{D},\qquad\Phi(\Lambda^+)-\Phi(\Lambda)=\Prob{\mc{J}}\,\mr{tr}(\ms{D}). \label{eq:total_cov}
\end{align}

The set $\mc{J}'$ is a union of cells of $\Lambda^+$, as the splits of the first kind refine $\mc{J}'$ and $\mc{J}''$. Since $\xi$ is quadratic in $\mb{Z}$, its mean in a cell of $\Lambda^+$ depends only on the mean and the covariance matrix of $\mb{Z}$ in that cell, and~\eqref{eq:total_cov} gives
\begin{align}
    \E{\xi\mid\Lambda^+}=\mr{tr}\left(\ms{Q}\left(\ms{K}^+-\E{\ms{K}^+\mid\mc{J}}\right)\right)+(\bm{\mu}^+)^\top\ms{Q}\bm{\mu}^+-\mr{tr}(\ms{Q}\ms{D}). \label{eq:xi_cond}
\end{align}
The cells in $\mc{J}'$, on which $\xi>\kappa_n$, therefore differ from the other cells in $\mc{J}$ in their means or covariance matrices. To bound $\rho$ by $\mr{tr}(\ms{D})$ and $v$, note that, on $\mc{J}$, the centered indicator $\1{\xi>\kappa_n}-\rho$ is a function of $\Lambda^+$ with mean zero. Then
\begin{align}
    \rho\kappa_n&\leq\E{\left(\1{\xi>\kappa_n}-\rho\right)\xi\,\middle|\,\mc{J}} \label{eq:quad_tail}\\
    &=\E{\left(\1{\xi>\kappa_n}-\rho\right)\left(\mr{tr}\left(\ms{Q}\left(\ms{K}^+-\E{\ms{K}^+\mid\mc{J}}\right)\right)+(\bm{\mu}^+)^\top\ms{Q}\bm{\mu}^+\right)\,\middle|\,\mc{J}} \label{eq:quad_contrast}\\
    &\leq\sqrt{\rho v}+\mr{tr}(\ms{D}). \label{eq:quad_contrast2}
\end{align}
Inequality~\eqref{eq:quad_tail} holds because $\xi$ has mean zero on $\mc{J}$ and exceeds $\kappa_n$ on $\mc{J}'$, and~\eqref{eq:quad_contrast} conditions on $\Lambda^+$ and inserts~\eqref{eq:xi_cond}, whose constant $\mr{tr}(\ms{Q}\ms{D})$ drops out. In~\eqref{eq:quad_contrast2}, the centered indicator has variance at most $\rho$ and absolute value at most one; with the Cauchy--Schwarz inequality and $\|\ms{Q}\|_{\mr{F}}=1$, the variance bounds the trace term by $\sqrt{\rho v}$, and the absolute value bounds the other term by $\mr{tr}(\ms{D})$. Combining~\eqref{eq:level},~\eqref{eq:quad_contrast2}, and $\sqrt{\rho v}\leq\frac{\rho\kappa_n}{2}+\frac{v}{2\kappa_n}$, we obtain
\begin{align}
    h(\rho)\leq\rho\left(1+\log\frac{1}{\rho}\right)\leq\ell_n\rho\leq\ell_n\left(\frac{v}{\kappa_n^2}+\frac{2}{\kappa_n}\,\mr{tr}(\ms{D})\right),\qquad\ell_n\triangleq1+\log\left(64n^{\frac{5}{4}}\right). \label{eq:quad_rho}
\end{align}

The term $\mr{tr}(\ms{D})$ is, by~\eqref{eq:total_cov}, the increase of $\Phi$ divided by $\Prob{\mc{J}}$. The variation $v$ raises the mean of the squared Frobenius norms of the covariance matrices, but the drop of their average from $\ms{K}$ to $\ms{K}-\ms{D}$ can lower it, and a multiple of $\Phi$ compensates for this loss. If the cells of a label $\Lambda$ satisfy~\eqref{eq:cov_bound}, let $\ms{K}_\Lambda\triangleq\Cov{\mb{A}\mid\Lambda}$; by the law of total variance and~\eqref{eq:A}, the potential
\begin{align}
    \Psi(\Lambda)\triangleq\E{\|\ms{K}_\Lambda\|_{\mr{F}}^2}+4\beta_n\Phi(\Lambda)\leq4\beta_nn. \label{eq:potential}
\end{align}
Expanding the squared norms with~\eqref{eq:total_cov}, we get
\begin{align}
    \frac{\Psi(\Lambda^+)-\Psi(\Lambda)}{\Prob{\mc{J}}}=v+\|\ms{D}\|_{\mr{F}}^2+2\,\mr{tr}\left((2\beta_n\ms{I}-\ms{K})\ms{D}\right)\geq v, \label{eq:pot}
\end{align}
where the trace is nonnegative by~\eqref{eq:cov_bound}, since $\ms{D}$ is positive semidefinite. Hence, by~\eqref{eq:split_entropy},~\eqref{eq:total_cov},~\eqref{eq:quad_rho}, and~\eqref{eq:pot}, the split of the second kind costs at most
\begin{align}
    \frac{\ell_n}{\kappa_n^2}\left(\Psi(\Lambda^+)-\Psi(\Lambda)\right)+\frac{2\ell_n}{\kappa_n}\left(\Phi(\Lambda^+)-\Phi(\Lambda)\right). \label{eq:quad_charge}
\end{align}

\subsection{Entropy of the Label}

Every cell of the final label satisfies~\eqref{eq:part_mgf} and~\eqref{eq:part_var}. At the labels where no split of the first kind applies, $\Psi$ never decreases by~\eqref{eq:pot} and lies in $[0,4\beta_nn]$ by~\eqref{eq:potential}, so its increases add up to at most $4\beta_nn$, and those of $\Phi$, which no split decreases, to at most $\Phi(\Lambda_j)$. Adding the costs in~\eqref{eq:lin_charge} and~\eqref{eq:quad_charge} and using \lemref{lem:means},~\eqref{eq:eta},~\eqref{eq:xi}, and~\eqref{eq:quad_rho}, we obtain
\begin{align}
H(\Lambda_j)&\leq H(\Lambda_{j,0})+\left(\frac{c_7}{\beta_n}+\frac{2\ell_n}{\kappa_n}\right)\Phi(\Lambda_j)+\frac{4\ell_n\beta_nn}{\kappa_n^2} \label{eq:entropy_account}\\
&= O(\log n)+O\left((\log n)^{-5}\right)\left(\sqrt{n}\,(\log n)^2+H(\Lambda_j)\right)+O\left(n^{\frac{1}{4}}(\log n)^6\right). \label{eq:entropy_final}
\end{align}
Absorbing the term with $H(\Lambda_j)$ yields~\eqref{eq:part_entropy} for large $n$, and \lemref{lem:means} then gives~\eqref{eq:part_mean}, which completes the proof of \lemref{lem:partition}.

\section{Proof of~\texorpdfstring{\eqref{eq:Fnorm} and~\eqref{eq:Gamma_var}}{the Bounds on the Statistic}} \label{app:Gamma}

Throughout, we condition on a fixed pair of cells without displaying $\bm{\Lambda}$. Recall the output covariance blocks in~\eqref{eq:F} and the quadratic form $\Gamma$ in~\eqref{eq:Gamma}. Let $\bar{\mb{B}}^n\triangleq\E{\mb{B}^n\mid W_1,W_2}$, with the blocks $\bar{\mb{B}}_t$. The outputs at different positions are independent given the messages, so $\ms{F}_{s,t}=\Cov{\bar{\mb{B}}_s,\bar{\mb{B}}_t}$ for $s\neq t$, $\ms{F}$ is the covariance matrix of $\bar{\mb{B}}^n$ without its diagonal blocks, and
\begin{align}
    \E{\Gamma\mid W_1,W_2}=(\bar{\mb{B}}^n)^\top\ms{F}\,\bar{\mb{B}}^n. \label{eq:Gamma_cond}
\end{align}
Given $W_1$, the block $\bar{\mb{B}}_t=\ms{W}(\cdot|X_{1,t},X_{2,t})-P_{Y_t}$ is affine in the centered indicator vector $\mb{Z}_{2,t}$ of $X_{2,t}$. Thus,
\begin{align}
    \bar{\mb{B}}^n=\ms{C}\,\mb{Z}_2^n+\mb{c},\qquad\|\ms{C}\|^2\leq|\mc{X}_2|,\qquad\|\mb{c}\|^2\leq2n, \label{eq:affine}
\end{align}
where $\ms{C}$ is block diagonal and $\ms{C}$ and $\mb{c}$ depend only on $W_1$, and the same holds with the users exchanged. By the Efron--Stein inequality~\cite[Th.~3.1]{boucheron2013} for the independent messages,~\eqref{eq:cov}, and~\eqref{eq:affine}, every $\mb{v}$ satisfies
\begin{align}
    \mb{v}^\top\Cov{\bar{\mb{B}}^n}\mb{v}\leq\E{\Var{\mb{v}^\top\bar{\mb{B}}^n\,\middle|\,W_1}}+\E{\Var{\mb{v}^\top\bar{\mb{B}}^n\,\middle|\,W_2}}\leq c_4\beta_n\|\mb{v}\|^2, \label{eq:ES_cov}
\end{align}
with $c_4=2(|\mc{X}_1|+|\mc{X}_2|)$ as in the proof of \lemref{lem:outcorr}. The block diagonal part of $\Cov{\bar{\mb{B}}^n}$ is positive semidefinite, with norm at most two and trace at most $2n$. Thus,
\begin{align}
-2\ms{I}&\preceq\ms{F}\preceq\Cov{\bar{\mb{B}}^n}\preceq c_4\beta_n\ms{I}, \label{eq:F_two}\\
\|\ms{F}\|_{\mr{F}}^2&\leq\left\|\Cov{\bar{\mb{B}}^n}\right\|_{\mr{F}}^2\leq c_4\beta_n\,\mr{tr}\left(\Cov{\bar{\mb{B}}^n}\right)\leq2c_4\beta_nn. \label{eq:Fsize}
\end{align}
Since $c_4\beta_n\geq2$,~\eqref{eq:F_two} proves~\eqref{eq:Fnorm}.

To prove~\eqref{eq:Gamma_var}, we condition on both messages in the law of total variance and apply the Efron--Stein inequality to the conditional mean. Thus,
\begin{align}
    \Var{\Gamma}\leq\E{\Var{\Gamma\mid W_1,W_2}}+\E{\Var{\E{\Gamma\mid W_1,W_2}\mid W_1}}+\E{\Var{\E{\Gamma\mid W_1,W_2}\mid W_2}}. \label{eq:Gamma_split}
\end{align}
Given $W_1$, substituting~\eqref{eq:affine} into~\eqref{eq:Gamma_cond} leaves, up to a constant, a quadratic form in $\mb{Z}_2^n$ with matrix $\ms{C}^\top\ms{F}\ms{C}$ and a linear form with coefficient vector $2\ms{C}^\top\ms{F}\mb{c}$. By~\eqref{eq:part_var} for the quadratic form and~\eqref{eq:cov} for the linear form, together with~\eqref{eq:Fnorm} and~\eqref{eq:Fsize},
\begin{align}
    \Var{\E{\Gamma\mid W_1,W_2}\,\middle|\,W_1}=O\left(n^{\frac{3}{4}}\|\ms{F}\|_{\mr{F}}^2+\beta_nn\|\ms{F}\|^2\right)=O\left(n^{\frac{7}{4}}\beta_n\right), \label{eq:Gamma_W1}
\end{align}
and similarly given $W_2$. Given both messages, the outputs are independent, $\Cov{\mb{B}_t\mid W_1,W_2}\preceq\ms{I}$, and $\Gamma$ is affine in each $\mb{B}_t$, with the coefficient vector equal to the block of $2\ms{F}\mb{B}^n$ at $t$, since $\ms{F}$ has zero diagonal blocks. Applied given the messages, the Efron--Stein inequality therefore gives
\begin{align}
    \Var{\Gamma\mid W_1,W_2}\leq4\,\E{\|\ms{F}\mb{B}^n\|^2\,\middle|\,W_1,W_2}\leq8n\|\ms{F}\|^2=O\left(\beta_n^2n\right), \label{eq:Gamma_W12}
\end{align}
and~\eqref{eq:Gamma_split},~\eqref{eq:Gamma_W1}, and~\eqref{eq:Gamma_W12} prove~\eqref{eq:Gamma_var}.

\section{Proof of \texorpdfstring{\lemref{lem:bilinear}}{Lemma 9}} \label{app:bilinear}

Since $\|\ms{H}\|\leq c_6$, replacing $\mb{Z}_2$ by $\ms{H}\mb{Z}_2$ multiplies the constants in~\eqref{eq:bil_mgf},~\eqref{eq:bil_var}, and the bound on $\|\mb{Z}_2\|^2$ by at most $c_6^2$, $c_6^4$, and $c_6^2$. We therefore assume that $\ms{H}=\ms{I}$ and $d_1=d_2=d\leq c_6n$, and that, for $j\in\{1,2\}$, every $\mb{v}$, and every symmetric $\ms{Q}$,
\begin{align}
    \|\mb{Z}_j\|^2\leq c_6^4n,\qquad\E{\exp\left\{\mb{v}^\top\mb{Z}_j\right\}}\leq\exp\left\{c_6^4\beta_n\|\mb{v}\|^2\right\},\qquad\Var{\mb{Z}_j^\top\ms{Q}\,\mb{Z}_j}\leq c_6^4n^{\frac{3}{4}}\|\ms{Q}\|_{\mr{F}}^2. \label{eq:Zassump}
\end{align}
Write
\begin{align}
    J\triangleq\frac{1}{\sqrt{n}}\mb{Z}_1^\top\mb{Z}_2,\qquad\ms{S}_j\triangleq\Cov{\mb{Z}_j},\quad j\in\{1,2\},\qquad \sigma^2=\E{J^2}=\frac{1}{n}\mr{tr}(\ms{S}_1\ms{S}_2). \label{eq:J_S}
\end{align}
We replace $\mb{Z}_1$ by a coupled Gaussian vector. Given $\mb{Z}_2$, the new normalized inner product is Gaussian, but its variance can be much larger than $\sigma^2$. To recover the moments of $J$, we account for the variance introduced by the coupling. Throughout the proof, the constants implied by $O(\cdot)$ depend only on $c_6$, $v_0$, and the order of the moment under consideration.

\subsection{Coupling With a Gaussian Vector}

By~\eqref{eq:Zassump} and the Chernoff bound, $\frac{1}{c_6^2\sqrt{2\beta_n}}\mb{Z}_1$ satisfies the hypothesis of the comparison theorem of van Handel~\cite[Th.~1.1]{vanhandel2025}. That theorem gives a universal constant $c_8\geq1$ such that $\E{f(\mb{Z}_1)}\leq\E{f(\frac{1}{2}\mb{G})}$ for every convex function $f$, where
\begin{align}
    \mb{G}\sim\mc{N}(\mathbf{0},s_n\ms{I}),\qquad s_n\triangleq8c_8^2c_6^4\beta_n. \label{eq:Gvec}
\end{align}
Since $\mb{Z}_1$ has finite support and mean zero, and the convex comparison holds even with $\frac{1}{2}\mb{G}$, we can apply the coupling result in~\cite[Prop.~3.3]{hua2026}. We obtain
\begin{align}
    \E{\mb{G}\mid\mb{Z}_1}=\mb{Z}_1, \label{eq:martingale}
\end{align}
and, given each value of $\mb{Z}_1$, $\mb{G}$ has a density that is a log-concave function times the density of $\mc{N}(\mathbf{0},s_n\ms{I})$. We take the pair $(\mb{Z}_1,\mb{G})$ independent of $\mb{Z}_2$ and let $\mb{R}\triangleq\mb{G}-\mb{Z}_1$, so that the bilinear form $J_{\mr{G}}\triangleq\frac{1}{\sqrt{n}}\mb{G}^\top\mb{Z}_2$ of the proof sketch of \lemref{lem:bilinear} equals $J+\frac{1}{\sqrt{n}}\mb{R}^\top\mb{Z}_2$.

Given $\mb{Z}_1$, the density of $\frac{1}{\sqrt{s_n}}\mb{R}$ is the standard Gaussian density times a log-concave function. Indeed, translating a Gaussian density multiplies it by the exponential of an affine function. By Caffarelli's contraction theorem~\cite[Th.~11]{caffarelli2000}, this conditional distribution is that of $\Omega(\mb{G}_0)$, where $\mb{G}_0\sim\mc{N}(\mathbf{0},\ms{I})$ and $\Omega$ is the gradient of a convex function whose second derivatives in every direction lie in $[0,1]$. Thus, $\Omega$ is $1$-Lipschitz, and its Jacobian matrix exists almost everywhere and satisfies
\begin{align}
    \mathbf{0}\preceq \nabla\Omega\preceq\ms{I}. \label{eq:DOmega}
\end{align}

Two consequences of~\eqref{eq:DOmega} enter the proof. First, for every $\mb{v}$, the function $\mb{v}^\top\Omega$ is Lipschitz with the constant $\|\mb{v}\|$, so the Gaussian Poincar\'e inequality~\cite[Sec.~3.7]{boucheron2013} gives $\Var{\mb{v}^\top\Omega(\mb{G}_0)}\leq\|\mb{v}\|^2$. Hence,
\begin{align}
    \Cov{\mb{R}\mid\mb{Z}_1}\preceq s_n\ms{I}. \label{eq:poincare}
\end{align}
Second, $\Omega$ is Lipschitz and, by~\eqref{eq:DOmega}, satisfies $\|\nabla\Omega\|\leq1$ and $\|\nabla\Omega-\ms{I}\|\leq1$ almost everywhere, which are the hypotheses of the cumulant bound of Chen \emph{et al.}~\cite[Lem.~C.4]{chen2026picard}. With $\mb{Z}_1$ and $\mb{Z}_2$ fixed, this gives a bound on the higher cumulants of $\frac{1}{\sqrt{n}}\mb{R}^\top\mb{Z}_2$, the scalar that the coupling adds to $J$. We use the entrywise inner product $\langle\cdot,\cdot\rangle$ and the Frobenius norm $\|\cdot\|_{\mr{F}}$ for tensors. For a tensor $\ms{T}$ of order $r$, indexed by $[d]^r$, let $\ms{T}^{\otimes q}$ be the tensor product of $q$ copies of $\ms{T}$. Then
\begin{align}
    \left\langle\ms{T},\mb{w}^{\otimes r}\right\rangle^q=\left\langle\ms{T}^{\otimes q},\mb{w}^{\otimes rq}\right\rangle. \label{eq:tensor_power}
\end{align}
The \emph{cumulant tensors} $\ms{L}_r$ of $\mb{R}$ given $\mb{Z}_1$ are defined by
\begin{align}
    \log\E{\exp\left\{\mb{w}^\top\mb{R}\right\}\,\middle|\,\mb{Z}_1}=\sum_{r=2}^{\infty}\frac{1}{r!}\left\langle\ms{L}_r,\mb{w}^{\otimes r}\right\rangle \label{eq:cumulant_def}
\end{align}
for $\mb{w}$ near $\mathbf{0}$, where $\ms{L}_2=\Cov{\mb{R}\mid\mb{Z}_1}$. Applying the cumulant bound of Chen \emph{et al.}~\cite[Lem.~C.4]{chen2026picard} to $\frac{1}{\sqrt{s_n}}\mb{R}$ conditioned on $\mb{Z}_1$ yields
\begin{align}
    \|\ms{L}_r\|_{\mr{F}}\leq2(r-1)!\,s_n^{\frac{r}{2}}\sqrt{d},\quad r\geq3. \label{eq:cumulant}
\end{align} 
The difference between the two matrices in~\eqref{eq:poincare} has mean $\ms{S}_1$. Indeed, since $\Cov{\mb{R}\mid\mb{Z}_1}=\Cov{\mb{G}\mid\mb{Z}_1}$, we have
\begin{align}
    \ms{A}&\triangleq s_n\ms{I}-\Cov{\mb{R}\mid\mb{Z}_1}, \label{eq:Amat}\\
    \E{\ms{A}}&=\Cov{\mb{G}}-\E{\Cov{\mb{G}\mid\mb{Z}_1}}=\Cov{\E{\mb{G}\mid\mb{Z}_1}}=\ms{S}_1. \label{eq:Amean}
\end{align}
Here~\eqref{eq:Amean} follows from~\eqref{eq:martingale} and the law of total covariance. By~\eqref{eq:poincare}, $\mathbf{0}\preceq\ms{A}\preceq s_n\ms{I}$.

\subsection{An Identity for the Moments}

Since $\mb{G}\sim\mc{N}(\mathbf{0},s_n\ms{I})$ is independent of $\mb{Z}_2$, for every $\tau\in\mathbb{R}$,
\begin{align}
    \E{\exp\left\{\tau J_{\mr{G}}-\frac{s_n\tau^2}{2n}\|\mb{Z}_2\|^2\right\}}=1. \label{eq:gauss_mgf}
\end{align}
Given $(\mb{Z}_1,\mb{Z}_2)$, we write $\mb{G}=\mb{Z}_1+\mb{R}$ and apply~\eqref{eq:cumulant_def} with $\mb{w}=\frac{\tau}{\sqrt{n}}\mb{Z}_2$. By~\eqref{eq:Amat}, the term of order two in~\eqref{eq:cumulant_def} equals $\frac{\tau^2}{2n}(s_n\|\mb{Z}_2\|^2-\mb{Z}_2^\top\ms{A}\mb{Z}_2)$, where $\frac{s_n}{n}\|\mb{Z}_2\|^2=\Var{J_{\mr{G}}\mid\mb{Z}_2}$ and $\frac{1}{n}\mb{Z}_2^\top\ms{A}\mb{Z}_2=\Var{J_{\mr{G}}\mid\mb{Z}_2}-\Var{J_{\mr{G}}\mid\mb{Z}_1,\mb{Z}_2}$. With
\begin{align}
    V\triangleq\frac{1}{n}\mb{Z}_2^\top\ms{A}\mb{Z}_2,\qquad\xi_r\triangleq n^{-\frac{r}{2}}\left\langle\ms{L}_r,\mb{Z}_2^{\otimes r}\right\rangle,\quad r\geq3, \label{eq:V_xi}
\end{align}
we multiply both sides of~\eqref{eq:gauss_mgf} by $\exp\{\frac{\sigma^2\tau^2}{2}\}$ to obtain, for $\tau$ near zero,
\begin{align}
    \E{\exp\left\{\tau J+\frac{\tau^2}{2}(\sigma^2-V)+\sum_{r=3}^{\infty}\frac{\tau^r}{r!}\xi_r\right\}}=\exp\left\{\frac{\sigma^2\tau^2}{2}\right\}. \label{eq:deconv}
\end{align}
Since $\mb{Z}_1$ and $\mb{Z}_2$ have finite support, the expectation in~\eqref{eq:deconv} is a finite average of functions analytic near zero. Differentiating $k$ times at zero gives the $k$th Gaussian moment on the right. On the left, $\E{J^k}$ is the only term that involves neither $\sigma^2-V$ nor any $\xi_r$. For instance, the fourth derivative gives
\begin{align}
    \E{J^4+6J^2(\sigma^2-V)+3(\sigma^2-V)^2+4J\xi_3+\xi_4}=3\sigma^4. \label{eq:coeff}
\end{align}
It remains to show that the terms involving $\sigma^2-V$ or $\xi_r$ vanish at each fixed order.

\subsection{The Remainders}

Given $\mb{Z}_2$, \eqref{eq:Zassump} gives $\E{\exp\{\tau J\}\mid\mb{Z}_2}\leq\exp\{c_6^8\beta_n\tau^2\}$ for $\tau\in\mathbb{R}$, so the moment bounds in~\cite[Prop.~2.6.1]{vershynin2026} and $\mathbf{0}\preceq\ms{A}\preceq s_n\ms{I}$ give
\begin{align}
    \E{|J|^q}=O\left(\beta_n^{\frac{q}{2}}\right),\quad q\geq1,\qquad0\leq V\leq\frac{s_n}{n}\|\mb{Z}_2\|^2\leq c_6^4s_n. \label{eq:JV_bounds}
\end{align}
For the $\xi_r$, let $\mb{Z}_2'$ be an independent copy of $\mb{Z}_2$. Applying the same moment bounds given $\mb{Z}_2'$, we get, for every even $q$,
\begin{align}
    \left\|\E{\mb{Z}_2^{\otimes q}}\right\|_{\mr{F}}^2=\E{\left(\mb{Z}_2^\top\mb{Z}_2'\right)^q}=O\left(\beta_n^{\frac{q}{2}}n^{\frac{q}{2}}\right). \label{eq:Z_tensor}
\end{align} Since $\ms{L}_r$ is a function of $\mb{Z}_1$, which is independent of $\mb{Z}_2$, \eqref{eq:tensor_power} and the Cauchy--Schwarz and Jensen inequalities give, for every even $q$,
\begin{align}
    \E{\xi_r^q}=n^{-\frac{rq}{2}}\left\langle\E{\ms{L}_r^{\otimes q}},\E{\mb{Z}_2^{\otimes rq}}\right\rangle\leq n^{-\frac{rq}{2}}\,\E{\|\ms{L}_r\|_{\mr{F}}^q}\left\|\E{\mb{Z}_2^{\otimes rq}}\right\|_{\mr{F}}=O\left(s_n^{rq}\,n^{-\frac{(r-2)q}{4}}\right), \label{eq:xi_moment}
\end{align}
where the last step uses~\eqref{eq:cumulant},~\eqref{eq:Z_tensor}, $d\leq c_6n$, and $\beta_n\leq s_n$.

By~\eqref{eq:J_S} and~\eqref{eq:Amean}, $\E{V}=\sigma^2$. Since $\ms{A}$ is a function of $\mb{Z}_1$, we have $\E{nV\mid\mb{Z}_1}=\mr{tr}(\ms{A}\ms{S}_2)$. Applying~\eqref{eq:Zassump} to the quadratic form in $\mb{Z}_2$ and using $\|\ms{A}\|_{\mr{F}}^2\leq s_n^2d$, we obtain
\begin{align}
    \Var{nV}=\E{\Var{nV\mid\mb{Z}_1}}+\Var{\mr{tr}(\ms{A}\ms{S}_2)}\leq c_6^4n^{\frac{3}{4}}s_n^2d+\Var{\mr{tr}(\ms{A}\ms{S}_2)}. \label{eq:V_split}
\end{align} To bound the last variance in~\eqref{eq:V_split}, we use~\eqref{eq:martingale} and~\eqref{eq:Amat} to express the trace in terms of two quadratic forms. For every symmetric $\ms{Q}$,
\begin{align}
    \mr{tr}(\ms{Q}\ms{A})&=s_n\mr{tr}(\ms{Q})-\E{\mb{G}^\top\ms{Q}\,\mb{G}\,\middle|\,\mb{Z}_1}+\mb{Z}_1^\top\ms{Q}\,\mb{Z}_1, \label{eq:trA_decomp}\\
    \Var{\mr{tr}(\ms{Q}\ms{A})}&\leq2\Var{\mb{G}^\top\ms{Q}\,\mb{G}}+2\Var{\mb{Z}_1^\top\ms{Q}\,\mb{Z}_1}\leq\left(4s_n^2+2c_6^4n^{\frac{3}{4}}\right)\|\ms{Q}\|_{\mr{F}}^2. \label{eq:trA_var}
\end{align}
The first inequality in~\eqref{eq:trA_var} uses the law of total variance. The Gaussian quadratic form has variance $2s_n^2\|\ms{Q}\|_{\mr{F}}^2$, and~\eqref{eq:Zassump} bounds the variance of the quadratic form in $\mb{Z}_1$.
We take $\ms{Q}=\ms{S}_2$, for which $\|\ms{S}_2\|_{\mr{F}}^2=O(s_nn)$, since $\ms{S}_2\preceq2c_6^4\beta_n\ms{I}$ and $\mr{tr}(\ms{S}_2)\leq c_6^4n$ by~\eqref{eq:Zassump}. Then~\eqref{eq:V_split} and~\eqref{eq:trA_var}, with $d\leq c_6n$, turn into
\begin{align}
    \E{\left(V-\sigma^2\right)^2}=O\left(s_n^4n^{-\frac{1}{4}}\right). \label{eq:theta_var}
\end{align}

\subsection{From the Moments to the Characteristic Function}

To bound the terms other than $\E{J^k}$ in the $k$th derivative at zero on the left of~\eqref{eq:deconv}, we show that
\begin{align}
    \E{|J|^a|\sigma^2-V|^b\prod_{r=3}^k|\xi_r|^{l_r}}=O\left(s_n^k n^{-\frac18}\right),\qquad
    a+2b+\sum_{r=3}^k rl_r=k,\quad a<k, \label{eq:coeff_gauss}
\end{align}
where $a,b,l_3,\dots,l_k$ are nonnegative integers. To prove~\eqref{eq:coeff_gauss}, note that $V$ and $\sigma^2$ lie in $[0,c_6^4s_n]$. If some $l_r$ is positive, H\"older's inequality,~\eqref{eq:JV_bounds}, and~\eqref{eq:xi_moment} give the stronger bound $O(s_n^k n^{-\frac14})$. Otherwise, $b\geq1$. We bound $b-1$ factors of $|\sigma^2-V|$ by $c_6^4s_n$ and apply the Cauchy--Schwarz inequality,~\eqref{eq:JV_bounds}, and~\eqref{eq:theta_var} to the remaining factor and $|J|^a$.

Since the coefficients and number of terms depend only on $k$,~\eqref{eq:deconv} and~\eqref{eq:coeff_gauss} yield
\begin{align}
    \left|\E{J^k}-m_k\sigma^k\right|=O\left(s_n^kn^{-\frac{1}{8}}\right),\quad k\geq1, \label{eq:moments}
\end{align}
where $m_k$ is the $k$th moment of $\mc{N}(0,1)$.

The Taylor expansion of $\exp\{\mathrm{i}x\}$ up to order $2K-1$ errs by at most $\frac{x^{2K}}{(2K)!}$, and $m_{2K}=\frac{(2K)!}{2^KK!}$. Applying it to $J$ and to $\mc{N}(0,\sigma^2)$ with $\sigma^2\leq v_0$ and using~\eqref{eq:moments}, we obtain
\begin{align}
    \left|\E{\exp\{\mathrm{i}\,J\}}-\exp\left\{-\frac{\sigma^2}{2}\right\}\right|\leq\sum_{k=1}^{2K-1}\frac{\left|\E{J^k}-m_k\sigma^k\right|}{k!}+\frac{\E{J^{2K}}+m_{2K}\sigma^{2K}}{(2K)!}\leq O\left(s_n^{2K}n^{-\frac{1}{8}}\right)+\frac{2v_0^K}{2^KK!} \label{eq:taylor}
\end{align}
for every integer $K\geq1$. Let $\delta_n$ be the supremum of the left-hand side of~\eqref{eq:taylor} over all choices satisfying the hypotheses of the lemma for fixed $c_6$ and $v_0$. Since $s_n=O((\log n)^5)$, the first term in the last bound vanishes uniformly as $n\to\infty$ for each fixed $K$. The second term tends to zero as $K\to\infty$. Hence, $\delta_n\to0$, which proves~\eqref{eq:bilinear}.

\section*{Acknowledgments}
\emph{Generative-AI use disclosure:} During the development and preparation of this manuscript, the authors used Anthropic's Claude Opus~5.5 and Claude Fable~5.2, and OpenAI's ChatGPT with GPT-6.2 Astra, each with its reasoning effort set to the maximum. The authors used these systems for various purposes, including some mathematical derivations and the generation of illustrative figures. The exposition is the authors' own. The authors verified every mathematical statement, proof, and reference in the final manuscript and assume full responsibility for its contents.

\bibliographystyle{IEEEtran}
\bibliography{mac}

\end{document}